\documentclass[10pt]{article}

\usepackage{times}
\usepackage[paperwidth=199.8mm,paperheight=297mm,centering,
  hmargin=25mm,vmargin=25mm]{geometry}
\usepackage{authblk}
\usepackage{IEEEtrantools} 
\usepackage[bottom]{footmisc}
\usepackage[titletoc,title]{appendix}
\usepackage{changepage}
\usepackage[utf8]{inputenc}
\usepackage[T1]{fontenc}
\ifdefined\pdfglyphtounicode
  \InputIfFileExists{glyphtounicode-cmex.tex}{}{}
\fi
\usepackage{mathtools} 
\usepackage{amsfonts,amssymb,mathrsfs,bbm,bm}
\usepackage{amsthm}
\usepackage{etoolbox}
\usepackage[dvipsnames,table,xcdraw]{xcolor}
\usepackage{graphicx}
\usepackage{array,booktabs,makecell,multirow}
\usepackage{pifont}
\usepackage{float}
\usepackage[shortlabels]{enumitem}
\usepackage{dsfont}
\usepackage{verbatim,latexsym}
\usepackage{framed,diagbox,tabularx,relsize}
\usepackage{caption}
\usepackage{subcaption}
\usepackage{tcolorbox}
\tcbuselibrary{skins,breakable}
\numberwithin{equation}{section}
\definecolor{googleblue}{HTML}{4285F4}
\definecolor{googlered}{HTML}{DB4437}
\definecolor{googleyellow}{HTML}{F4B400}
\definecolor{googlegreen}{HTML}{0F9D58}
\definecolor{beamer@blendedblue}{rgb}{0.2,0.2,0.7}

\newtheoremstyle{paper statement}{0pt}{0pt}{\normalfont}{}
  {\bfseries}{}{\newline}{\thmname{#1}\thmnumber{ #2}\thmnote{\quad #3}}
\theoremstyle{paper statement}

\newtheorem{proposition}{Proposition}

\newtheorem{lemma}{Lemma}
\newtheorem{theorem}{Theorem}
\newtheorem{corollary}{Corollary}

\mathchardef\ordinarycolon\mathcode`\:
\mathcode`\:=\string"8000
\def\vcentcolon{\mathrel{\mathop\ordinarycolon}}
\begingroup \catcode`\:=\active
  \lowercase{\endgroup
  \let :\vcentcolon
  }

\DeclareFontFamily{U}{mathx}{\hyphenchar\font45}
\DeclareFontShape{U}{mathx}{m}{n}{<-> mathx10}{}
\DeclareSymbolFont{mathx}{U}{mathx}{m}{n}
\DeclareMathAccent{\widebar}{0}{mathx}{"73}

\newcommand{\ket}[1]{\vert{#1}\rangle}
\newcommand{\bra}[1]{\langle{#1}\vert}
\newcommand{\ketbra}[1]{\vert{#1}\rangle\!\langle{#1}\vert}

\DeclareMathOperator{\tr}{Tr}
\newcommand{\1}{\mathbbm{1}}

\newcommand{\id}{\operatorname{id}}
\DeclareMathOperator{\rank}{rank}

\newcommand{\Var}{\mathbb{V}}
\newcommand{\supp}{\operatorname{supp}}

\newcommand*{\cE}{\mathcal{E}}
\newcommand*{\cF}{\mathcal{F}}

\newcommand*{\cK}{\mathcal{K}}

\newcommand*{\cM}{\mathcal{M}}
\newcommand*{\cN}{\mathcal{N}}

\newcommand*{\cP}{\mathcal{P}}

\newcommand*{\cT}{\mathcal{T}}

\newcommand*{\cV}{\mathcal{V}}

\newcommand{\bC}{\mathbb{C}}

\newcommand{\bE}{\mathbb{E}}

\newcommand{\bZ}{\mathbb{Z}}

\makeatletter
\newsavebox{\@brx}
\newcommand{\llangle}[1][]{\savebox{\@brx}{\(\m@th{#1\langle}\)}%
  \mathopen{\copy\@brx\kern-0.5\wd\@brx\usebox{\@brx}}}
\newcommand{\rrangle}[1][]{\savebox{\@brx}{\(\m@th{#1\rangle}\)}%
  \mathclose{\copy\@brx\kern-0.5\wd\@brx\usebox{\@brx}}}
\makeatother

\newcolumntype{C}[1]{>{\centering\arraybackslash}p{#1}}

\RequirePackage[ruled,vlined,linesnumbered]{algorithm2e}
\SetKwInput{KwInput}{Input}
\SetKwInput{KwOutput}{Output}
\SetAlgoNlRelativeSize{-1}
\SetAlCapNameFnt{\normalsize}
\SetAlCapFnt{\normalsize}
\SetKwComment{Comment}{$\triangleright$\ }{}
\DontPrintSemicolon

\newif\ifdraftmarks
\draftmarksfalse 
\newcommand{\newresult}{\ifdraftmarks~\textcolor{googlered}{\textbf{(New)}}\fi}
\tcbset{dlpe statement/.style={enhanced,breakable,lines before break=3,
  before upper={\allowdisplaybreaks[1]},
  colback=#1!5!white,colframe=#1!40!white,colupper=black,
  borderline west={1.8pt}{0pt}{#1!78!black},boxrule=0.35pt,arc=1.8pt,
  left=8pt,right=8pt,top=6pt,bottom=6pt,
  before skip=8pt plus 2pt,after skip=8pt plus 2pt}}
\tcolorboxenvironment{problem}{dlpe statement=googleblue}
\tcolorboxenvironment{definition}{dlpe statement=googleblue}
\tcolorboxenvironment{property}{dlpe statement=googlegreen}
\tcolorboxenvironment{proposition}{dlpe statement=googlegreen}
\tcolorboxenvironment{lemma}{dlpe statement=googlegreen}
\tcolorboxenvironment{theorem}{dlpe statement=googlered,breakable=false}
\tcolorboxenvironment{corollary}{dlpe statement=googlegreen}
\tcolorboxenvironment{conjecture}{dlpe statement=googleyellow}
\tcolorboxenvironment{assumption}{dlpe statement=googleyellow}
\tcolorboxenvironment{example}{dlpe statement=googleblue}
\tcolorboxenvironment{remark}{dlpe statement=googleblue}
\newcommand{\summary}[1]{\par\medskip\textbf{#1}\enspace}
\newcommand{\manuscripttablestyle}{%
  \centering\small
  \renewcommand{\arraystretch}{1.25}%
  \setlength\heavyrulewidth{0.25ex}%
}
\newcommand{\tableheading}[1]{{\bfseries\boldmath #1}}
\usepackage[colorlinks=true,linkcolor=beamer@blendedblue,citecolor=beamer@blendedblue,
  urlcolor=beamer@blendedblue,filecolor=beamer@blendedblue,bookmarks=true,breaklinks=true]{hyperref}
\newcommand{\papertitle}{Single-Letter Formulas for Bipartite-State-Assisted Classical Capacity~with Local Operations and Global Permutations}
\hypersetup{pdftitle={\papertitle},pdfauthor={Kun Wang},
  pdfsubject={Single-letter capacity formulas and exponential strong converses for bipartite-state-assisted classical communication with local operations and global permutations}}

\newcommand{\Ent}{H}
\newcommand{\MI}{I}
\newcommand{\Rel}{D}

\newcommand{\permrate}{C_\rho^{\otimes\pi}(\cN,r)}
\newcommand{\permstar}{r_\star(\rho,\cN)}
\newcommand{\Ren}{\widetilde{\Rel}}
\newcommand{\HTdiv}{\Rel_{\mathrm{h}}}
\newcommand{\suc}{p_{\mathrm{succ}}}
\newcommand{\Jav}{\MI(B{:}E_B)_{\bar\omega}}
\newcommand{\idB}{\id_{E_B}}
\newcommand{\capa}{C_{\mathrm{EA}}}
\newcommand{\diag}{\operatorname{diag}}
\usepackage{microtype}
\hypersetup{bookmarksdepth=2}

\makeatletter
\renewcommand{\@maketitle}{%
  \newpage
  \begingroup
    \centering
    \let\footnote\thanks
    {\LARGE\@title\par}%
    \vskip 1.5em
    {\large\@author\par}%
    \vskip 0.5em
    {\small\@date\par}%
  \endgroup
}
\makeatother
\renewenvironment{abstract}{%
  \small
  \vspace{2\baselineskip}%
  {\centering\bfseries\abstractname\par}%
  \quotation
}{\endquotation}

\begin{document}
\title{\Large\textbf{\papertitle}}
\author{Kun Wang\thanks{\href{mailto:nju.wangkun@gmail.com}{nju.wangkun@gmail.com}}}
\affil{\small College of Computer Science and Technology, National University of Defense Technology, Changsha 410073, China}
\date{\today}
\maketitle

\begin{abstract}
Wang and Hayashi [\emph{IEEE Trans. Inf. Theory} \textbf{67}:3905--3925 (2021)] 
derived a single-letter formula for the bipartite-state-assisted classical capacity of 
a quantum channel with local operations and global permutations when the shared state is pure.
They left open whether their single-letter formula holds for arbitrary mixed states.
We resolve this question for \emph{every} finite-dimensional state--channel pair, 
using one copy of the prescribed state per channel use.
The same single-letter formula thus applies to 
\emph{all} bipartite states and satisfies the exponential strong converse property.
Regularization gives the vanishing-error capacity under collective encoding.
We next study permutations as a distinct encoding resource.
With permutations alone, the capacity equals the mutual information between the channel output and the receiver's share.
On a qubit depolarizing channel, 
this rate can exceed the unassisted capacity even with zero one-way distillable entanglement.
For each budget on the number of distinct global permutations,
we derive single-letter capacity formulas with and without local operations.
The strong converse is exponential but can fail if only the entropy of the chosen permutation is bounded.
For a family of pinching channels with mixed shared states, the gain over product encoding grows without bound as the dimensions increase.
We thus fully characterize, both qualitatively and quantitatively, 
how global permutations contribute to bipartite-state-assisted classical communication with local operations.
\end{abstract}
\begingroup
\fontsize{9}{9.5}\selectfont
\makeatletter
\patchcmd{\l@section}{\addvspace{1.0em \@plus\p@}}{\addvspace{1pt}}{}{}
\makeatother
\tableofcontents
\endgroup

\clearpage
\section{Introduction}
\label{sec:intro}

\IEEEPARstart{I}{n} 1992, Bennett and Wiesner~\cite{BennettWiesner1992} showed that a sender can transmit two classical bits by sending a single qubit if the sender and receiver share a Bell pair in advance.
In their dense coding protocol, Alice applies one of four local unitaries to her half of the pair and sends it to Bob through a noiseless qubit channel.
The transmitted qubit alone reveals nothing about the message because its state is maximally mixed in all four cases.
Yet the four possible joint states of the two qubits are orthogonal, so Bob recovers both bits by a Bell measurement.
Without the shared pair, the same channel can transmit only one classical bit per use.
The extra bit comes from Alice's ability to encode information in the correlations between the transmitted qubit and a system already in Bob's possession.
How much of this advantage survives when the channel is noisy?
In 1999, Bennett, Shor, Smolin, and Thapliyal (BSST) calculated the entanglement-assisted classical capacities of the erasure and depolarizing channels~\cite{BSST1999}.
They subsequently established a general formula for the classical capacity of a quantum channel with unlimited entanglement assistance~\cite{BSST2002}.
This result, known as the BSST theorem, gives an operational meaning to quantum mutual information.
One purifies a channel input, sends the input through the channel, and evaluates the mutual information between the output and the purifying reference.
Maximizing this quantity for one use gives the capacity even for arbitrarily long codes (see also~\cite{TakagiWangHayashi2020} for nonsignaling assistance).
The significance of this single-letter characterization becomes particularly clear in comparison with unassisted communication.
For product inputs, the Holevo--Schumacher--Westmoreland theorem~\cite{Holevo1998,SchumacherWestmoreland1997} identifies the capacity with the maximum Holevo information of a one-use output ensemble.
Entangling inputs across uses can increase the rate per use~\cite{Hastings2009,FukudaWolf2007}. The regularized Holevo formula accounts for this increase by optimizing over blocklengths.
Unlimited shared entanglement thus changes both how much information a channel can transmit and how its capacity can be evaluated.

The BSST theorem allows Alice and Bob to choose their shared entanglement to suit the channel.
What if they have only a limited supply, or the states they share are noisy?
Shor~\cite{Shor2004} characterized the tradeoff between the classical communication rate and the number of ebits available per channel use.
This constraint can restore the need for collective encoding.
Zhu, Zhuang, and Shor~\cite{ZhuZhuangShor2017} exhibited a channel whose unassisted classical capacity is additive but for which joint encoding across uses improves the rate with limited entanglement.
A different restriction arises when the parties receive copies of a prescribed bipartite state.
In noiseless dense coding, the usefulness of a mixed state depends on Alice's allowed operations~\cite{HorodeckiDense2001,HorodeckiPiani2012} (see also~\cite{HayashiWang2022} for locality restrictions on decoding).
For noisy channels, Zhuang, Zhu, and Shor~\cite{ZhuangZhuShor2017} obtained an additive capacity formula under separable encoding and constraints on correlations with a purifying system.
Cai and Winter~\cite{CaiWinter2024} studied assistance by a prescribed noisy state in a wiretap model whose specialization to classical communication allows joint encoding across all copies.
A related line of work asks whether a given entangled state can improve communication over \emph{some} channel.
B\"auml, Winter, and Yang~\cite{BaumlWinterYang2019} showed that every entangled state gives an advantage for a suitable memory channel with feedback and product encoding.
For a fixed memoryless channel, however, the available state and the restrictions on encoding jointly determine the attainable rate.
Wang and Hayashi~\cite[Section~III-A]{WangHayashi2021} fixed both the state and the channel, with one copy per use and no feedback. Their \emph{semi-global encoding} strategy combines local operations with a global permutation.
Alice acts on each share separately and then permutes the resulting channel inputs.
Both the local operations and the permutation may depend on the message.
Bob decodes jointly from the channel outputs and his retained shares.
Wang and Hayashi derived a single-letter formula for the semi-global capacity when the shared state is pure~\cite[Lemma~17 and Theorem~19]{WangHayashi2021}.
For arbitrary shared states, they proved that the same expression gives a strong converse bound~\cite[Lemma~18]{WangHayashi2021} and that this bound is tight for a class of covariant channels~\cite[Proposition~27]{WangHayashi2021}.
They left open whether their single-letter formula holds for arbitrary mixed states~\cite[Section~VII]{WangHayashi2021}.

\textbf{\textit{Contributions.}}
We resolve this question by extending Wang and Hayashi's single-letter formula to every finite-dimensional state--channel pair and proving an exponential strong converse.
Our proof separates the information carried by the local operations from that carried by the permutation.
Averaging over all permutations leaves at most a logarithmic number of bits of mutual information between the channel outputs and Bob's shares, so the loss per use vanishes.
We also study permutations as a distinct encoding resource.
For every budget on the number of permutations in the codebook, 
our single-letter formulas quantify both the capacity with permutations alone and the gain over product encoding.
Regularizing the semi-global formula gives the vanishing-error capacity under collective encoding.
Our main results are summarized in Table~\ref{tab:roadmap}.

\textbf{\textit{Notations.}}
All systems are finite dimensional. Capital letters denote quantum systems or classical registers. We set $d_A\coloneqq\dim A$ and $A^n\coloneqq A^{\otimes n}$. The marginal on $A$ is $\rho_A=\tr_B\rho_{AB}$. We represent pure states by rank-one projectors. A channel $\cN_{A\to B}$ is a completely positive trace-preserving (CPTP)~map. We denote the identity operator by $\1_A$ and the identity channel by $\id_A$. We use $\Ent$ for von Neumann or Shannon entropy, $h_2$ for binary entropy, and $\MI$ for mutual information.
The conditional entropy is $\Ent(A{\mid}B)\coloneqq\Ent(AB)-\Ent(B)$ and the conditional mutual information is $\MI(A{:}B{\mid}C)\coloneqq\Ent(A{\mid}C)-\Ent(A{\mid}BC)$. We omit the state subscript when the state is clear.
For an operator $T$, $\rank T$ is the dimension of its range. The support $\supp\xi$ of a state $\xi$ is spanned by its eigenvectors with positive eigenvalues.
We write $\Rel$ for relative entropy, with $\Rel(\xi\Vert\eta)\coloneqq+\infty$ unless $\supp\xi\subseteq\supp\eta$.
We denote expectation by $\bE$ and variance by $\Var$. Logarithms are binary. Rates and budgets are in bits per channel use.
In the limit under consideration, $f=O(g)$ means that $f/g$ remains bounded, and $f=o(g)$ means that $f/g\to0$. Table~\ref{tab:notation} lists the main symbols used across sections.

\begin{table}[!ht]
\manuscripttablestyle
\begin{tabularx}{\linewidth}{@{}l>{\raggedright\arraybackslash}Xr@{}}
\toprule
\tableheading{Symbol} & \tableheading{Meaning} & \tableheading{Location}\\
\midrule
$\rho_{E_AE_B},\,\cN_{A\to B}$ & Shared state and memoryless channel & Section~\ref{sec:model}\\
$M_n,\,R_n,\,\suc$ & Message count, rate, and average success probability & Section~\ref{sec:model}\\
$C_\rho^{\cF}(\cN)$ & Vanishing-error capacity under encoding strategy $\cF$ & Section~\ref{sec:model}\\
$C(\cN),\,\capa(\cN)$ & Unassisted and entanglement-assisted (BSST) capacities & Section~\ref{sec:model}\\
$\pi,\,\cP^\pi$ & Global permutation and its induced channel & Section~\ref{sec:hierarchy}\\
$\Pi_n,\,r$ & Set of permutations in the codebook and budget per use & Section~\ref{sec:hierarchy}\\
$\chi(\cN),\,\MI(\cN)$ & Holevo information and mutual information of the channel & Section~\ref{sec:local}\\
$P,\,X$ & Ensemble of local operations and register recording the letter & Section~\ref{sec:local}\\
$\omega^{\cE},\,\omega^{\id}$ & Bob's joint output states for $\cE$ and $\id$ & Equations~\eqref{eq:signals},~\eqref{eq:identitystate}\\
$\chi_\rho(\cN,P),\,\MI_\rho(\cN,P)$ & Holevo information and mutual information for $P$ & Equations~\eqref{eq:chiP}--\eqref{eq:IP}\\
$\bar\omega,\,J_\rho(\cN,P)$ & Mean output for $P$ and its residual correlation & Equations~\eqref{eq:ensemble},~\eqref{eq:JP}\\
$\chi_\rho(\cN),\,\MI_\rho(\cN)$ & Assisted Holevo and mutual information maximized over $P$ & Equations~\eqref{eq:introchi}--\eqref{eq:introcapacity}\\
$\MI_\rho(\cN;r)$ & Assisted mutual information with permutation budget $r$ & Equation~\eqref{eq:budgetmin}\\
$\chi_k,\,I_k$ & Assisted Holevo and mutual information for $k$ uses & Equations~\eqref{eq:blockinfo-chi-k}--\eqref{eq:blockinfo-mutual-k}\\
$\permstar$ & Minimum budget for the full semi-global capacity & Section~\ref{sec:cost}\\
\bottomrule
\end{tabularx}
\caption{\textbf{Overview of the notation used throughout this paper.}
For strategy $\cF$, we write $C_\rho^{\cF,\varepsilon}(\cN)$ for the capacity at error $\varepsilon$ and $C_\rho^{\cF,\dagger}(\cN)$ for the strong converse capacity.}
\label{tab:notation}
\end{table}

\textbf{\textit{Organization.}}
Section~\ref{sec:roadmap} introduces the communication model and the encoding hierarchy, 
defines the relevant information quantities, and relates them to the corresponding capacities.
Section~\ref{sec:encoders} proves the main theorem on semi-global encoding. 
Sections~\ref{sec:only} and~\ref{sec:budget} treat permutations alone and permutation budgets, respectively.
Section~\ref{sec:applications} characterizes when assistance improves on the one-use Holevo information
and quantifies the additional gain from permutations on pinching channels.
Section~\ref{sec:collective} derives the regularized formula for the collective capacity and examines when a single-letter formula is possible.
Section~\ref{sec:conclusions} concludes and presents the open questions.

\section{Communication model and main results}
\label{sec:roadmap}

Throughout this paper, we fix a finite-dimensional state--channel pair $(\rho_{E_AE_B},\cN_{A\to B})$,
where Alice holds $E_A$, Bob holds $E_B$, and $\cN$ is a one-way memoryless quantum channel from Alice to Bob.
We first define the bipartite-state-assisted classical capacity in terms of codes of increasing blocklength.
We then introduce five encoding strategies, from product to collective encoding, and compare the codebooks they allow.
To characterize the resulting capacities, we study the correlations that a single use of $\cN$ can establish with the aid of $\rho$.
Section~\ref{sec:directions} summarizes the single-letter formulas and exponential strong converses for the first four strategies, including the two cases with a permutation budget, and the regularized formula for the vanishing-error collective capacity.

\subsection{Communication model and classical capacity}
\label{sec:model}

\begin{figure}[!ht]
\centering
\includegraphics[trim=2pt 2pt 2pt 2pt]{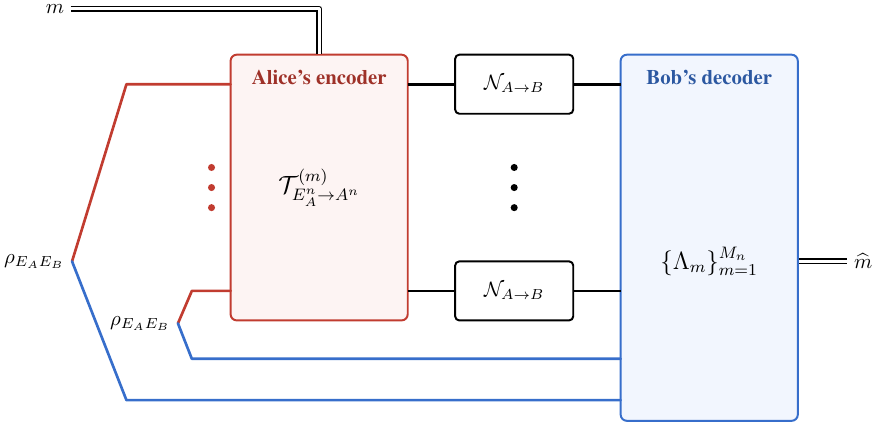}
\caption{\textbf{Bipartite-state-assisted quantum channel coding protocol of blocklength $n$.} To send $m$, Alice applies $\cT^{(m)}$ to her shares $E_A^n$ (red). Bob jointly measures the channel outputs $B^n$ and his shares $E_B^n$ (blue) to estimate $m$. Adapted from Wang and Hayashi~\cite[Figure~2]{WangHayashi2021}.}
\label{fig:code}
\end{figure}

At blocklength $n$, Alice and Bob share $n$ independent copies of $\rho$,
and Alice sends a classical message to Bob over $n$ uses of $\cN$.
The protocol in Figure~\ref{fig:code} uses no feedback or auxiliary communication.
The message $M$ is uniform on $\{1,\ldots,M_n\}$ and independent of the shared state. For each message $m$, Alice's encoder is a CPTP map $\cT^{(m)}:E_A^n\to A^n$. Bob performs a joint measurement $\{\Lambda_m\}_{m=1}^{M_n}$ on $B^nE_B^n$. His state for message $m$ and the average probability of correct decoding are
\begin{align}
 \omega_m^{(n)}&\coloneqq \left[(\cN^{\otimes n}\circ\cT^{(m)})\otimes\id_{E_B^n}\right](\rho^{\otimes n}),\label{eq:word}\\
 \suc&\coloneqq \frac1{M_n}\sum_m\tr\left(\Lambda_m\omega_m^{(n)}\right).
 \label{eq:success}
\end{align}
Alice's \emph{codebook} is the family of encoders $(\cT^{(m)})_{m=1}^{M_n}$. Together with Bob's measurement, it defines an $n$-use code of rate $R_n\coloneqq n^{-1}\log_2 M_n$.

An \emph{encoding strategy} $\cF=(\cF_n)_{n\ge1}$ specifies a set $\cF_n$ of admissible 
codebooks for each blocklength $n$.
A code is admissible under $\cF$ if and only if its codebook satisfies $(\cT^{(m)})_{m=1}^{M_n}\in\cF_n$.
Let $\varepsilon_n\coloneqq 1-\suc$ denote the average decoding error probability.
For $\varepsilon\in[0,1)$, a rate $R$ is achievable at error $\varepsilon$ if there exists a sequence of admissible codes with $\liminf_{n\to\infty} R_n\ge R$ and $\limsup_{n\to\infty}\varepsilon_n\le\varepsilon$.
The \emph{bipartite-state-assisted classical capacity} at error $\varepsilon$ is defined as
\begin{align}
 C_\rho^{\cF,\varepsilon}(\cN)
 &\coloneqq\sup\left\{\liminf_{n\to\infty} R_n\,\middle|\,
             \limsup_{n\to\infty}\varepsilon_n\le\varepsilon\right\},
 \label{eq:operational}
\end{align}
where the supremum runs over all sequences of codes admissible under $\cF$.

The \emph{weak converse capacity}, or simply the capacity, is the supremum of rates achievable with vanishing error.
The \emph{strong converse capacity} is the threshold above which the error must converge 
to one~\cite{HayashiNagaoka2003}.
For the same class of admissible code sequences, these two asymptotic error criteria give
\begin{align}
 C_\rho^{\cF}(\cN)
 &\coloneqq C_\rho^{\cF,0}(\cN)
 =\sup\left\{\liminf_{n\to\infty}R_n\,\middle|\,
             \lim_{n\to\infty}\varepsilon_n=0\right\}, \label{eq:weakcapacity}\\
 C_\rho^{\cF,\dagger}(\cN)
 &\coloneqq\sup\left\{\liminf_{n\to\infty}R_n\,\middle|\,
             \liminf_{n\to\infty}\varepsilon_n<1\right\}. \label{eq:strongcapacity}
\end{align}
For each fixed $\varepsilon<1$, Equation~\eqref{eq:operational} requires the success probability to stay bounded away from zero for all sufficiently large $n$.
Equation~\eqref{eq:strongcapacity} requires such a bound only along a subsequence, so the success probability may approach zero along another subsequence.
Together with monotonicity in the error tolerance, this gives, for $\varepsilon\in[0,1)$,
\begin{align}
 C_\rho^{\cF}(\cN)
 &\le C_\rho^{\cF,\varepsilon}(\cN)
 \le \lim_{\delta\to 1} C_\rho^{\cF,\delta}(\cN)
 \le C_\rho^{\cF,\dagger}(\cN). \label{eq:capacitybounds}
\end{align}

The state--channel pair $(\rho,\cN)$ has the \emph{strong converse property} under $\cF$ if $C_\rho^{\cF}(\cN)=C_\rho^{\cF,\dagger}(\cN)$.
Equivalently, every admissible code sequence with $\liminf_{n\to\infty}R_n>C_\rho^{\cF}(\cN)$ satisfies $\suc\to0$.
By Equation~\eqref{eq:capacitybounds}, the capacity then remains unchanged for every fixed error tolerance below one.
The strong converse is \emph{exponential} if, for each $R>C_\rho^{\cF}(\cN)$, there exists $c>0$ such that $\suc\le 2^{-cn}$ for all sufficiently large $n$ and all admissible codes with $R_n\ge R$.
To establish equality of the three capacities at a proposed threshold, it suffices to achieve every lower rate with vanishing error and prove this uniform bound at every higher rate.
Indeed, if the lower limit of the code rates exceeds the threshold, choose $R$ strictly between them.
The bound forces $\varepsilon_n\to1$ along the entire sequence, excluding even the subsequences allowed by Equation~\eqref{eq:strongcapacity}.

For comparison, we recall the \emph{unassisted classical capacity} $C(\cN)$~\cite{Holevo1998,SchumacherWestmoreland1997} and the \emph{BSST capacity} $\capa(\cN)$ with unlimited entanglement assistance~\cite{BSST1999,BSST2002}.
In terms of the channel information quantities defined in Section~\ref{sec:local},
\begin{align}
 C(\cN)&=\sup_{k\ge1}\frac{\chi(\cN^{\otimes k})}{k}, \label{eq:unassistedcapacity}\\
 \capa(\cN)&=\MI(\cN). \label{eq:bsstcapacity}
\end{align}
Without assistance, Alice may entangle inputs across uses, so the formula involves the Holevo information $\chi$ of blocks of arbitrary length.
With unlimited assistance, the mutual information $\MI$ of a single channel use suffices.
With one copy of a prescribed state $\rho$ per use, the attainable rate also depends on how Alice may process her shares.

\subsection{Encoding hierarchy}
\label{sec:hierarchy}

\begin{figure}[!htb]
\centering
\begingroup
  \subcaptionlistentry{Product encoding}\label{fig:encoder-product}%
  \subcaptionlistentry{Permutation-only encoding}\label{fig:encoder-permutation}%
  \subcaptionlistentry{Semi-global encoding}\label{fig:encoder-semi-global}%
  \subcaptionlistentry{Collective encoding}\label{fig:encoder-collective}%
\endgroup%
\includegraphics[trim=2pt 2pt 2pt 2pt,width=\linewidth]{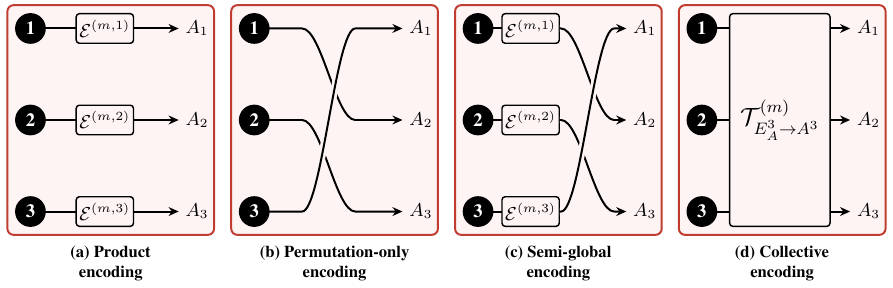}
\caption{\textbf{The semi-global encoder in (c) combines the local operations in (a) with the permutation in (b).}
The numbered circles represent Alice's shares ($E_A=A$). For the message shown in~(b) and~(c), shares $3,1,2$ supply channel inputs $A_1,A_2,A_3$, respectively. In~(d), each input may depend on all three shares.}
\label{fig:encoders}
\end{figure}

We allow Bob to decode jointly and vary only Alice's encoding strategy $\cF$ in Equation~\eqref{eq:operational}.
Even when Alice processes her shares separately, a global permutation of the inputs changes which channel output is paired with each of Bob's shares.
For example, consider dense coding with two copies of a Bell state and a noiseless qubit channel.
Alice encodes a bit by applying either the identity permutation or a swap to her two qubits.
The two outputs alone are maximally mixed in either case.
Bob projects the first output and his first qubit onto the shared Bell state.
The test accepts with certainty for the identity permutation and with probability $1/4$ for the swap, when the tested qubits come from different pairs.
By declaring a swap exactly when the test rejects, Bob achieves an average success probability of $7/8$.
We therefore treat \emph{global permutations as an encoding resource} distinct from local operations.
The five encoding strategies below differ in how Alice may process and permute her shares.
Figure~\ref{fig:encoders} illustrates four of them.

\summary{Product encoding.}
As shown in Figure~\ref{fig:encoders}(\subref{fig:encoder-product}), Alice processes each share separately and sends the resulting system from share $i$ through channel use $i$.
For message $m$, her \emph{local operation} on share $i$ is a CPTP map $\cE^{(m,i)}_{E_A\to A}$.
Since the channel uses are identical, Bob can undo any fixed permutation of the outputs. 
We may therefore write Alice's product encoder for message $m$ as
\begin{align}
 \cT^{(m)}&=\bigotimes_{i=1}^n\cE^{(m,i)}_{E_A\to A}.
 \label{eq:product-encoder}
\end{align}
The pairing of the outputs with Bob's shares is independent of $m$, so only the local operations can convey information.
We denote the product capacity at error $\varepsilon$ by $C_\rho^{\otimes,\varepsilon}(\cN)$.

\summary{Permutation-only encoding.}
When $E_A=A$, Alice can encode $m$ solely by permuting her shares, as in Figure~\ref{fig:encoders}(\subref{fig:encoder-permutation}).
Let $S_n$ be the symmetric group on $n$ positions. For $\pi\in S_n$, the permutation channel $\cP^\pi_{A^n\to A^n}$ moves factor $i$ to position $\pi(i)$.
Its action on product operators, $\cP^\pi(\bigotimes_i T_i)=\bigotimes_j T_{\pi^{-1}(j)}$, determines the channel by linearity.
For message $m$, Alice uses
\begin{align}
 \cT^{(m)}&=\cP^{\pi_m}_{A^n\to A^n},\qquad \pi_m\in S_n.
 \label{eq:permutation-only-encoder}
\end{align}
As in the example with two Bell pairs, the joint state of the channel outputs alone is independent of $m$.
Only their correlations with Bob's retained shares can reveal which permutation Alice applied.
We denote the permutation-only capacity at error $\varepsilon$ by $C_\rho^{\pi,\varepsilon}(\cN)$.

With product encoding, Alice can vary the local operations from message to message while keeping the permutation fixed.
With permutation-only encoding, she can vary the permutation while leaving each share unchanged.
Allowing both the local operations and the permutation to depend on the message leads naturally to \emph{semi-global encoding}.

\summary{Semi-global encoding.}
The encoder in Figure~\ref{fig:encoders}(\subref{fig:encoder-semi-global}) applies the local operations in Equation~\eqref{eq:product-encoder} and then permutes the resulting inputs as in Equation~\eqref{eq:permutation-only-encoder}.
The semi-global encoder of Wang and Hayashi~\cite[Section~III-A, Equation~(20)]{WangHayashi2021} has the form
\begin{align}
 \cT^{(m)}&=\cP^{\pi_m}_{A^n\to A^n}\circ\bigotimes_{i=1}^n\cE^{(m,i)}_{E_A\to A},\qquad \pi_m\in S_n.
 \label{eq:semi-global-encoder}
\end{align}
Alice can now encode information both in the local operations and in the pairing of the outputs with Bob's shares.
Bob knows the codebook but receives no separate permutation label.\footnote{Wang and Hayashi~\cite[Definition~12]{WangHayashi2021} use the superscript $\pi$ for semi-global encoding.
We reserve $\pi$ for permutation-only encoding and write $C_\rho^{\otimes\pi,\varepsilon}(\cN)$ for the semi-global capacity at error $\varepsilon$.
Here $\otimes\pi$ denotes local operations followed by a global permutation.}

Equation~\eqref{eq:semi-global-encoder} covers every finite composition of local operations and global permutations, even when they are interleaved~\cite[Appendix~F]{WangHayashi2021}. To see this, suppose Alice applies a permutation $\pi$ followed by local operations. The operation at position $\pi(i)$ then acts on input $i$, so Alice can apply it to that input before the permutation. Repeating this exchange moves all permutations to the end, where they combine into $\pi_m$. The successive operations on each share $i$ compose to a single local operation $\cE^{(m,i)}$.

\summary{Permutation-constrained semi-global encoding.}
Alice uses the encoder in Figure~\ref{fig:encoders}(\subref{fig:encoder-semi-global}).
A budget of $r$ bits per channel use limits the number of distinct global permutations allowed in a codebook.
Let $\Pi_n\coloneqq\{\pi_m:1\le m\le M_n\}$ be the set of permutations in Equation~\eqref{eq:semi-global-encoder}.
Each permutation counts once, regardless of how many messages use it or which local operations accompany it.
The codebook is admissible if and only if Alice can choose the permutations so that
\begin{align}
 \frac{1}{n}\log_2|\Pi_n|&\le r,\qquad r\ge0. \label{eq:introconstraint}
\end{align}
The two permutations in the Bell-pair example cost half a bit per use, and allowing all $n$ cyclic shifts costs $(\log_2 n)/n$ bits per use.
At $r=0$, all messages use the same permutation, so we recover product encoding regardless of how many swaps that permutation requires.
We denote the capacity at error $\varepsilon$ by $C_\rho^{\otimes\pi,\varepsilon}(\cN,r)$.
If $E_A=A$ and all local operations are the identity, the same constraint gives the permutation-only capacity $C_\rho^{\pi,\varepsilon}(\cN,r)$.
At $r=0$, a permutation-only encoder uses a single permutation and conveys no information.

\summary{Collective encoding.}
In Figure~\ref{fig:encoders}(\subref{fig:encoder-collective}), a single operation acts jointly on all of Alice's shares.
For each message $m$, Alice may choose any CPTP map $\cT^{(m)}:E_A^n\to A^n$.
Since this map can incorporate any global permutation of the inputs, a separate permutation step cannot increase the capacity.
We write $C_\rho^{\varepsilon}(\cN)$ for the collective capacity at error $\varepsilon$.

\begin{figure}[!htb]
\centering
\includegraphics[trim=2pt 2pt 2pt 2pt]{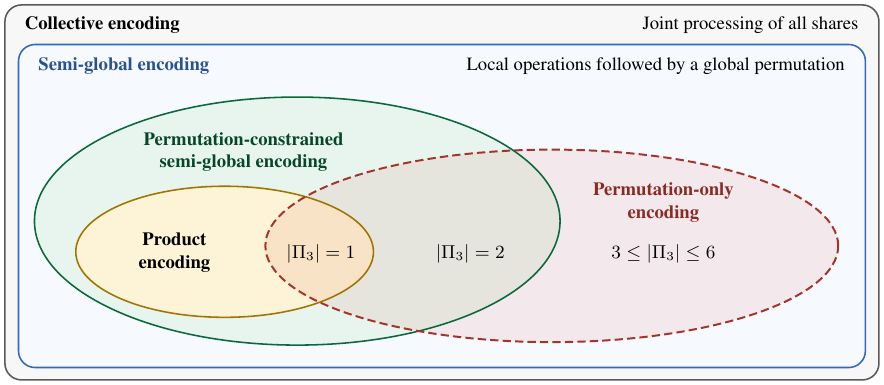}
\caption{\textbf{Local operations and global permutations give rise to a hierarchy of encoding strategies.}
Here $|\Pi_n|$ counts the distinct global permutations in a codebook of blocklength $n$.
For $E_A=A$ and $n=3$, a budget of $r=1/3$ bit per use gives $|\Pi_3|\le2$.
When $|\Pi_3|=1$, Bob can undo the common permutation.
A permutation-only code (dashed ellipse) then conveys no information.
A semi-global code can still use message-dependent local operations.}
\label{fig:hierarchy}
\end{figure}

\summary{Relations among the capacities.}
Enlarging the set of admissible codebooks cannot reduce the capacity.
For every $\varepsilon\in[0,1)$ and $r\ge0$, the inclusions in Figure~\ref{fig:hierarchy} therefore imply
\begin{align}
 C_\rho^{\otimes,\varepsilon}(\cN)=C_\rho^{\otimes\pi,\varepsilon}(\cN,0)
 &\le C_\rho^{\otimes\pi,\varepsilon}(\cN,r)
 \le C_\rho^{\otimes\pi,\varepsilon}(\cN)
 \le C_\rho^{\varepsilon}(\cN).
 \label{eq:roadmap}
\end{align}
When $E_A=A$, the same inclusions give $C_\rho^{\pi,\varepsilon}(\cN,r)\le C_\rho^{\otimes\pi,\varepsilon}(\cN,r)$ and $C_\rho^{\pi,\varepsilon}(\cN)\le C_\rho^{\otimes\pi,\varepsilon}(\cN)$.

The encoding hierarchy establishes general relations among the capacities.
To evaluate these capacities for a given state--channel pair, we next quantify the correlations that a single use of $\cN$ can establish with the aid of the preshared state $\rho$.

\subsection{Information quantities}
\label{sec:local}

A channel output can be correlated with a classical label, a quantum reference, or both.
Following Wang and Hayashi~\cite[Section~II-B]{WangHayashi2021}, we quantify these correlations for one use of $\cN$.

\summary{Channel information quantities.}
The \emph{Holevo information} $\chi(\cN)$ is the maximum mutual information between the output $B$ and the classical label $X$ of an input ensemble $\{p_x,\tau_A^x\}_x$.
The \emph{mutual information} $\MI(\cN)$ of the channel is the corresponding maximum for a quantum reference $R$.
Taking $d_R=d_A$ and letting $\varphi_{RA}$ range over pure states, we write
\begin{align}
 \chi(\cN)&\coloneqq\max_{\{p_x,\tau_A^x\}_x}\MI(X{:}B)_\sigma,
 &\sigma_{XB}&\coloneqq\sum_x p_x\ketbra{x}_X\otimes\cN(\tau_A^x),\label{eq:channelchi}\\
 \MI(\cN)&\coloneqq\max_{\varphi_{RA}\ \mathrm{pure}}\MI(R{:}B)_\eta,
 &\eta_{RB}&\coloneqq(\id_R\otimes\cN)(\varphi_{RA}).
 \label{eq:channelmi}
\end{align}
Equation~\eqref{eq:unassistedcapacity} uses $\chi(\cN^{\otimes k})$ for arbitrary $k$, whereas Equation~\eqref{eq:bsstcapacity} uses $\MI(\cN)$ for a single channel use.

\begin{figure}[!htb]
\centering
\begingroup
  \subcaptionlistentry{One channel use}\label{fig:info-circuit}%
  \subcaptionlistentry{Holevo information}\label{fig:info-chi}%
  \subcaptionlistentry{Mutual information}\label{fig:info-mi}%
  \subcaptionlistentry{Residual correlation}\label{fig:info-residual}%
\endgroup%
\includegraphics[trim=2pt 2pt 2pt 2pt,width=\linewidth]{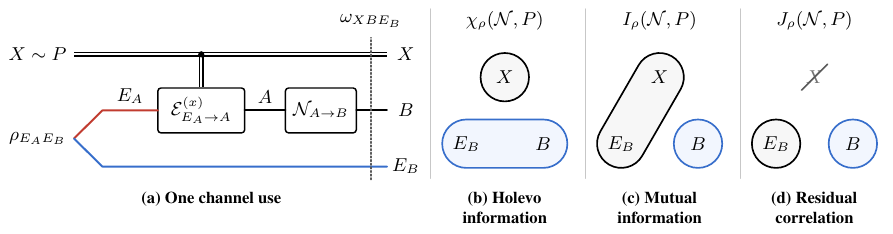}
\caption{\textbf{The same joint state determines all three
bipartite-state-assisted channel information quantities.}
(a)~The classical register $X$ (double line) controls Alice's local operation.
In $X\sim P$, $P$ denotes the ensemble's probability distribution, so $\Pr\{X=x\}=P(x)$.
The joint state at the dotted line is $\omega_{XBE_B}$. Bob holds only $BE_B$.
(b)--(d)~Each outline marks one argument of the mutual information.
In (d), discarding $X$ leaves $BE_B$ in the mean state $\bar\omega$.}
\label{fig:assisted-information}
\end{figure}

\summary{Bipartite-state-assisted channel information quantities.}
Fix a shared state $\rho_{E_AE_B}$. If Alice applies a local operation $\cE_{E_A\to A}$ and sends $A$ through $\cN$, Bob receives $B$ and retains $E_B$. His joint state is
\begin{align}
 \omega^{\cE}_{BE_B}&\coloneqq \left[(\cN\circ\cE)\otimes\idB\right](\rho).
 \label{eq:signals}
\end{align}
In Figure~\ref{fig:assisted-information}(\subref{fig:info-circuit}), Alice chooses among the operations in a finite ensemble $P\coloneqq\{P(x),\cE^{(x)}_{E_A\to A}\}_x$.
With probability $P(x)$, she records the \emph{local letter} $x$ in $X$ and applies $\cE^{(x)}$.
For $\cE=\cE^{(x)}$, we write $\omega^x$ for Bob's conditional state $\omega^{\cE}$. Then
\begin{align}
 \omega_{XBE_B}&\coloneqq \sum_x P(x)\ketbra{x}_X\otimes\omega^x,&
 \bar\omega&\coloneqq \sum_x P(x)\omega^x.
 \label{eq:ensemble}
\end{align}

For fixed $\rho$, $\cN$, and $P$, we can group $E_B$ with either $B$ or $X$.
The first choice gives the Holevo information $\chi_\rho(\cN,P)$ in Figure~\ref{fig:assisted-information}(\subref{fig:info-chi}), and the second gives the mutual information $\MI_\rho(\cN,P)$ in Figure~\ref{fig:assisted-information}(\subref{fig:info-mi}).\footnote{Equation~\eqref{eq:IP} also admits an entropy-gain interpretation related to the formula of Zhuang, Zhu, and Shor~\cite[Theorem~1]{ZhuangZhuShor2017}.
Let $W$ purify $\rho$. Initially, $E_AW$ has entropy $\Ent(\rho_{E_B})$.
For each letter $x$, $W$ and the environment of a Stinespring dilation of $\cN\circ\cE^{(x)}$ together purify $\omega^x$ and have entropy $\Ent(\omega^x)$.
Subtracting the average entropy gain from $\Ent(\bar\omega_B)$ gives $\MI_\rho(\cN,P)$.
The communication protocol requires no access to $W$.}
Every local operation leaves Bob's share in the state $\rho_{E_B}$, so $\omega_{XE_B}=\omega_X\otimes\rho_{E_B}$. We therefore have
\begin{align}
 \chi_\rho(\cN,P)&\coloneqq \MI(X{:}BE_B)_\omega
 =\Ent(\bar\omega)-\sum_xP(x)\Ent(\omega^x),\label{eq:chiP}\\
 \MI_\rho(\cN,P)&\coloneqq \MI(XE_B{:}B)_\omega
 =\Ent(\bar\omega_B)+\Ent(\rho_{E_B})-\sum_xP(x)\Ent(\omega^x).
 \label{eq:IP}
\end{align}
In Figure~\ref{fig:assisted-information}(\subref{fig:info-residual}), we discard $X$. The output $B$ can still be correlated with Bob's share $E_B$.
We call their mutual information in the mean state $\bar\omega$ the \emph{residual correlation} and write
\begin{align}
 J_\rho(\cN,P)&\coloneqq\Jav=\Rel(\bar\omega\Vert\bar\omega_B\otimes\rho_{E_B}).
 \label{eq:JP}
\end{align}
The residual correlation depends on $P$ only through the average local operation $\sum_xP(x)\cE^{(x)}$.
Since $X$ and $E_B$ are independent, $\chi_\rho(\cN,P)=\MI(X{:}B{\mid}E_B)_\omega$.
Expanding $\MI_\rho(\cN,P)$ by the chain rule gives the decomposition of Wang and Hayashi~\cite[Lemma~4]{WangHayashi2021},
\begin{align}
 \MI_\rho(\cN,P)&=\MI(B{:}E_B)_{\bar\omega}+\MI(X{:}B{\mid}E_B)_\omega
     =\chi_\rho(\cN,P)+J_\rho(\cN,P).
 \label{eq:introsplit}
\end{align}

\summary{Optimized channel information quantities.}
Maximizing over $P$ varies both the local operations and their probabilities while keeping $\rho$ and $\cN$ fixed.
This gives the \emph{$\rho$-assisted Holevo information} and the \emph{$\rho$-assisted mutual information} of $\cN$~\cite[Definition~1 and Remark~2]{WangHayashi2021},
\begin{align}
 \chi_\rho(\cN)&\coloneqq\max_P\chi_\rho(\cN,P), \label{eq:introchi}\\
 \MI_\rho(\cN)&\coloneqq\max_P\MI_\rho(\cN,P)
 =\max_P\left[\chi_\rho(\cN,P)+J_\rho(\cN,P)\right].
 \label{eq:introcapacity}
\end{align}
The maximizing ensembles may differ. For every state--channel pair, the two assisted quantities satisfy
\begin{align}
 \chi(\cN)&\le\chi_\rho(\cN)\le\MI_\rho(\cN)\le\MI(\cN).
 \label{eq:infohierarchy}
\end{align}
For the first inequality, Alice can discard $E_A$ and prepare any ensemble in Equation~\eqref{eq:channelchi}, leaving $E_B$ independent of $XB$.
Wang and Hayashi~\cite[Propositions~5 and~6]{WangHayashi2021} proved the last two inequalities.
The second follows from Equation~\eqref{eq:introsplit} and $J_\rho(\cN,P)\ge0$.
For the third, let $\varphi_{RA}$ purify the mean channel input.
The state on $AXE_B$ just before transmission extends this input and can therefore be obtained by applying a channel to $R$.
Data processing gives $\MI_\rho(\cN,P)\le\MI(R{:}B)_\eta\le\MI(\cN)$, with $\eta$ as in Equation~\eqref{eq:channelmi}.

\summary{Finite ensembles suffice.}
Each maximum in Equations~\eqref{eq:introchi} and~\eqref{eq:introcapacity} is attained with at most $(d_B\rank\rho_{E_B})^2+1$ local operations.
Both objectives are continuous in the pair $(\bar\omega,\sum_xP(x)\Ent(\omega^x))$.
The feasible pairs form a compact convex hull by compactness of the set of local operations and continuity of entropy.
Since $\bar\omega$ has trace one on $B\otimes\supp\rho_{E_B}$, the pair has at most $(d_B\rank\rho_{E_B})^2$ real coordinates.
Carath\'eodory's theorem gives the bound.

\summary{Special cases and information quantities for block channels.}
For permutation-only encoding, $E_A=A$ and $P$ consists of the identity operation alone.
The record $X$ is constant, so the mean state in Figure~\ref{fig:assisted-information}(\subref{fig:info-residual}) is
\begin{align}
 \bar\omega_{BE_B}&=\omega^{\id}_{BE_B}=(\cN\otimes\idB)(\rho).
 \label{eq:identitystate}
\end{align}
The factorization $\omega_{XBE_B}=\omega_X\otimes\omega^{\id}_{BE_B}$ gives
\begin{align}
 \chi_\rho(\cN,P)&=\MI(X{:}BE_B)_\omega=0,\label{eq:identityinfo-chi}\\
 \MI_\rho(\cN,P)&=J_\rho(\cN,P)=\MI(B{:}E_B)_{\omega^{\id}}.
 \label{eq:identityinfo-mutual}
\end{align}
If the shared pure state $\rho_{AE_B}$ attains the maximum in Equation~\eqref{eq:channelmi} with $E_B$ as the reference $R$, then $\MI_\rho(\cN,P)$ and $J_\rho(\cN,P)$ both equal the channel mutual information $\MI(\cN)$.

We now allow Alice to choose both the local operations and the permutation.
For fixed $P$, Equation~\eqref{eq:introsplit} separates the local contribution $\chi_\rho(\cN,P)$ from the residual correlation $J_\rho(\cN,P)$.
Since Equation~\eqref{eq:introconstraint} limits the permutation index to $r$ bits per use, we propose capping only the residual term at $r$.
Writing the budget after a semicolon, we define
\begin{align}
 \MI_\rho(\cN;r)&\coloneqq\max_P\left[\chi_\rho(\cN,P)+\min\{r,J_\rho(\cN,P)\}\right] 
=\max_P\min\{\chi_\rho(\cN,P)+r,\MI_\rho(\cN,P)\}. \label{eq:budgetmin}
\end{align}
Both terms in the minimum use the same ensemble. At zero budget, $\MI_\rho(\cN;0)=\chi_\rho(\cN)$.
The full value $\MI_\rho(\cN)$ is attained once $J_\rho(\cN,P)\le r$ for some maximizing ensemble in Equation~\eqref{eq:introcapacity}.

For a block of $k$ uses, each letter specifies a joint operation from $E_A^k$ to $A^k$. Equations~\eqref{eq:introchi} and~\eqref{eq:introcapacity} then give the block quantities
\begin{align}
 \chi_k&\coloneqq\chi_{\rho^{\otimes k}}(\cN^{\otimes k}), \label{eq:blockinfo-chi-k}\\
 I_k&\coloneqq\MI_{\rho^{\otimes k}}(\cN^{\otimes k}). \label{eq:blockinfo-mutual-k}
\end{align}
The corresponding quantities per channel use are $\chi_k/k$ and $I_k/k$.

\subsection{Summary of main results}
\label{sec:directions}

Table~\ref{tab:roadmap} summarizes our main results by encoding strategy and indicates where each is proved.
Our principal result, Theorem~\ref{thm:capacity}, identifies the semi-global capacity under all three error criteria of Section~\ref{sec:model} with a single information quantity evaluated on one copy of $\rho$ and one use of $\cN$.
For every finite-dimensional state--channel pair and every $0\le\varepsilon<1$,
\begin{align}
 \underbrace{C_\rho^{\otimes\pi,\varepsilon}(\cN)
 = C_\rho^{\otimes\pi}(\cN)
 = C_\rho^{\otimes\pi,\dagger}(\cN)}_{\text{fixed-error, vanishing-error, and strong converse capacities}}
 &=\underbrace{\quad\vphantom{C_\rho^{\otimes\pi,\dagger}}\MI_\rho(\cN)\quad}_{\text{information quantity}}.
 \label{eq:maincorrespondence}
\end{align}
We thus extend the single-letter formula of Wang and Hayashi~\cite[Theorem~19]{WangHayashi2021} from pure states to all bipartite states, resolving their open problem~\cite[Section~VII]{WangHayashi2021}.
We also prove that the probability of correct decoding decays \emph{exponentially} at every rate above $\MI_\rho(\cN)$.

\begin{table}[!htbp]
\manuscripttablestyle
\begin{tabular*}{\linewidth}{@{\extracolsep{\fill}}lr@{}c@{}lll@{}}
\toprule
\tableheading{Encoding strategy} & \tableheading{Capacity} & & \tableheading{Information quantity} & \tableheading{Strong converse} & \tableheading{Reference}\\
\midrule
\textbf{Semi-global} & $C_\rho^{\otimes\pi,\varepsilon}(\cN)$ & $=$ & $\MI_\rho(\cN)$ &
Exponential & \makecell[l]{Theorem~\ref{thm:capacity}\\Section~\ref{sec:encoders}}\\
\addlinespace[4pt]
\textbf{Product} & $C_\rho^{\otimes,\varepsilon}(\cN)$ & $=$ & $\chi_\rho(\cN)$ &
Exponential & \makecell[l]{Corollary~\ref{cor:productsc}\\Section~\ref{sec:budget}}\\
\addlinespace[4pt]
\textbf{Permutation-only} & $C_\rho^{\pi,\varepsilon}(\cN)$ & $=$ & $\MI(B{:}E_B)_{\omega^{\id}}$ &
Exponential & \makecell[l]{Theorem~\ref{thm:permonly}\\Section~\ref{sec:only}}\\
\addlinespace[4pt]
\makecell[l]{\textbf{Permutation-only}\\At most $2^{nr}$ permutations} &
$C_\rho^{\pi,\varepsilon}(\cN,r)$ & $=$ & $\min\{r,\MI(B{:}E_B)_{\omega^{\id}}\}$ &
Exponential & \makecell[l]{Corollary~\ref{cor:permbudget}\\Section~\ref{sec:budget}}\\
\addlinespace[4pt]
\makecell[l]{\textbf{Semi-global}\\At most $2^{nr}$ permutations} &
$C_\rho^{\otimes\pi,\varepsilon}(\cN,r)$ & $=$ & $\MI_\rho(\cN;r)$ &
Exponential & \makecell[l]{Theorem~\ref{thm:budget}\\Section~\ref{sec:budget}}\\
\addlinespace[4pt]
\textbf{Collective} & $C_\rho(\cN)$ & $=$ & $\displaystyle\sup_{k\ge1} I_k/k$ &
\textemdash & \makecell[l]{Theorem~\ref{thm:regularization}\\Section~\ref{sec:collective}}\\
\bottomrule
\end{tabular*}
\caption{%
\textbf{Single-letter formulas for bipartite-state-assisted classical capacity with local operations and global permutations.} 
We fix the state--channel pair $(\rho_{E_AE_B},\cN_{A\to B})$ and vary Alice's encoding strategy.
Permutation-only encoding requires $E_A=A$, with $\omega^{\id}=(\cN\otimes\idB)(\rho)$. 
Rates and budgets are in bits per channel use, with $r\ge0$.
The first five strategies satisfy the exponential strong converse, 
and their capacity formulas hold for every $0\le\varepsilon<1$.}
\label{tab:roadmap}
\end{table}

We further derive new single-letter capacity formulas that quantify the contribution of global permutations as an encoding resource distinct from local operations.
When $E_A=A$, Theorem~\ref{thm:permonly} gives the capacity with permutations alone as $\MI(B{:}E_B)_{\omega^{\id}}$.
With local operations, Equation~\eqref{eq:maincorrespondence} gives a gain of $\MI_\rho(\cN)-\chi_\rho(\cN)$ over the product capacity $\chi_\rho(\cN)$ established by Wang and Hayashi~\cite[Proposition~15]{WangHayashi2021}.
A budget of $r$ bits per use permits at most $2^{nr}$ distinct global permutations in a codebook of blocklength $n$.
For every $r\ge0$, we determine the permutation-only capacity under this constraint in Corollary~\ref{cor:permbudget} and the semi-global capacity in Theorem~\ref{thm:budget}.
For a fixed ensemble $P$ of local operations, permutations add $\min\{r,J_\rho(\cN,P)\}$ bits per use to the rate $\chi_\rho(\cN,P)$.
The least budget needed for the full gain is the minimum residual correlation $J_\rho(\cN,P)$ among all ensembles attaining $\MI_\rho(\cN)$.
\emph{We thus fully characterize, both qualitatively and quantitatively, how global permutations contribute to bipartite-state-assisted classical capacity with local operations.}

For unrestricted collective encoding, Theorem~\ref{thm:regularization} gives the vanishing-error capacity by regularizing the semi-global formula.
Whether the collective capacity admits a single-letter formula for every finite-dimensional state--channel pair remains open.

\section{Single-letter formula for the semi-global capacity}
\label{sec:encoders}

Wang and Hayashi~\cite[Lemma~18]{WangHayashi2021} established the strong converse bound $\MI_\rho(\cN)$ for semi-global encoding with any shared state. They proved achievability for pure states~\cite[Lemma~17 and Theorem~19]{WangHayashi2021} and, for a class of covariant channels, for arbitrary states~\cite[Proposition~27 and Remark~28]{WangHayashi2021}. We prove achievability for every finite-dimensional state--channel pair and establish an exponential strong converse.

\begin{theorem}[Single-letter capacity and exponential strong converse\newresult]\label{thm:capacity}
Let $\rho_{E_AE_B}$ be any bipartite state and $\cN_{A\to B}$ any memoryless quantum channel on finite-dimensional systems. For every $0\le\varepsilon<1$, the bipartite-state-assisted classical capacity with local operations and global permutations satisfies
\begin{align}\label{eq:permutationcapacity}
  C_\rho^{\otimes\pi,\varepsilon}(\cN)
= C_\rho^{\otimes\pi}(\cN)
= C_\rho^{\otimes\pi,\dagger}(\cN)
= \MI_\rho(\cN),
\end{align}
where $\MI_\rho(\cN)$ is defined in Equation~\eqref{eq:introcapacity}.
For every $R>\MI_\rho(\cN)$ there is a $c>0$ such that every code of the form given in Equation~\eqref{eq:semi-global-encoder} with $M_n\ge 2^{nR}$ satisfies $\suc\le 2^{-cn}$.
\end{theorem}

\summary{Proof sketch for Theorem~\ref{thm:capacity}.}
For any fixed permutation, $n$ independent letters drawn from $P$ contribute $n\chi_\rho(\cN,P)$ bits of Holevo information.
After averaging over the letters, $B^n$ and $E_B^n$ share $nJ_\rho(\cN,P)$ bits of mutual information.
Averaging uniformly over all permutations leaves only $O(\log_2 n)$ bits.
Since neither marginal changes, the decrease in mutual information equals the Holevo information carried by the permutation.
Section~\ref{sec:permonly} uses this bound to achieve every rate below $\MI_\rho(\cN)=\max_P\left[\chi_\rho(\cN,P)+J_\rho(\cN,P)\right]$ by coding over independent blocks.

For the converse, we choose a product reference state invariant under permutations of $B^n$.
Undoing each permutation restores a product signal without changing the reference.
Section~\ref{sec:capconverse} uses additivity of the sandwiched R\'enyi divergence to prove exponential decay of the success probability above $\MI_\rho(\cN)$.

\subsection{Achievability for arbitrary shared states}
\label{sec:permonly}

Fix a finite ensemble $P$ of local operations. We treat a string of local letters and a permutation as a single input to a classical--quantum channel. Bob receives no separate permutation label.

\summary{Information in a block.}
Draw the local letters $X^n$ from $P^{\otimes n}$. Independently, draw the permutation $\Pi$ from a distribution $p$ on $S_n$. We first compute the Holevo information for a general $p$ to see why the uniform distribution is optimal. Since the channel uses are identical, applying $\cP^{\pi}_{A^n\to A^n}$ before transmission is equivalent to applying $\cP^{\pi}_{B^n\to B^n}$ afterwards. For permutation channels, we suppress the identity on the retained shares. The signal for $(x^n,\pi)$ on $B^nE_B^n$ is
\begin{align}
 \omega^{x^n,\pi}&\coloneqq \cP^{\pi}_{B^n\to B^n}\left(\bigotimes_{i=1}^n\omega^{x_i}\right). \label{eq:superletter}
\end{align}
For fixed $\pi$, the permutation channel preserves the Holevo information of the local letters, so
\begin{align}
 \MI(X^n{:}B^nE_B^n{\mid}\Pi)&=n\chi_\rho(\cN,P). \label{eq:conditionalHSW}
\end{align}
We condition on $\Pi$ only to apply the chain rule. For the other term, $\MI(\Pi{:}B^nE_B^n)$, averaging over the letters at fixed $\pi$ gives $\cP^{\pi}_{B^n\to B^n}(\bar\omega^{\otimes n})$.

To include permutation-only encoding in the same calculation, take an arbitrary state $\eta_{BE_B}$ in place of $\bar\omega$. The permutation ensemble consists of the signals $\cP^{\pi}_{B^n\to B^n}(\eta^{\otimes n})$ with probabilities $p(\pi)$. Its mean and Holevo information are
\begin{align}
 \Omega_{n,p}&\coloneqq \sum_\pi p(\pi)\cP^{\pi}_{B^n\to B^n}(\eta^{\otimes n}),\label{eq:permean}\\
 \MI(\Pi{:}B^nE_B^n)&= \Ent(\Omega_{n,p})-n\Ent(\eta)
 =n\MI(B{:}E_B)_\eta-\MI(B^n{:}E_B^n)_{\Omega_{n,p}}.
 \label{eq:permholevo}
\end{align}
The identity follows because every signal has entropy $n\Ent(\eta)$ and the mean has marginals $\eta_B^{\otimes n}$ and $\eta_{E_B}^{\otimes n}$.
Taking $\eta=\bar\omega$ and applying the chain rule together with Equation~\eqref{eq:conditionalHSW} gives
\begin{align}
 \MI(X^n\Pi{:}B^nE_B^n)&=n\chi_\rho(\cN,P)+\MI(\Pi{:}B^nE_B^n)
 =n\MI_\rho(\cN,P)-\MI(B^n{:}E_B^n)_{\Omega_{n,p}}. \label{eq:blockidentity}
\end{align}
Thus all that remains is to make the last term sublinear in $n$. A uniform permutation minimizes this term. Indeed, further averaging any $\Omega_{n,p}$ over all permutations gives the uniform mean $\Omega_n$ and can only increase its entropy. Although $E_B^n$ grows exponentially in dimension, $\Omega_n$ is invariant under permutations of $B^n$ alone. The following bound depends only on the dimension of a single output and the blocklength.

\begin{lemma}[Correlation left by uniform permutation averaging\newresult]\label{lem:twirl}
Let $R$ be any auxiliary system. If $\xi_{B^nR}$ is invariant under all permutations of $B^n$ alone, then
\begin{align}
 \MI(B^n{:}R)_\xi&\le
 \log_2\binom{n+d_B^2-1}{d_B^2-1}\le(d_B^2-1)\log_2(n+1).
 \label{eq:twirl}
\end{align}
In particular the loss in Equation~\eqref{eq:blockidentity} is $O(\log_2 n)$ for a uniform permutation.
\end{lemma}
\begin{proof}
We identify the part of $B^n$ that can still be correlated with $R$. Decompose the permutation representation into inequivalent irreducible representations on $V_\lambda$ with multiplicity spaces $U_\lambda$. By Schur's lemma, invariance gives
\begin{align}
 B^n&\cong\bigoplus_\lambda U_\lambda\otimes V_\lambda,&
 \xi&=\bigoplus_\lambda p_\lambda \xi^\lambda_{U_\lambda R}\otimes\frac{\1_{V_\lambda}}{\dim V_\lambda}.
 \label{eq:decomp}
\end{align}
Here $p=(p_\lambda)_\lambda$ is the distribution of the block label $\lambda$. In each block with $p_\lambda>0$, $\xi^\lambda_{U_\lambda R}$ is the normalized conditional state on $U_\lambda R$, and $V_\lambda$ is maximally mixed and independent of $U_\lambda R$.
Only the block label and the multiplicity space can carry correlations with $R$. The label contributes at most $\Ent(p)$ bits and the multiplicity space at most $2\log_2 m_\lambda$ bits in block $\lambda$, where $m_\lambda\coloneqq\dim U_\lambda$. The chain rule gives
\begin{align}
 \MI(B^n{:}R)_\xi
 &\le\Ent(p)+2\sum_\lambda p_\lambda\log_2 m_\lambda
 \le\log_2\sum_\lambda m_\lambda^2. \label{eq:commutant}
\end{align}
For the last inequality, compare $p$ with the distribution proportional to $m_\lambda^2$ and use nonnegativity of relative entropy. It remains to count $\sum_\lambda m_\lambda^2$, the dimension of the space of operators commuting with all permutations. In the tensor-product basis of matrix units, $S_n$ acts by permuting the factors. An invariant operator has a constant coefficient on each orbit. The orbits are indexed by the multiplicities of the $d_B^2$ matrix units in a string of length $n$, giving the binomial coefficient in Equation~\eqref{eq:twirl}. Each of the first $d_B^2-1$ counts has at most $n+1$ values and together they determine the last.
\end{proof}

The first bound in Equation~\eqref{eq:twirl} is tight on the class of invariant states. Choose $p_\lambda$ proportional to $m_\lambda^2$, copy the classical label to $R$, and give $R$ the other half of a maximally entangled state on each $U_\lambda$. The means arising from identical pairs form a more restricted class.

\summary{From a block ensemble to a code.}
For a uniform permutation, Equation~\eqref{eq:blockidentity} and Lemma~\ref{lem:twirl} give
\begin{align}
 \frac{1}{n}\MI(X^n\Pi{:}B^nE_B^n)
 &\ge \MI_\rho(\cN,P)-\frac{d_B^2-1}{n}\log_2(n+1). \label{eq:blockrate}
\end{align}
Fix $R<\MI_\rho(\cN,P)$ and choose a blocklength $k$ for which the right-hand side of Equation~\eqref{eq:blockrate} exceeds $R$. Treat $(x^k,\pi)$ as a single letter of a classical--quantum channel whose output is given by Equation~\eqref{eq:superletter}. The Holevo--Schumacher--Westmoreland theorem~\cite{Holevo1998,SchumacherWestmoreland1997} gives codes of rate $kR$ per block with vanishing error as the number of independent blocks grows.

The local operations still act on individual shares, and the block permutations together form a single permutation of the input sequence. Bob performs one joint measurement. Fewer than $k$ leftover inputs can be fixed and their outputs ignored. This achieves $R$ per physical use. 
Maximizing over $P$ proves the achievability part of Theorem~\ref{thm:capacity}.

\subsection{Exponential strong converse}
\label{sec:capconverse}

Fix $R>\MI_\rho(\cN)$. We show that every semi-global code of rate $R_n\ge R$ satisfies $\suc\le 2^{-cn}$ for some $c>0$ independent of the code and the blocklength.

\summary{A permutation-invariant reference state.}
We compare Bob's output state for each message with the same reference state.
The information-radius formula of Wang and Hayashi~\cite[Proposition~3, Equation~(14)]{WangHayashi2021} guides the choice of reference. In the notation of Equation~\eqref{eq:signals}, it reads
\begin{align}
 \MI_\rho(\cN)
 &=\min_{\sigma_B}\max_{\cE}\Rel(\omega^\cE\Vert\sigma_B\otimes\rho_{E_B})
 =\min_{\sigma_B}\max_\cE
 \left[\MI(B{:}E_B)_{\omega^\cE}+\Rel(\omega_B^\cE\Vert\sigma_B)\right].\label{eq:radius}
\end{align}
The product reference $(\sigma_B\otimes\rho_{E_B})^{\otimes n}$ is invariant under every permutation of $B^n$ alone. To turn the comparison into an exponential bound on decoding success, we use the sandwiched R\'enyi divergence~\cite{MullerLennert2013,WildeWinterYang2014}. For $\alpha>1$ put $b\coloneqq(\alpha-1)/\alpha$. When $\supp\xi\subseteq\supp\eta$, define the divergence using inverses on $\supp\eta$ by
\begin{align}
 \Ren_\alpha(\xi\Vert\eta)
 &\coloneqq \frac{1}{\alpha-1}\log_2\tr\!\left[\left(\eta^{-b/2}\xi\eta^{-b/2}\right)^\alpha\right].
 \label{eq:renyi}
\end{align}
We set $\Ren_\alpha(\xi\Vert\eta)=+\infty$ if the support condition fails.
Under the support condition, apply data processing~\cite{Beigi2013} to the binary measurement $\{\Lambda,\1-\Lambda\}$ and retain only the acceptance term. The acceptance probabilities satisfy
\begin{align}
 \tr\Lambda\xi&\le 2^{b\Ren_\alpha(\xi\Vert\eta)}(\tr\Lambda\eta)^b. \label{eq:test}
\end{align}

\summary{Bound on the success probability.}
Fix a full-rank state $\tau$ on $B$ and restrict $E_B$ to $\supp\rho_{E_B}$. Define
\begin{align}
 L_\alpha(\tau)&\coloneqq \max_\cE\Ren_\alpha(\omega^\cE\Vert\tau\otimes\rho_{E_B}). \label{eq:onemax}
\end{align}
For each message, undo the permutation in both arguments of the divergence. The reference state is unchanged and the signal becomes a product. By additivity,
\begin{align}
 \Ren_\alpha\left(\omega_m^{(n)}\Vert(\tau\otimes\rho_{E_B})^{\otimes n}\right)
 &=\sum_{i=1}^n\Ren_\alpha\left(\omega^{\cE^{(m,i)}}\Vert\tau\otimes\rho_{E_B}\right)
 \le nL_\alpha(\tau). \label{eq:onealternative}
\end{align}
Let $u_m\coloneqq \tr[\Lambda_m(\tau\otimes\rho_{E_B})^{\otimes n}]$. Since $\sum_m u_m=1$, Equation~\eqref{eq:test} and concavity of $t^b$ give
\begin{align}
 \suc&\le\frac{2^{nbL_\alpha(\tau)}}{M_n}\sum_m u_m^b
 \le 2^{-nb(R_n-L_\alpha(\tau))}. \label{eq:capexp}
\end{align}

\summary{A positive exponent.}
By Equation~\eqref{eq:capexp}, it suffices to find a full-rank state $\tau$ and an $\alpha>1$ such that $L_\alpha(\tau)<R$.
First let $L_1(\tau)\coloneqq\max_\cE\Rel(\omega^\cE\Vert\tau\otimes\rho_{E_B})$.
A minimizing state in Equation~\eqref{eq:radius} may be singular.
Mixing it with a fraction $\delta$ of the maximally mixed state increases the radius by at most $-\log_2(1-\delta)$ by operator monotonicity of the logarithm.
Taking $\delta>0$ sufficiently small gives a full-rank $\tau$ with $L_1(\tau)<R$.

We need a single $\alpha>1$ that works for every local operation $\cE$.
For each $\cE$, the sandwiched R\'enyi divergence decreases to the relative entropy as $\alpha\to 1$ from above~\cite{Beigi2013,MullerLennert2013}.
Both quantities are continuous in $\cE$ because the reference state is positive on the relevant support.
Since the set of local operations is compact, Dini's theorem gives uniform convergence in $\cE$ along any sequence of R\'enyi parameters decreasing to one.
Hence $L_\alpha(\tau)<R$ for some $\alpha>1$.

With this choice, Equation~\eqref{eq:capexp} gives $\suc\le 2^{-cn}$ for every $R_n\ge R$, where $c\coloneqq b(R-L_\alpha(\tau))>0$.
This proves the exponential strong converse in Theorem~\ref{thm:capacity}.

\section{Single-letter formula for the permutation-only capacity}
\label{sec:only}

Suppose $E_A=A$ and Alice applies a message-dependent permutation to her shares before sending them through $\cN$.
The permutation leaves the marginal on $B^n$ unchanged but determines which of Bob's shares is paired with each channel output.
The next theorem identifies the capacity of this strategy with the mutual information of a single pair.

\begin{theorem}[Permutation-only capacity and exponential strong converse\newresult]\label{thm:permonly}
Let $E_A=A$ and $\omega^{\id}=(\cN\otimes\idB)(\rho)$. For every $0\le\varepsilon<1$,
\begin{align}
 C_\rho^{\pi,\varepsilon}(\cN)=C_\rho^\pi(\cN)=C_\rho^{\pi,\dagger}(\cN)
 &=\MI(B{:}E_B)_{\omega^{\id}}. \label{eq:permonly}
\end{align}
For every $n$, every permutation-only code of rate $R_n$, every $\alpha>1$, and all states $\tau_B,\gamma_{E_B}$,
\begin{align}
 \suc&\le 2^{-n\frac{\alpha-1}{\alpha}
  [R_n-\Ren_\alpha(\omega^{\id}\Vert\tau_B\otimes\gamma_{E_B})]}.
 \label{eq:permalpha}
\end{align}
In particular, the strong converse is exponential.
\end{theorem}

\summary{Proof sketch for Theorem~\ref{thm:permonly}.}
Averaging over all permutations leaves at most a logarithmic number of bits of mutual information between the outputs and Bob's shares.
Section~\ref{sec:orderrate} shows that the permutation can therefore convey asymptotically all the mutual information in the original pairs.
For the converse, Section~\ref{sec:orderconverse} undoes each message's permutation in the corresponding decoding effect.
Averaging these effects gives a single binary test that compares the original pairs with independent systems.
Proposition~\ref{prop:exactsc} in Appendix~\ref{app:dispersion} further shows that optimizing the bound in Equation~\eqref{eq:permalpha} over both reference states and the R\'enyi parameter $\alpha>1$ gives the exact strong converse exponent.

\summary{Optimality of permutations alone.}
Section~\ref{sec:localprocessing} identifies the shared states for which permutations alone attain the BSST capacity and gives a test for whether local operations can increase the permutation-only rate.
It also relates the need for permutations to the residual correlation of an optimal ensemble.

\subsection{Achievability by permutations alone}
\label{sec:orderrate}

Take $P$ to consist of the identity operation alone.
By Equations~\eqref{eq:identityinfo-chi} and~\eqref{eq:identityinfo-mutual}, the local letters carry no information and $\MI_\rho(\cN,P)=\MI(B{:}E_B)_{\omega^{\id}}$.
For a uniform permutation $\Pi$ of $k$ inputs, Equation~\eqref{eq:blockrate} becomes
\begin{align}
 \frac{1}{k}\MI(\Pi{:}B^kE_B^k)
 &\ge \MI(B{:}E_B)_{\omega^{\id}}-\frac{d_B^2-1}{k}\log_2(k+1).
 \label{eq:orderblockrate}
\end{align}
For any rate below $\MI(B{:}E_B)_{\omega^{\id}}$, choose $k$ so that the right-hand side exceeds that rate.
Coding over independent blocks as in Section~\ref{sec:permonly} then gives vanishing error.
Each codeword is a single permutation acting separately within the blocks, and Bob decodes jointly without knowing the permutation.
This construction proves the achievability part of Theorem~\ref{thm:permonly}.

\subsection{Exponential strong converse}
\label{sec:orderconverse}

By Section~\ref{sec:orderrate} and Equation~\eqref{eq:capacitybounds}, exponential decay of $\suc$ above $\MI(B{:}E_B)_{\omega^{\id}}$ suffices to establish Equation~\eqref{eq:permonly}.
We first derive the bound in Equation~\eqref{eq:permalpha}.

For each message $m$, apply the inverse permutation to the decoding effect $\Lambda_m$ on $B^nE_B^n$, leaving $E_B^n$ fixed.
The binary test
\begin{align}
 T&\coloneqq\frac{1}{M_n}\sum_m\cP^{\pi_m^{-1}}_{B^n\to B^n}(\Lambda_m)
 \label{eq:orderbinary}
\end{align}
satisfies $\tr[T\,(\omega^{\id})^{\otimes n}]=\suc$.
For $\sigma=\tau_B\otimes\gamma_{E_B}$, the state $\sigma^{\otimes n}$ is invariant under permutations of $B^n$ alone.
Hence $\tr(T\sigma^{\otimes n})=1/M_n$, since $\sum_m\Lambda_m=\1$.
If $\Ren_\alpha(\omega^{\id}\Vert\sigma)$ is finite, Equation~\eqref{eq:test} and additivity of $\Ren_\alpha$ give Equation~\eqref{eq:permalpha}. Otherwise the bound is trivial.

To prove exponential decay above capacity, it suffices to choose $\sigma=\omega^{\id}_B\otimes\rho_{E_B}$, whose support contains that of $\omega^{\id}$.
As $\alpha\to1$ from above, $\Ren_\alpha(\omega^{\id}\Vert\sigma)$ tends to $\MI(B{:}E_B)_{\omega^{\id}}$.
For each larger rate $R$, fix $\alpha>1$ sufficiently close to one that the divergence is below $R$.
Equation~\eqref{eq:permalpha} then gives a positive exponent uniformly over all codes with $R_n\ge R$.
This proves the exponential strong converse in Theorem~\ref{thm:permonly}.

\subsection{Optimality of permutations alone}
\label{sec:localprocessing}

Theorem~\ref{thm:permonly} lets us compare the permutation-only capacity with two benchmarks.
We first ask when it reaches the BSST capacity, which allows unlimited entanglement assistance.
We then keep the shared state fixed and determine when adding local operations increases the rate.

\begin{corollary}[BSST capacity by permutations alone\newresult]\label{cor:bsst}
For a shared state $\rho_{AE_B}$, permutations alone attain $\capa(\cN)$ if and only if $\MI(B{:}E_B)_{\omega^{\id}}=\MI(\cN)$.
Every purification $\varphi^\star_{AE_B}$ of a BSST-optimal input satisfies this condition~\cite{BSST2002}.
With one copy of any such $\rho$ per use, we have for every $0\le\varepsilon<1$,
\begin{subequations}\label{eq:bsst}
\begin{align}
 C_\rho^{\pi,\varepsilon}(\cN)
 &= C_\rho^{\otimes\pi,\varepsilon}(\cN)
  = C_\rho^{\varepsilon}(\cN)=\capa(\cN),\\
 C_\rho^{\pi,\dagger}(\cN)
 &= C_\rho^{\otimes\pi,\dagger}(\cN)
  = C_\rho^{\dagger}(\cN)=\capa(\cN).
\end{align}
\end{subequations}
All three encoding strategies satisfy the exponential strong converse.
\end{corollary}
\begin{proof}
The equivalence follows from Theorem~\ref{thm:permonly} and Equation~\eqref{eq:bsstcapacity}. For $\varphi^\star$, the condition follows from Equation~\eqref{eq:channelmi}.
Whenever the condition holds, Alice can achieve every rate below $\capa(\cN)$ with vanishing error using permutations alone. The same codes are admissible under semi-global and collective encoding.
Conversely, every collective code using $\rho^{\otimes n}$ is admissible with unlimited entanglement assistance.
By the exponential strong converse of Gupta and Wilde~\cite{GuptaWilde2015}, the success probability decays exponentially at every rate above $\capa(\cN)$ even for collective codes.
The bounds in Equation~\eqref{eq:capacitybounds} therefore give Equation~\eqref{eq:bsst}.
\end{proof}

\summary{The effect of local operations.}
If Alice applies the same local operation $\cE:E_A\to A$ to every copy and then permutes the inputs, she achieves the rate $\MI(B{:}E_B)_{\omega^\cE}$. With an ensemble $P$ of local operations, the output marginal can also convey information about the letter. The chain rule gives
\begin{align}
 \MI_\rho(\cN,P)&=\MI(X{:}B)_\omega+\sum_x P(x)\MI(B{:}E_B)_{\omega^x}. \label{eq:localrole}
\end{align}
For $E_A=A$, take the identity operation as a reference. A different operation may weaken the correlations with $E_B$ while making the output marginal easier to distinguish from $\omega_B^{\id}$. The next criterion compares these two effects.

\begin{proposition}[Optimality of permutations alone\newresult]\label{prop:localtest}
For $E_A=A$, permutations alone attain the semi-global capacity if and only if every local operation $\cE$ satisfies
\begin{align}
 \MI(B{:}E_B)_{\omega^\cE}+\Rel\left(\omega_B^\cE\Vert\omega_B^{\id}\right)&\le C_\rho^\pi(\cN). \label{eq:permequality}
\end{align}
\end{proposition}
\begin{proof}
By Theorem~\ref{thm:capacity} and Equation~\eqref{eq:radius}, $C_\rho^{\otimes\pi}(\cN)$ is the minimum over $\sigma_B$ of the maximum over $\cE$ of $\MI(B{:}E_B)_{\omega^\cE}+\Rel(\omega_B^\cE\Vert\sigma_B)$.
By Theorem~\ref{thm:permonly}, the identity operation gives $C_\rho^\pi(\cN)+\Rel(\omega_B^{\id}\Vert\sigma_B)$.
If both capacities coincide, every minimizing center must therefore equal $\omega_B^{\id}$.
Conversely, Equation~\eqref{eq:permequality} makes $\omega_B^{\id}$ a center of radius $C_\rho^\pi(\cN)$.
\end{proof}
The proof of Proposition~\ref{prop:localtest} also tests whether a fixed local operation followed by permutations attains the semi-global capacity. One uses the output marginal of that operation as the reference. Section~\ref{sec:mc} gives examples in which a single rotation suffices and others in which the local operation must depend on the message.

\summary{Residual correlation at capacity.}
Proposition~\ref{prop:localtest} tests whether permutations alone attain the semi-global capacity. To test whether product encoding suffices, we compare the maxima in Equations~\eqref{eq:introchi} and~\eqref{eq:introcapacity}.
By Equation~\eqref{eq:introsplit}, the difference between the two information quantities for a fixed ensemble is its residual correlation. We minimize this correlation over ensembles attaining $\MI_\rho(\cN)$ and define
\begin{align}
 \permstar&\coloneqq\min_{P:\,\MI_\rho(\cN,P)=\MI_\rho(\cN)} J_\rho(\cN,P).
 \label{eq:residual}
\end{align}
The compactness argument in Section~\ref{sec:local} ensures that the minimum is attained.
By Equation~\eqref{eq:introsplit}, product encoding attains the semi-global capacity exactly when $\permstar=0$.
What is the minimum permutation budget per channel use required to attain the semi-global capacity?
Section~\ref{sec:budget} determines the capacity at every permutation budget and gives $\permstar$ an operational interpretation.

\section{Single-letter formula for the constrained semi-global capacity}
\label{sec:budget}\label{sec:curve}

We now limit a semi-global codebook to $2^{nr}$ distinct permutations in $n$ channel uses.
Messages that share a permutation can still use different local operations.

\begin{theorem}[Constrained semi-global capacity and exponential strong converse\newresult]\label{thm:budget}
For every state--channel pair, $r\ge0$, and $0\le\varepsilon<1$,
\begin{align}\label{eq:budgetsc}
  C_\rho^{\otimes\pi,\varepsilon}(\cN,r)
= \permrate
= C_\rho^{\otimes\pi,\dagger}(\cN,r)
= \MI_\rho(\cN;r),
\end{align}
where $\MI_\rho(\cN;r)$ is defined in Equation~\eqref{eq:budgetmin}.
For every $R>\MI_\rho(\cN;r)$ there is a $c>0$ such that $\suc\le2^{-cn}$ for every admissible code with $R_n\ge R$.
\end{theorem}

\summary{Proof sketch for Theorem~\ref{thm:budget}.}
For a fixed ensemble $P$, the local operations contribute $\chi_\rho(\cN,P)$ bits per use.
In Section~\ref{sec:direct}, we average over the local operations and apply Theorem~\ref{thm:permonly} to $\bar\omega$ to obtain up to $\min\{r,J_\rho(\cN,P)\}$ additional bits per use.
Section~\ref{sec:strong} derives both bounds in Equation~\eqref{eq:budgetmin} for the \emph{same} ensemble.
To prove exponential decay above capacity, we combine two tests. One exploits the budget and the other uses a permutation-invariant reference.

\summary{Permutation budgets and rate gains.}
Section~\ref{sec:budgetcases} analyzes permutation-only and product codes at finite blocklength.
Section~\ref{sec:cost} relates the minimum budget for full capacity to the gain over product encoding and determines when the strong converse fails under an entropy constraint.
Section~\ref{sec:gap} bounds both the gain and the cost for pure shared states.

\subsection{Achievability under a permutation budget}
\label{sec:direct}

\begin{figure}[!htb]
\centering
\includegraphics[trim=2pt 2pt 2pt 2pt]{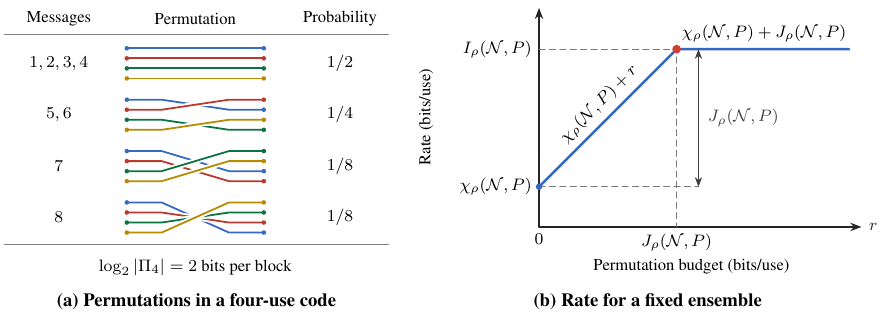}
\caption{\textbf{For a fixed ensemble, the budget caps only the contribution of the permutation.} (a) The codebook assigns four distinct global permutations to eight equiprobable messages. Colors trace individual inputs. Messages that share a permutation can use different local operations. Indexing the four permutations requires $2/4=1/2$ bit per use. (b) The rate for $P$ starts at $\chi_\rho(\cN,P)$ and reaches $\MI_\rho(\cN,P)$ at $r=J_\rho(\cN,P)$. Maximizing this rate over $P$ gives the capacity in Equation~\eqref{eq:budgetsc}.}
\label{fig:budget}
\end{figure}

Figure~\ref{fig:budget} illustrates how local operations and permutations share the task of encoding a message.
At fixed $P$, each additional bit of budget per use raises the achievable rate by one bit per use until the budget reaches $J_\rho(\cN,P)$.

The uniform distribution used in Section~\ref{sec:permonly} assigns positive probability to all $k!$ permutations of a block of length $k$.
To meet the budget, we select a subset of permutations using a code for $\bar\omega$ and retain the independent local letters.

Fix an ensemble $P$. If both $r$ and the residual correlation are positive, choose $0<s<\min\{r,J_\rho(\cN,P)\}$. Theorem~\ref{thm:permonly} applied to $\bar\omega$ with an identity channel gives length-$k$ permutation codes with $L_k\coloneqq \lfloor 2^{ks}\rfloor$ messages and average error $\delta_k\to0$. If a code has more messages, retain the $L_k$ with the smallest conditional errors. If $r=0$ or $J_\rho(\cN,P)=0$, set $s=0$ and use a single permutation.

Draw $Z$ uniformly from these $L_k$ labels and $X^k$ independently from $P^{\otimes k}$. Label $z$ selects the permutation $\pi_z$. Averaging the signals in Equation~\eqref{eq:superletter} over $X^k$ gives $\cP^{\pi_z}_{B^k\to B^k}(\bar\omega^{\otimes k})$, exactly the signal used by the permutation code. Fano's inequality and data processing bound the information in the permutation. The chain rule and Equation~\eqref{eq:conditionalHSW} then add the local contribution. We obtain
\begin{align}
 \MI(Z{:}B^kE_B^k)&\ge(1-\delta_k)\log_2 L_k-h_2(\delta_k), \label{eq:permlabel}\\
 \MI(X^kZ{:}B^kE_B^k)&= k\chi_\rho(\cN,P)+\MI(Z{:}B^kE_B^k)
 \ge k\chi_\rho(\cN,P)+(1-\delta_k)\log_2 L_k-h_2(\delta_k). \label{eq:direct}
\end{align}
To attain the joint rate we use a single decoding measurement. Apply the classical--quantum coding theorem to $m$ independent blocks as in Section~\ref{sec:permonly}. Even if the number of messages exceeds $2^{mkr}$, the code uses at most $L_k^m\le2^{mkr}$ distinct permutations. At length $n=mk+\ell$ with $0\le\ell<k$, leave the last $\ell$ positions fixed and ignore them. Letting $m$ grow at fixed $k$ and then increasing $k$ gives every rate below $\chi_\rho(\cN,P)+s$ by Equation~\eqref{eq:direct}.
Taking the supremum over $s$ and then maximizing over $P$ proves the achievability part of Theorem~\ref{thm:budget}.

\subsection{Exponential strong converse}
\label{sec:strong}\label{sec:weak}

By Section~\ref{sec:direct} and Equation~\eqref{eq:capacitybounds}, exponential decay of $\suc$ above $\MI_\rho(\cN;r)$ suffices to establish Equation~\eqref{eq:budgetsc}.

\summary{Two rate bounds for a common ensemble.}
Choose a message $M$ and a position independently and uniformly. Let $P$ be the distribution of the local operation at that position before Alice permutes the inputs.
Every permutation preserves the sum of the output marginals, so the average marginal of the mean state on $B^n$ is $\bar\omega_B$.
Bob's retained shares have state $\rho_{E_B}^{\otimes n}$. By subadditivity and concavity, the mean state on $B^nE_B^n$ has entropy at most $n[\Ent(\bar\omega_B)+\Ent(\rho_{E_B})]$.
Each codeword is a product up to a permutation of the channel outputs. Subtracting the average codeword entropy $n\sum_xP(x)\Ent(\omega^x)$ gives $\MI(M{:}B^nE_B^n)\le n\MI_\rho(\cN,P)$.

For a second bound, give Bob the permutation $\Pi=\pi_M$. Its contribution is at most $\Ent(\Pi)\le nr$ bits.
Let $P_{i{\mid}\pi}$ denote the conditional distribution of Alice's local operation $\cE^{(M,i)}$ at position $i$ before permutation, given $\Pi=\pi$.
Bob can undo $\pi$ to recover a product code. Subadditivity bounds its Holevo information by $\sum_i\chi_\rho(\cN,P_{i{\mid}\pi})$.
Since $n^{-1}\sum_{\pi,i}\Pr(\Pi=\pi)P_{i{\mid}\pi}=P$, concavity bounds the average of this sum by $n\chi_\rho(\cN,P)$ for the same ensemble $P$. Together the two bounds imply
\begin{align}
 \MI(M{:}B^nE_B^n)
 &\le n\min\{\chi_\rho(\cN,P)+r,\MI_\rho(\cN,P)\}
 \le n\MI_\rho(\cN;r). \label{eq:pooled}
\end{align}
Fano's inequality now gives the converse for vanishing error.

\summary{Combining the two bounds.}
To retain this threshold at nonzero error, we combine two tests before optimizing over the local operations.
One reference state follows the codeword's permutation. The other is invariant under permutations, as in Section~\ref{sec:capconverse}.
The following weighted information radius enforces the common choice of $P$.

\begin{lemma}[A weighted information radius\newresult]\label{lem:dual}
Let $\sigma$ and $\tau$ range over full-rank states on $B\otimes\supp\rho_{E_B}$ and $B$, respectively. For $0\le a\le1$, define the weighted radius $K_1$ in Equation~\eqref{eq:weight}, where $x$ ranges over local operations. The information quantity $\MI_\rho(\cN;r)$ is the infimum of the sum of this radius and the weighted budget $ar$. Explicitly,
\begin{align}
 K_1(a,\sigma,\tau)&\coloneqq \max_x\left[a\Rel(\omega^x\Vert\sigma)
 +(1-a)\Rel(\omega^x\Vert\tau\otimes\rho_{E_B})\right], \label{eq:weight}\\
 \MI_\rho(\cN;r)&=\inf_{a,\sigma,\tau}\{ar+K_1(a,\sigma,\tau)\}. \label{eq:dual}
\end{align}
\end{lemma}
\begin{proof}
For fixed $P$, the inner minimum in Equation~\eqref{eq:budgetmin} equals the minimum of $a[\chi_\rho(\cN,P)+r]+(1-a)\MI_\rho(\cN,P)$ over $0\le a\le1$. Both information quantities are concave and continuous in the mean state and mean entropy of Equations~\eqref{eq:chiP}--\eqref{eq:IP}. The feasible set of these data is compact and convex by Section~\ref{sec:local}. The minimax theorem~\cite{Sion1958} therefore allows the exchange of the maximum over these data and the minimum over $a$.

For fixed $a$, we want to express the weighted sum of the two information quantities as an average over individual letters. Replacing the ensemble means by arbitrary reference states adds a relative entropy term in each case. Specifically,
\begin{align}
 \sum_xP(x)\Rel(\omega^x\Vert\sigma)
 &=\chi_\rho(\cN,P)+\Rel(\bar\omega\Vert\sigma),\label{eq:donald1}\\
 \sum_xP(x)\Rel(\omega^x\Vert\tau\otimes\rho_{E_B})
 &= \MI_\rho(\cN,P)+\Rel(\bar\omega_B\Vert\tau). \label{eq:donald2}
\end{align}
Weight the two left-hand sides by $a$ and $1-a$, respectively.
For $0<\delta<1$, restrict each center to mixtures of an arbitrary state with a fraction $\delta$ of the maximally mixed state on its space.
These sets are compact, convex, and consist of full-rank states.
For fixed $a$ and $\delta$, the weighted average is continuous, affine in the ensemble data, and convex in the centers.
Sion's theorem thus allows us to exchange the maximum over the ensemble data and the minimum over the centers.
At fixed centers, a single local operation attains the maximum $K_1(a,\sigma,\tau)$.

The extra divergences in Equations~\eqref{eq:donald1} and~\eqref{eq:donald2} are nonnegative.
For the mixtures obtained from $\bar\omega$ and $\bar\omega_B$, operator monotonicity of the logarithm bounds each extra divergence by $-\log_2(1-\delta)$.
This bound is uniform in $P$ and $a$, so letting $\delta\to0$ proves Equation~\eqref{eq:dual}.
\end{proof}

\summary{Exponential decay of the success probability.}
Fix $\alpha>1$, set $b=(\alpha-1)/\alpha$ as in Section~\ref{sec:capconverse}, and replace $\Rel$ in Equation~\eqref{eq:weight} by $\Ren_\alpha$ to define $K_\alpha$. For message $m$ write the probabilities of accepting $m$ under the two reference states as
\begin{align}
 q_m&\coloneqq \tr\left[\Lambda_m\,\cP^{\pi_m}_{B^n\to B^n}(\sigma^{\otimes n})\right],&
 u_m&\coloneqq \tr\left(\Lambda_m(\tau\otimes\rho_{E_B})^{\otimes n}\right).
 \label{eq:twocenters}
\end{align}
The first reference state is common to all messages using the same permutation. Their decoder effects sum to at most the identity, so $\sum_{m:\,\pi_m=\pi}q_m\le1$ for each $\pi$ and $\sum_m q_m\le|\Pi_n|$. The second reference state is common to all messages, so $\sum_m u_m=1$.

Apply Equation~\eqref{eq:test} separately with the two alternatives. Raise the first bound to $a$ and the second to $1-a$ and multiply. Undoing the signal permutation leaves both comparisons in product form. Additivity of $\Ren_\alpha$ gives the per-message bound
\begin{align}
 \tr\Lambda_m\omega_m^{(n)}
 &\le 2^{nb K_\alpha(a,\sigma,\tau)}q_m^{ab}u_m^{(1-a)b}.
 \label{eq:alphaone}
\end{align}
At either endpoint omit the factor of weight zero. For the average over $M_n$ messages, H\"older's inequality with weights $ab,(1-a)b,1-b$ now gives
\begin{align}
 \suc&\le\frac{2^{nbK_\alpha}}{M_n}
 \left(\sum_m q_m\right)^{ab}\left(\sum_m u_m\right)^{(1-a)b}M_n^{1-b}
 \le 2^{-nb(R_n-ar-K_\alpha)}. \label{eq:exponential}
\end{align}
Fix $R>\MI_\rho(\cN;r)$. Choose $a,\sigma,\tau$ with $ar+K_1(a,\sigma,\tau)<R$ by Equation~\eqref{eq:dual}.
The uniform convergence argument in Section~\ref{sec:capconverse} applies to each of the two reference states on its support.
Fix $\alpha>1$ with $ar+K_\alpha<R$.
Equation~\eqref{eq:exponential} gives $\suc\le2^{-cn}$ with $c=b(R-ar-K_\alpha)>0$ for every code with $R_n\ge R$.
This proves the exponential strong converse in Theorem~\ref{thm:budget}.

\subsection{Permutations alone and product encoding}
\label{sec:budgetcases}

We first recover the permutation-only encoding of Section~\ref{sec:only} by taking $E_A=A$ and fixing every local operation to be the identity.
Theorem~\ref{thm:permonly} gives its capacity without a permutation budget.
Here we determine exactly how limiting the number of distinct permutations affects the optimal success probability at every blocklength.
We then allow arbitrary local operations and show that a subexponential number of permutations leaves both the product capacity and its strong converse exponent unchanged.

\summary{Permutations alone.}
Let $p_n^\pi(M)$ denote the optimal average success probability of an $M$-message permutation-only code of blocklength $n$, and let $p_n^\pi(M,L)$ denote the optimum with at most $L$ distinct permutations.

\begin{corollary}[Exact effect of a permutation budget at finite blocklength\newresult]\label{cor:permbudget}
Suppose $E_A=A$. For all positive integers $n,M,L$ and $K=\min\{M,L\}$,
\begin{align}
 p_n^\pi(M,L)&=\frac{K}{M}\,p_n^\pi(K). \label{eq:ordersuccess}
\end{align}
Consequently, for every $r\ge0$ and $0\le\varepsilon<1$,
\begin{align}
 C_\rho^{\pi,\varepsilon}(\cN,r)&=\min\{r,C_\rho^\pi(\cN)\}. \label{eq:permonlybudget}
\end{align}
The strong converse is exponential.
\end{corollary}
\begin{proof}
Messages sharing a permutation yield identical states, so merging them and summing their decoding effects preserves the sum of conditional success probabilities.
This leaves at most $K$ messages.
Assigning each additional message an existing permutation and a zero decoding effect preserves the same sum.
We can thus extend the merged code to $K$ messages or any $K$-message code to $M$, proving Equation~\eqref{eq:ordersuccess}.

For any $R$ below the minimum in Equation~\eqref{eq:permonlybudget}, retain the $\lceil 2^{nR}\rceil$ most reliable messages of a slightly higher-rate code from Theorem~\ref{thm:permonly}.
The average error still vanishes, and $\lceil 2^{nR}\rceil\le 2^{nr}$ for all large $n$.
Conversely, Equation~\eqref{eq:ordersuccess} and the unrestricted optimum give
\begin{align}
 \suc&\le\min\left\{2^{-n(R_n-r)},p_n^\pi(M_n)\right\}. \label{eq:ordercount}
\end{align}
The first bound decays exponentially above $r$, and the second does so above $C_\rho^\pi(\cN)$ by Theorem~\ref{thm:permonly}.
\end{proof}

Appendix~\ref{app:dispersion} derives the exact strong converse exponent and second-order rate from Equation~\eqref{eq:ordersuccess}.

\summary{Product encoding and subexponentially many permutations.}
Wang and Hayashi~\cite[Proposition~15]{WangHayashi2021} established the fixed-error product capacity.
We show that allowing subexponentially many permutations preserves both this capacity and the strong converse exponent.

\begin{corollary}[Product capacity and exponential strong converse]\label{cor:productsc}
For every state--channel pair and every $0\le\varepsilon<1$,
\begin{align}
 C_\rho^{\otimes,\varepsilon}(\cN)=C_\rho^\otimes(\cN)=C_\rho^{\otimes,\dagger}(\cN)
 &=\chi_\rho(\cN). \label{eq:productsc}
\end{align}
The strong converse is exponential. The capacity and the optimal exponent remain unchanged if Alice may use up to $L_n$ distinct permutations with $\log_2 L_n=o(n)$.
\end{corollary}
\begin{proof}
At $r=0$, Bob can undo the common permutation, so the optimum at each blocklength is exactly that for product encoding.
Since $\MI_\rho(\cN;0)=\chi_\rho(\cN)$, Theorem~\ref{thm:budget} proves Equation~\eqref{eq:productsc} and the exponential bound.

Let $p_n^\otimes(M)$ denote the optimal success probability with product encoding and $p_n^{\otimes\pi}(M,L)$ the optimum with semi-global encoding using at most $L$ distinct permutations.
For all positive integers $n,M,L$,
\begin{align}
 p_n^\otimes(M)&\le p_n^{\otimes\pi}(M,L)\le L\,p_n^\otimes(M). \label{eq:productordercomparison}
\end{align}
The lower bound holds because every product code can use the identity permutation. For the upper bound, group the messages of any semi-global code by permutation.
For each group, undo its permutation in the decoding effects.
Keep the corresponding product signals and fill the other message positions with arbitrary product signals.
The retained effects sum to at most the identity, so we can complete the measurement without reducing the group's contribution.
The sum of conditional success probabilities within the group is thus at most $Mp_n^\otimes(M)$.
Summing over at most $L$ groups gives Equation~\eqref{eq:productordercomparison}.
The normalized negative logarithms of the two optima differ by at most $(\log_2 L_n)/n$, which tends to zero. This preserves the positive exponent at every rate above capacity and the exact exponent in Proposition~\ref{prop:exactsc}.
\end{proof}

\subsection{Permutation cost, rate gain, and entropy constraint}
\label{sec:cost}\label{sec:entropybudget}

For a fixed ensemble $P$, the rate in Equation~\eqref{eq:budgetmin} saturates at $r=J_\rho(\cN,P)$. We call the least budget that attains the full semi-global capacity the \emph{permutation cost}.

\begin{corollary}[Minimum budget for capacity\newresult]\label{cor:cost}
The minimum residual correlation $\permstar$ in Equation~\eqref{eq:residual} gives the permutation cost,
\begin{align}
 \permstar&=\min\{r\ge0:\permrate=C_\rho^{\otimes\pi}(\cN)\} \label{eq:saturation}\\
 &=\MI_\rho(\cN)-\max_{P:\,\MI_\rho(\cN,P)=\MI_\rho(\cN)}\chi_\rho(\cN,P). \label{eq:saturationchi}
\end{align}
The rate gain from adding permutations to product encoding, $G_\rho^\pi(\cN)\coloneqq C_\rho^{\otimes\pi}(\cN)-C_\rho^\otimes(\cN)$, satisfies
\begin{align}
 0\le G_\rho^\pi(\cN)&\le\permstar\le\MI(E_A{:}E_B)_\rho. \label{eq:gaincost}
\end{align}
The gain equals the cost exactly when a single ensemble maximizes both $\chi_\rho(\cN,P)$ and $\MI_\rho(\cN,P)$.
\end{corollary}
\begin{proof}
By Theorem~\ref{thm:budget}, $P$ attains the full capacity at budget $r$ exactly when $\MI_\rho(\cN,P)=\MI_\rho(\cN)$ and $J_\rho(\cN,P)\le r$.
Minimizing the required budget gives Equation~\eqref{eq:saturation} by Equation~\eqref{eq:residual}, and the decomposition in Equation~\eqref{eq:introsplit} gives Equation~\eqref{eq:saturationchi}.
Comparing the constrained maximum there with $\chi_\rho(\cN)$ proves the lower bound on the cost and the equality condition.
For the upper bound, applying $\cN\circ\left(\sum_x P(x)\cE^{(x)}\right)$ to Alice's share gives $\bar\omega$, so data processing yields $J_\rho(\cN,P)\le\MI(E_A{:}E_B)_\rho$.
\end{proof}

By Theorem~\ref{thm:budget} and Equation~\eqref{eq:budgetmin}, the capacity is nondecreasing and one-Lipschitz in $r$. It is concave because $\min\{\chi_\rho(\cN,P)+r,\MI_\rho(\cN,P)\}$ is jointly concave in $(P,r)$ and one can mix ensembles. Although $(\log_2 n!)/n$ diverges, Equation~\eqref{eq:gaincost} shows that a finite budget suffices for the full rate.

\summary{An entropy constraint on the permutation.}
So far the budget has limited the number of distinct permutations, regardless of how often Alice uses each one.
In Figure~\ref{fig:budget}(a), indexing the four permutations requires two bits, but the entropy of the chosen permutation is only $7/4$ bits.
To see how the two constraints differ, consider permutation-only encoding with $\lceil 2^{nR}\rceil$ messages and $0<r<R<\MI(B{:}E_B)_{\omega^{\id}}$.
With at most $2^{nr}$ distinct permutations, the optimal success probability is $(1+o(1))2^{-n(R-r)}$, asymptotically matching Equation~\eqref{eq:ordercount}.
This follows from Equation~\eqref{eq:ordersuccess} since $p_n^\pi(\lfloor 2^{nr}\rfloor)\to1$ by Theorem~\ref{thm:permonly}.
With $\Ent(\Pi)\le nr$, the optimal success probability tends to $r/R$ (Equation~\eqref{eq:entropysuccess}).
Alice approaches this limit by coding reliably for a fraction just below $r/R$ of the messages and assigning the rest to one permutation.
We now determine how the capacity depends on the error tolerance for both permutation-only and semi-global encoding.

For $\cF\in\{\pi,\otimes\pi\}$, write $C_{\rho,H}^{\cF,\varepsilon}(\cN,r)$ for the capacity when $\Ent(\Pi)\le nr$ replaces Equation~\eqref{eq:introconstraint}, with $\Pi=\pi_M$ for the uniform message $M$.
Use the same conventions for vanishing error and the strong converse capacity as in Section~\ref{sec:model}.
For $\cF=\pi$ assume $E_A=A$.

\begin{corollary}[Error dependence under an entropy constraint\newresult]\label{cor:entropy}
For either strategy, every $r\ge0$, and every $0\le\varepsilon<1$,
\begin{align}
 C_{\rho,H}^{\cF,\varepsilon}(\cN,r)
 &=C_\rho^\cF\left(\cN,\frac{r}{1-\varepsilon}\right),\label{eq:entropybudget}\\
 C_{\rho,H}^{\cF,\dagger}(\cN,r)
 &=\begin{cases}
 C_\rho^\cF(\cN,0),& r=0,\\
 C_\rho^\cF(\cN),& r>0.
 \end{cases} \label{eq:entropydagger}
\end{align}
The strong converse fails exactly for $0<r<\MI(B{:}E_B)_{\omega^{\id}}$ with permutation-only encoding and for $0<r<\permstar$ with semi-global encoding.
In all other cases it holds exponentially.
\end{corollary}
\begin{proof}
For either strategy $\cF$, the capacity $C_\rho^\cF(\cN,s)$ under a cardinality constraint is continuous in the budget $s$ and reaches $C_\rho^\cF(\cN)$ at a finite budget.
If $r=0$, the permutation is constant. This gives the zero-budget cardinality constraint, including its exponential strong converse.
Suppose henceforth that $r>0$.

\emph{Converse at fixed error.}
Fix $s>r/(1-\varepsilon)$.
Discard messages whose permutations have probability below $2^{-ns}$.
By Markov's inequality applied to $-\log_2\Pr\{\Pi=\pi\}$ evaluated at the chosen permutation, the discarded fraction is at most $r/s$.
At least a fraction $1-r/s$ of the messages remain, using at most $2^{ns}$ distinct permutations.
Complete the retained decoding effects to a measurement by assigning the remainder to one retained message.
The loss in rate is $O(1/n)$, and the new success probability is at least the original success probability minus $r/s$.
Its lower limit is therefore at least $1-\varepsilon-r/s>0$.
The exponential strong converse under the cardinality constraint bounds the rate by $C_\rho^\cF(\cN,s)$.
Continuity gives the upper bound in Equation~\eqref{eq:entropybudget}.

\emph{Achievability at fixed error.}
For $\varepsilon=0$, every code meeting the cardinality constraint also meets the entropy constraint.
For $0<\varepsilon<1$, take $0\le s<r/(1-\varepsilon)$ and choose $1-\varepsilon<t<1$ with $ts<r$.
If $C_\rho^\cF(\cN,s)=0$, the desired lower bound is immediate.
Otherwise, for any $0<R<C_\rho^\cF(\cN,s)$, take a vanishing-error sequence with lower limiting rate at least $R$ and cardinality budget $s$.
Add dummy messages until the original messages form a fraction $t_n\to t$ of the total. Assign the same permutation to all dummy messages.
Give the dummy messages zero decoding effects.
The change in rate is $-(\log_2 t_n)/n\to0$ and the limiting error is $1-t<\varepsilon$.
Conditioning on whether a message is original gives $\Ent(\Pi)\le h_2(t_n)+t_n ns\le nr$ for all sufficiently large $n$.
Taking the supremum over $s$ gives the matching lower bound.

\emph{Strong converse threshold.}
As $\varepsilon\to1$, the right-hand side of Equation~\eqref{eq:entropybudget} reaches the unrestricted capacity $C_\rho^\cF(\cN)$.
By Equation~\eqref{eq:capacitybounds}, the strong converse capacity is at least this large.
The unrestricted exponential strong converse gives the reverse bound, proving Equation~\eqref{eq:entropydagger}.
At positive budget, the two thresholds coincide exactly when $C_\rho^\cF(\cN,r)=C_\rho^\cF(\cN)$.
By Corollaries~\ref{cor:permbudget} and~\ref{cor:cost}, saturation occurs exactly when $r\ge\MI(B{:}E_B)_{\omega^{\id}}$ or $r\ge\permstar$, respectively.
In either case the unrestricted exponential bound applies, including when the saturation budget is zero.
\end{proof}

For example, when $\permstar>0$ and $0<\varepsilon<1$, the entropy budget $(1-\varepsilon)\permstar$ already suffices for the full semi-global rate.
The same cardinality budget falls strictly short of that rate.

At vanishing error the two budget constraints give the same permutation cost.
This cost can diverge even as the gain over product encoding tends to zero, as the pinching channels in Section~\ref{sec:pinching} will show.
We therefore bound the gain directly for pure shared states.

\subsection{Rate gain for pure shared states}\label{sec:gap}

Wang and Hayashi~\cite[Section~VII]{WangHayashi2021} asked how much permutations can improve on product encoding for a pure shared state $\psi$. We bound the gain by a doubly logarithmic function of the Schmidt rank. By Equation~\eqref{eq:introsplit}, the Holevo information equals the mutual information minus the residual correlation. We start with an ensemble $P$ maximizing $\MI_\psi(\cN,P)$ and modify its letters to reduce $J_\psi(\cN,P)$. Mixing Schmidt vectors of equal weight preserves the mutual information. Mixing vectors of comparable weight costs at most $\log_2 3$ bits per use in mutual information.

Write $\ket{\psi}=\sum_{i=1}^d\sqrt{s_i}\ket{i}_{E_A}\ket{i}_{E_B}$ in Schmidt bases, where $s_i>0$, and set $E\coloneqq \Ent(s)$. Draw $i$ with probability $s_i$ and define $K\coloneqq s_i$ and $L\coloneqq \lfloor-\log_2 s_i\rfloor$. Thus $K$ labels an exact eigenspace and $L$ labels a dyadic interval. In particular, an eigenvalue $\lambda$ of multiplicity $m_\lambda$ has probability $m_\lambda\lambda$ in the law of $K$. Write $[t]_+\coloneqq \max\{t,0\}$.

\begin{proposition}[Gain over product encoding for pure states\newresult]\label{prop:gap}
For every channel $\cN$ and pure resource $\psi$ of Schmidt rank $d$, the gain over product encoding satisfies
\begin{align}
 0\le G_\psi^\pi(\cN)
 &\le\min\left\{\Ent(K),\,\Ent(L)+\log_2 3\right\}
 \le\log_2\left[3e(1+E)\right]. \label{eq:gapbound}
\end{align}
In particular the gain is at most $\log_2[3e(1+\log_2 d)]$ bits per use, uniformly in the channel dimensions. More precisely,
\begin{align}
 r_\star(\psi,\cN)&\le\Ent(K), \label{eq:gapexact}\\
 C_\psi^{\otimes\pi}(\cN,r)&\ge\MI_\psi(\cN)-\log_2 3-[\Ent(L)-r]_+
 \qquad (r\ge0). \label{eq:gapdyadic}
\end{align}
\end{proposition}

\begin{proof}
Fix an ensemble $P$ of local operations $\cE^{(x)}$ attaining $\MI_\psi(\cN)$. We work on the Schmidt supports and extend Alice's maps arbitrarily off her support.
Partition the Schmidt indices into classes with label $Z$ and probabilities $p_z$. Let $\alpha_z$ and $\beta_z$ be the normalized restrictions of $\psi_{E_A}$ and $\psi_{E_B}$ to class $z$.
To leave only the correlation carried by $Z$, Alice prepends a channel $\cT_t$ to each local operation, choosing $t$ independently of $x$ with probability $q_t$.
Each $\cT_t$ must preserve $\psi_{E_A}$ and have at most $b$ Kraus operators. We choose the ensemble so that
\begin{align}
 \sum_t q_t(\cT_t\otimes\id)(\psi)
 &=\sum_z p_z\,\alpha_z\otimes\beta_z . \label{eq:gapmean}
\end{align}
The resulting ensemble $P'$ uses $\cE^{(x)}\circ\cT_t$ with probability $P(x)q_t$. By Equation~\eqref{eq:gapmean}, its mean output is a mixture of product states indexed by $Z$,
\begin{align}
 \bar\omega^{P'}_{BE_B}&=\sum_z p_z\left(\sum_x P(x)\cN(\cE^{(x)}(\alpha_z))\right)\otimes\beta_z .
 \label{eq:gapclassical}
\end{align}
so data processing gives $J_\psi(\cN,P')\le\Ent(Z)$.

To bound the loss of mutual information, retain a Stinespring environment $F$ of dimension at most $b$ for $\cT_t$.
Since $\cT_t$ preserves $\psi_{E_A}$, the resulting state on $E_AE_BF$ and $\psi$ purify the same marginal and differ by an isometry from $E_B$ to $E_BF$.
After $\cN\circ\cE^{(x)}$ acts on $E_A$, the entropy of $BE_BF$ therefore equals the original letter entropy $\Ent(\omega^x)$.
By the Araki--Lieb inequality, discarding $F$ increases the entropy by at most $\Ent(F)\le\log_2 b$.
Both mean marginals are unchanged, so $\MI_\psi(\cN,P')\ge\MI_\psi(\cN)-\log_2 b$.
Applying Theorem~\ref{thm:budget} with $P'$ in Equation~\eqref{eq:budgetmin} gives
\begin{align}
 C_\psi^{\otimes\pi}(\cN,r)&\ge \MI_\psi(\cN,P')-[J_\psi(\cN,P')-r]_+ \label{eq:gapmodified}\\
 &\ge\MI_\psi(\cN)-\log_2 b-[\Ent(Z)-r]_+. \label{eq:gapgeneral}
\end{align}

For $Z=K$, Alice applies independent uniform signs in the Schmidt basis and uniformly permutes the basis vectors within each eigenspace.
These unitaries act on one copy and commute with $\psi_{E_A}$. Averaging the signs removes the off-diagonal terms, and averaging the permutations makes Alice's index uniform within each eigenspace.
This gives Equation~\eqref{eq:gapmean} with $b=1$. Taking $r=\Ent(K)$ in Equation~\eqref{eq:gapgeneral} proves Equation~\eqref{eq:gapexact}.
For $Z=L$, the weights within a class can differ, so a uniform permutation can change $\psi_{E_A}$.
Instead, in each class $z$ place intervals of lengths $s_i$ consecutively on a circle of circumference $p_z$ and rotate a copy of the partition by a uniformly random shift.
Let $w_{ji}$ be the overlap length of rotated interval $i$ and original interval $j$, with $w_{ji}=0$ between classes. For $i,j$ in class $z$,
\begin{align}
 \sum_j w_{ji}=s_i,\qquad \sum_i w_{ji}=s_j,\qquad
 \bE\,w_{ji}=s_i s_j/p_z. \label{eq:gapoverlap}
\end{align}
The last identity follows because each point of interval $j$ lies in the rotated interval $i$ with probability $s_i/p_z$.
The overlap matrix depends continuously on the shifts, which range over a compact set. Its expectation is therefore a finite convex combination of overlap matrices.

Each overlap matrix gives a channel with at most three Kraus operators.
Join input $i$ to output $j$ in a bipartite graph whenever $w_{ji}>0$.
Every vertex has degree at most three. An interval overlapping four others in positive length would contain two whole intervening intervals, whose combined length exceeds its own because the weights in a dyadic class differ by a factor of less than two.
By K\H{o}nig's edge-coloring theorem, the edges split into three matchings.
Indeed, adding edges with multiplicity makes the graph three-regular. Counting incident edges gives Hall's condition, so successively removing perfect matchings and discarding the added edges yields the desired decomposition.
For each matching $c$ across all classes, take
\begin{align}
 A_c&\coloneqq \sum_{(i,j)\in c}\sqrt{w_{ji}/s_i}\,\ket{j}\bra{i}. \label{eq:gapkraus}
\end{align}
No two edges in a matching share an input or an output. The column and row sums in Equation~\eqref{eq:gapoverlap} therefore give $\sum_c A_c^\dagger A_c=\1$ and $\sum_c A_c\psi_{E_A}A_c^\dagger=\psi_{E_A}$, respectively.
As before, Alice first applies independent random signs in the Schmidt basis and includes them in the letter.
Averaging the signs leaves coefficient $w_{ji}$ on $\ketbra{j}\otimes\ketbra{i}$. Averaging the overlap matrices now gives Equation~\eqref{eq:gapmean} with $b=3$, so Equation~\eqref{eq:gapgeneral} yields Equation~\eqref{eq:gapdyadic}.

At $r=0$, applying Equation~\eqref{eq:gapgeneral} to the two constructions bounds the gain by $\Ent(K)$ and $\Ent(L)+\log_2 3$, respectively.
Since $\bE L\le E$, nonnegativity of the relative entropy of the law of $L$ with respect to the geometric law of mean $E>0$ gives
\begin{align}
 \Ent(L)&\le \log_2(1+E)+E\log_2(1+1/E)\le\log_2[e(1+E)]. \label{eq:gapgeometric}
\end{align}
For $E=0$ both labels are constant. This proves Equation~\eqref{eq:gapbound}, and $E\le\log_2 d$ gives the bound in terms of the Schmidt rank.
\end{proof}

\summary{Exact and approximate attainment.}
For a flat Schmidt spectrum, $K$ is constant and product encoding attains the semi-global rate on every channel. In general $\Ent(K)=E-\sum_\lambda m_\lambda\lambda\log_2 m_\lambda$. With a nondegenerate spectrum this equals $E$, which can approach $\log_2 d$. The dyadic grouping gives a rate within $\log_2 3$ bits per use of the optimum at budget $\Ent(L)\le\log_2[e(1+E)]$. The two bounds thus distinguish the cost of exact attainment from the budget sufficient to approach the optimum.

\summary{Rate gain and permutation cost per physical use.}
Allow joint operations within blocks of $k$ copies of $\psi$ and compare the rates with and without permutations of whole blocks.
With $I_k$ and $\chi_k$ as in Equations~\eqref{eq:blockinfo-mutual-k} and~\eqref{eq:blockinfo-chi-k}, the gain is $(I_k-\chi_k)/k$ per physical use.
By Corollary~\ref{cor:cost}, the permutation cost bounds this gain from above.
Each $k$-copy Schmidt probability is a product of $k$ factors from $s_1,\ldots,s_d$ and depends only on their multiplicities.
There are at most $(k+1)^d$ distinct products. Applying Equation~\eqref{eq:gapexact} to the block and dividing by $k$ gives
\begin{align}
 0\le\frac{I_k-\chi_k}{k}
 &\le \frac{r_\star(\psi^{\otimes k},\cN^{\otimes k})}{k}
 \le \frac{d\log_2(k+1)}{k}. \label{eq:blockcost}
\end{align}
Both the gain and the cost per use vanish as $k$ grows. For a flat Schmidt spectrum, both vanish for every $k$.

The dyadic bound gives a sharper estimate of the gain.
Let $V_s$ be the variance of $-\log_2 s_i$ under the Schmidt probabilities.
For independent draws $i_1,\ldots,i_k$, put $S_k\coloneqq-\sum_{a=1}^k\log_2 s_{i_a}$ and $L_k\coloneqq\lfloor S_k\rfloor$.
Since $0\le S_k-L_k<1$, the standard deviation of $L_k$ is at most $\sqrt{kV_s}+1/2$.
Adding an independent uniform variable on $[0,1)$ to $L_k$ gives a continuous variable with differential entropy $\Ent(L_k)$ and variance $\Var(L_k)+1/12$.
The Gaussian maximizes differential entropy at fixed variance, so Equation~\eqref{eq:gapbound} gives
\begin{align}
 I_k-\chi_k
 &\le\log_2 3+\tfrac12\log_2\!\left[2\pi e\left((\sqrt{kV_s}+\tfrac12)^2+\tfrac1{12}\right)\right].
 \label{eq:gapblock}
\end{align}
Thus permuting whole blocks adds at most $\tfrac12\log_2 k+O_\psi(1)$ bits per block, uniformly over channels. Here $O_\psi(1)$ denotes a term bounded in magnitude by a constant depending only on $\psi$.
Even when permutations offer no gain, the product rate can still exceed $\chi(\cN)$.

\section{Advantages of assistance and gains from permutations}
\label{sec:applications}

How much does sharing $\rho$ improve on the one-use Holevo information $\chi(\cN)$ when Alice uses local operations?
How much more can she transmit by also permuting the channel inputs?
We call the first increase the \emph{advantage of assistance} $A_\rho(\cN)$.
The second is the \emph{gain from permutations} $G_\rho^\pi(\cN)$ defined in Corollary~\ref{cor:cost}.
For a fixed pair $(\rho,\cN)$, these increases are
\begin{align}
 A_\rho(\cN)&\coloneqq C_\rho^\otimes(\cN)-\chi(\cN),&
 G_\rho^\pi(\cN)&=C_\rho^{\otimes\pi}(\cN)-C_\rho^\otimes(\cN).
 \label{eq:twogains}
\end{align}
Both differences are nonnegative. Alice can discard her shares to attain $\chi(\cN)$ and can choose the identity permutation to retain the product rate.
When $\chi(\cN)=C(\cN)$, the first difference measures the improvement over the unassisted capacity.

\summary{Organization of this section.}
Section~\ref{sec:assistancetest} gives a single-letter test for an advantage from assistance and relates the two gains in Equation~\eqref{eq:twogains}.
Section~\ref{sec:pinching} compares the two gains on pinching channels. It characterizes when product encoding attains the BSST rate and shows that the gain from permutations can grow without bound for mixed states.
Sections~\ref{sec:bases} and~\ref{sec:mc} identify cases in which product encoding attains the semi-global capacity.
Section~\ref{sec:werner} shows that permutations alone can match this rate and beat the unassisted capacity even for a noisy singlet with no dense-coding advantage.

\subsection{Single-letter test for an advantage from assistance}
\label{sec:assistancetest}

We test whether one additional local operation can improve an optimal unassisted ensemble.

\begin{theorem}[Single-letter test for an advantage from assistance\newresult]\label{thm:threshold}
Fix a state--channel pair $(\rho_{E_AE_B},\cN_{A\to B})$ and let $\zeta_B$ be the mean output of an ensemble attaining $\chi(\cN)$.
The following statements are equivalent:
\begin{enumerate}[label=(\roman*),leftmargin=*,itemsep=1pt]
 \item Some local operation $\cE$ gives $\Rel(\omega^\cE\Vert\zeta_B\otimes\rho_{E_B})>\chi(\cN)$, where $\omega^\cE$ is defined in Equation~\eqref{eq:signals}.
 \item $C_\rho^\otimes(\cN)>\chi(\cN)$.
 \item $C_\rho^{\otimes\pi}(\cN)>\chi(\cN)$.
\end{enumerate}
The same equivalence holds if the capacity in~(iii) is replaced by $C_\rho^{\otimes\pi}(\cN,r)$ for any fixed $r\ge0$.
\end{theorem}

\begin{proof}
The information-radius theorem~\cite{SchumacherWestmoreland2001} gives $\max_\tau\Rel(\cN(\tau)\Vert\zeta_B)=\chi(\cN)$.
Thus every signal is supported on $\supp\zeta_B\otimes\supp\rho_{E_B}$, to which we restrict the proof.

\emph{Achievability.}
Suppose $\cE$ satisfies~(i). Alice can discard her share to realize an optimal unassisted ensemble with full-rank mean $\bar\omega=\zeta_B\otimes\rho_{E_B}$ on this support.
Adding $\cE$ with probability $\epsilon$ gives an ensemble $P_\epsilon$ with mean $\bar\omega_\epsilon=(1-\epsilon)\bar\omega+\epsilon\omega^\cE$.
Equation~\eqref{eq:donald1} gives
\begin{align}
 \chi_\rho(\cN,P_\epsilon)
 &=(1-\epsilon)\chi(\cN)+\epsilon\Rel(\omega^\cE\Vert\bar\omega)
 -\Rel(\bar\omega_\epsilon\Vert\bar\omega). \label{eq:radiusperturb}
\end{align}
By~(i), the sum of the first two terms exceeds $\chi(\cN)$ by a positive multiple of $\epsilon$.
The last term is $O(\epsilon^2)$ since it is smooth and minimized at $\epsilon=0$.
For sufficiently small $\epsilon>0$, Corollary~\ref{cor:productsc} gives~(ii). Equation~\eqref{eq:roadmap} then gives~(iii) and the same strict inequality at every budget.

\emph{Converse.}
Suppose no local operation satisfies~(i).
For every ensemble $P$, Equation~\eqref{eq:donald2} with $\tau=\zeta_B$ gives
\begin{align}
 \MI_\rho(\cN,P)
 &=\sum_x P(x)\Rel(\omega^x\Vert\zeta_B\otimes\rho_{E_B})-\Rel(\bar\omega_B\Vert\zeta_B)
 \le \chi(\cN).
 \label{eq:thresholdconverse}
\end{align}
Maximizing over $P$ and applying Theorem~\ref{thm:capacity} rules out~(iii).
Since Alice can always attain $\chi(\cN)$ with product encoding, Equation~\eqref{eq:roadmap} gives equality with $\chi(\cN)$ for every budget.
\end{proof}

In terms of the two differences in Equation~\eqref{eq:twogains}, the equivalence of~(ii) and~(iii) in Theorem~\ref{thm:threshold} reads
\begin{align}
 A_\rho(\cN)>0
 &\quad\Longleftrightarrow\quad A_\rho(\cN)+G_\rho^\pi(\cN)>0.
 \label{eq:assistanceimplication}
\end{align}
Thus a positive gain from permutations requires a strict advantage from assistance.
If product encoding cannot exceed $\chi(\cN)$, no permutation budget can help.
A strict advantage from assistance alone does not guarantee a gain from permutations.
The next section illustrates both possibilities by varying the shared state on a single qutrit channel.

\subsection{Pinching channels and the role of the shared state}
\label{sec:pinching}\label{sec:threshold}\label{sec:pinmixed}\label{sec:pinspectrum}\label{sec:pinone}\label{sec:pinqcurve}\label{sec:pingrowing}

A pinching channel transmits a classical sector label and a noiseless quantum system within each sector.
We use this structure to determine when assistance improves on the unassisted capacity and when the assisted rate reaches the BSST capacity.
Even on a fixed channel, two shared states that attain the BSST rate can yield different gains from permutations.

Let $P_1,\ldots,P_\ell$ be nonzero pairwise orthogonal projections on $A$ summing to $\1_A$ and identify $B$ with $A$. The ranges of the projections $P_i$ are the sectors of the pinching channel $\cP$ (without a permutation superscript). The channel removes coherence between distinct sectors. Write $d_i$ for the sector dimensions and $u$ for the sector law of the BSST-optimal input $\tau^\star$,
\begin{align}
 \cP(T)&\coloneqq \sum_{i=1}^{\ell}P_i T P_i,\qquad d_i\coloneqq \rank P_i,\qquad d\coloneqq \sum_i d_i,
 \label{eq:pinchannel}\\
 Z&\coloneqq \sum_i d_i^2,\qquad u_i\coloneqq \frac{d_i^2}{Z},\qquad
 \tau^\star\coloneqq \sum_i u_i\frac{P_i}{d_i}.
 \label{eq:pinbsst}
\end{align}
An orthonormal basis adapted to the sectors attains the output dimension bound, so $\chi(\cP)=C(\cP)=\log_2 d$.
The input $\tau^\star$ attains the BSST capacity $\capa(\cP)=\log_2 Z$~\cite[Equations~(110) and~(111)]{WangHayashi2021}.

\summary{Separable shared states.}
If $\rho=\sum_j q_j\alpha^j_{E_A}\otimes\beta^j_{E_B}$ is separable, both gains in Equation~\eqref{eq:twogains} vanish for every channel.
For any local operation $\cE$, joint convexity of relative entropy and the information-radius bound of Section~\ref{sec:assistancetest} give
\begin{align}
 \Rel(\omega^\cE\Vert\zeta_B\otimes\rho_{E_B})
 &\le \sum_j q_j\Rel\left(\cN(\cE(\alpha^j))\Vert\zeta_B\right)
 \le\chi(\cN).
 \label{eq:separablebound}
\end{align}
Here the two states in the relative entropy on the left are mixtures with the same weights $q_j$ and the same factor $\beta^j$ in each term.
Thus no local operation satisfies condition~(i) of Theorem~\ref{thm:threshold}, and both the product and semi-global capacities equal $\chi(\cN)$.
Applying the same argument to $\rho^{\otimes k}$ gives $\chi_k=I_k=\chi(\cN^{\otimes k})$ for every $k$. The collective formula in Table~\ref{tab:roadmap} and Equation~\eqref{eq:unassistedcapacity} then give $C_\rho(\cN)=C(\cN)$.

\summary{A test using conditional entropy.}
Suppose $C(\cN)=\chi(\cN)$, as for entanglement-breaking channels by Shor's additivity theorem~\cite{Shor2002}.
Superadditivity gives $\chi(\cN^{\otimes k})=kC(\cN)$ for every $k$.
Since $C_\rho(\cN)=\sup_{k\ge1} I_k/k$ by Theorem~\ref{thm:regularization}, Theorem~\ref{thm:threshold} gives $C_\rho(\cN)>C(\cN)$ exactly when condition~(i) holds for some block $(\rho^{\otimes k},\cN^{\otimes k})$.

For $\cP$, the uniform ensemble of basis states gives the unassisted center $\1/d$, and the block centers are its tensor powers.
Since $\Rel(\omega^\cE\Vert\1/d\otimes\rho_{E_B})=\log_2 d-\Ent(B{\mid}E_B)_{\omega^\cE}$, condition~(i) reduces to negative conditional entropy.
For the identity channel, define the dense-coding gain on $k$ copies by
\begin{align}
 \Delta_k(\rho;A)&\coloneqq \max_{\cE:E_A^k\to A^k}
 \left[-\Ent(A^k{\mid}E_B^k)_{(\cE\otimes\id)(\rho^{\otimes k})}\right].\label{eq:densegain}
\end{align}
Preparing a fixed pure state gives $\Delta_k\ge0$. The block test gives $C_\rho(\id_A)>\log_2 d$ exactly when some $\Delta_k>0$.
If $\cP$ has a sector of dimension at least two, this strict advantage survives pinching. In fact,
\begin{align}
 C_\rho^{\otimes\pi}(\cP)>\log_2 d
 &\quad\Longleftrightarrow\quad
 \exists\,\cE:\ \Ent(B{\mid}E_B)_{\omega^\cE}<0,\label{eq:pinthr}\\
 C_\rho(\cP)>\log_2 d
 &\quad\Longleftrightarrow\quad C_\rho(\id_A)>\log_2 d. \label{eq:pinmixed}
\end{align}
For the forward implication in Equation~\eqref{eq:pinmixed}, Bob can simulate pinching after noiseless transmission. For the reverse implication, choose $k$ with $\Delta_k>0$ by the block test above. Take $n\ge k$ large enough that $(\max_i d_i)^n\ge d^k$. Alice can then embed the output of the optimizing $k$-use map isometrically into $n$ copies of the largest sector and ignore the other $n-k$ shares. Pinching preserves the embedded state. The additional reference systems are independent, so the conditional entropy remains $-\Delta_k$. Applying Theorem~\ref{thm:threshold} to this $n$-use block and repeating the block gives a strict gain per use.

\summary{Equality conditions at the BSST rate.}
To determine which states attain $\log_2 Z$, we examine the mutual information between the output $B$ and a reference $R$. Write the output as a classical sector label $F$ and a quantum system $V$ of dimension $d_i$ on branch $F=i$. Let $w$ denote the law of $F$ and set $L(w)\coloneqq\sum_i w_i\log_2 d_i$. The chain rule gives
\begin{align}
 \MI(R{:}B)
 &=\Ent(B)-\Ent(F{\mid}R)-\Ent(V{\mid}FR)
 \label{eq:pinchain}\\
 &\le \Ent(w)+2L(w)
 =\log_2 Z-\Rel(w\Vert u).
 \label{eq:pinceiling}
\end{align}
Indeed, $\Ent(B)\le\Ent(w)+L(w)$, $\Ent(F{\mid}R)\ge0$, and $\Ent(V{\mid}F=i,R)\ge-\log_2 d_i$. Equation~\eqref{eq:pinceiling} forces $w=u$ at the BSST rate. All three entropy bounds must also be tight. Sending half of a purification $\varphi^\star$ of $\tau^\star$ achieves this. The reference identifies the sector perfectly and is maximally entangled with $V$ on each branch, giving the BSST value directly~\cite{BSST2002}.

\summary{Dephasing the sector label.}
Since pinching erases coherence between sectors, a mixed state can give the same output as $\varphi^\star$.
In matching bases for $A$ and $E_B$, let $\Phi_i$ be a maximally entangled state of rank $d_i$ on the two copies of sector $i$.
For a sector distribution $p$ and, in particular, the BSST-optimal distribution $u$ in Equation~\eqref{eq:pinbsst}, write
\begin{align}
 \sigma_p&\coloneqq \sum_i p_i\Phi_i,&
 \sigma_u&=\sum_i u_i\Phi_i. \label{eq:pinresourcemix}
\end{align}
Dephasing Bob's sector label in $\ket{\varphi^\star}=\sum_i\sqrt{u_i}\ket{\Phi_i}$ gives $\sigma_u$, which is mixed for more than one sector.
Both states give Bob the same joint output when Alice sends her share through $\cP$.
Their common output saturates Equation~\eqref{eq:pinceiling}, so Theorem~\ref{thm:permonly} and Corollary~\ref{cor:bsst} give
\begin{align}
 C_{\sigma_u}^{\pi}(\cP)
 &= C_{\sigma_u}^{\otimes\pi}(\cP)
 =\MI(A{:}E_B)_{\sigma_u}
 =\Ent(u)+2L(u)=\log_2 Z. \label{eq:pinmixedrate}
\end{align}
The sector labels agree on the two shares, contributing $\Ent(u)$ bits of mutual information. Within sector $i$ the maximally entangled pair contributes another $2\log_2 d_i$ bits, which average to $2L(u)$.
By Equation~\eqref{eq:bsst}, the exponential strong converse at $\log_2 Z$ also holds for $\sigma_u$ under collective encoding.

\summary{A spectral criterion for pure states.}
For a general pure state $\psi_{E_AE_B}$, Theorem~\ref{thm:capacity} reduces attainment of $\log_2 Z$ to equality in Equation~\eqref{eq:pinceiling} with $R=XE_B$. The question is whether the Schmidt vectors of $\psi$ can supply the maximally entangled pairs needed in each sector. Write $\psi_{E_B}=\sum_j\lambda_j Q_j$ on its support, with distinct $\lambda_j>0$. The eigenspace of $\lambda_j$ has dimension $m_j\coloneqq\rank Q_j$ and probability $p_j\coloneqq\lambda_j m_j$. Let $J$ denote the outcome of measuring $\{Q_j\}$ on $E_B$.

Within an eigenspace of dimension $m$, all Schmidt probabilities are equal. A group of $d_i$ Schmidt vectors can therefore supply a maximally entangled pair for sector $i$. If we assign $k_i$ such groups to sector $i$, the conditional probability of that sector given this eigenspace is $d_i k_i/m$. Mixing these allocations across local letters gives the polytope
\begin{align}
 \cV_m
 &\coloneqq \operatorname{conv}\left\{
 \left(\frac{d_i k_i}{m}\right)_{i=1}^{\ell}:
 k_i\in\bZ_{\ge0},\quad\sum_i d_i k_i=m\right\},
 \label{eq:pinhull}
\end{align}
where $\operatorname{conv}$ denotes the convex hull. We set $\cV_m\coloneqq\varnothing$ if there is no integer allocation.

For example, take sectors of dimensions $(1,2)$. An eigenspace of dimension one can supply only a singleton, so $\cV_1=\{(1,0)\}$. An eigenspace of dimension two can supply either two singletons or one doublet. Mixing these two allocations gives every distribution on the two sectors.

For an ensemble of local operations, let $v_j=(v_{j,i})_{i=1}^\ell$ be the conditional distribution of the sector $F$ given the eigenspace label $J=j$.
With permutations, the target distribution $u$ need only hold on average over eigenspaces. Product encoding requires $u$ within \emph{each} eigenspace.
The distinction is whether the sector label can be made independent of the eigenspace label while attaining the BSST rate.
The following criterion shows that the integer constraints in Equation~\eqref{eq:pinhull} remain necessary even when Alice can apply arbitrary CPTP maps to individual copies.

\begin{proposition}[Spectral criterion for attaining the BSST rate\newresult]\label{prop:pinspectral}
For a pure resource $\psi$ and a pinching channel $\cP$, the equality $C_\psi^{\otimes\pi}(\cP)=\log_2 Z$ holds if and only if there are distributions $v_j$ satisfying
\begin{align}
 v_j&\in\cV_{m_j}\quad\text{for every }j,\qquad \sum_j p_j v_j=u.
 \label{eq:pinfeasible}
\end{align}
When these distributions exist, the minimum residual correlation at $\log_2 Z$ is
\begin{align}
 r_\star(\psi,\cP)
 &=\min_{\substack{v_j\in\cV_{m_j}\\\sum_jp_jv_j=u}}
     \sum_j p_j\Rel(v_j\Vert u).
 \label{eq:pinsat}
\end{align}
In particular, $C_\psi^\otimes(\cP)=\log_2 Z$ if and only if $u\in\cV_{m_j}$ for every $j$.
\end{proposition}

The objective in Equation~\eqref{eq:pinsat} is the mutual information $\MI(J{:}F)$ under the law $p_jv_{j,i}$.
If Equation~\eqref{eq:pinfeasible} fails, Theorem~\ref{thm:capacity} implies exponential decay of the success probability at the BSST rate.

At equality in Equation~\eqref{eq:pinceiling}, Bob can identify the sector from his share given the local letter. Within sector $i$, the output is maximally entangled with a subsystem of his share. Thus each nonzero eigenvalue of his conditional state has multiplicity divisible by $d_i$.
Conversely, Alice can group the Schmidt vectors according to a feasible allocation and randomize within eigenspaces and sectors so that only the correlation between $J$ and $F$ remains in the mean state.
Section~\ref{app:curve} proves both directions.

\summary{Product encoding with one large sector.}
Let $\varphi^\star_{AE_B}$ purify the BSST input $\tau^\star$ in Equation~\eqref{eq:pinbsst}.
Permutations alone attain $\log_2 Z$ by Corollary~\ref{cor:bsst}. The sector dimensions now determine the Schmidt spectrum, so Proposition~\ref{prop:pinspectral} gives a criterion for product encoding in terms of the channel alone.
To see when product encoding can match this rate, consider a channel with one sector of dimension $q$ and $a$ one-dimensional sectors.
Only the large sector requires groups of more than one Schmidt vector, which simplifies the minimization in Equation~\eqref{eq:pinsat}.

\begin{corollary}[One sector of dimension $q$ and $a$ singletons\newresult]\label{cor:pinclosed}
For integers $q\ge2$ and $a\ge1$, set
\begin{align}
 p&\coloneqq \frac{q^2}{q^2+a},\qquad
 s\coloneqq \min\left\{p,\frac{q\lfloor a/q\rfloor}{a}\right\},\qquad
 t\coloneqq 1-\frac{as}{q^2}.
 \label{eq:pinbinary}
\end{align}
The minimum permutation budget for attaining $\log_2(q^2+a)$ is
\begin{align}
 r_\star(\varphi^\star,\cP)
 &=h_2(p)-p h_2(t)-(1-p)h_2(s),
 \label{eq:pinclosed}
\end{align}
where $p$ is the target probability of the large sector. At the optimum, $t$ and $s$ are its conditional probabilities given the eigenspaces of $\varphi^\star_{E_B}$ with eigenvalues $q/Z$ and $1/Z$, respectively.
\end{corollary}
It suffices to record whether a group goes to the large sector, since Alice can distribute the remaining indices uniformly among the singletons. The eigenspace of dimension $a$ accommodates at most $\lfloor a/q\rfloor$ groups of size $q$. This limits how closely its conditional probability $s$ can approach $p$. Section~\ref{app:curve} derives Equation~\eqref{eq:pinclosed} from this constraint.

\summary{A product code for unequal sector sizes.}
For dimensions $(2,1,1)$, Equation~\eqref{eq:pinclosed} gives $s=t=p=2/3$ and $r_\star=0$. The Schmidt probabilities factor as
\begin{align}
 (1/3,1/3,1/6,1/6)&=(2/3,1/3)\otimes(1/2,1/2).
 \label{eq:pinbell}
\end{align}
Alice discards her share of the first factor, leaving a Bell pair in the second. Four Pauli encodings on this pair produce orthogonal Bell states in the doublet. Preparing either singleton gives two more messages that Bob distinguishes by the sector label. All six messages are perfectly distinguishable in one use. Consequently
\begin{align}
 C_{\varphi^\star}^{\otimes}(\cP)
 &=C_{\varphi^\star}^{\otimes\pi}(\cP)=C_{\varphi^\star}(\cP)=\log_2 6 .
 \label{eq:pinequal}
\end{align}
For the BSST purification $\varphi^\star$, this six-message code is a counterexample to the strict inequality claimed for unequal sector dimensions by Wang and Hayashi~\cite[Proposition~25]{WangHayashi2021}.
Their proof of the strict inequality in Equation~(G.148) invokes Proposition~7~\cite[Appendix~G]{WangHayashi2021}.
In proving Proposition~7, they treat each optimal local operation as unitary on the Schmidt support~\cite[Appendix~D]{WangHayashi2021}.
Here nonunitary CPTP maps attain both maxima. Under Equation~\eqref{eq:semi-global-encoder}, Proposition~\ref{prop:pinspectral} gives the exact condition for a strict gap at $\varphi^\star$. At least one eigenspace must have $u\notin\cV_{m_j}$.

\summary{The cost and gain of permutations on a qutrit channel.}
Removing one singleton leaves sectors of dimensions $(1,2)$.
With a product state, permuting identical, uncorrelated shares conveys no information, while product encoding achieves $\log_2 3$ bits per use by transmitting orthogonal basis states.
The comparison reverses for the BSST purification $\varphi^\star$.
The one-dimensional eigenspace of $\varphi^\star_{E_B}$ cannot supply a pair of Schmidt vectors for the doublet.
Since the target distribution $u$ assigns the doublet positive probability, Proposition~\ref{prop:pinspectral} gives
$C_{\varphi^\star}^{\otimes}(\cP)<\log_2 5=C_{\varphi^\star}^{\pi}(\cP)$.

We can now compare the minimum permutation budget with the gain over product encoding in Equation~\eqref{eq:gaincost}.
At the BSST rate, the one-dimensional eigenspace of $\varphi^\star_{E_B}$ supplies the entire singleton probability $1/5$, leaving the doublet to the other eigenspace.
The labels $J$ and $F$ thus determine each other, and Corollary~\ref{cor:pinclosed} gives
\begin{align}
 r_\star(\varphi^\star,\cP)&=h_2(1/5)\simeq0.721928 .
 \label{eq:pinqutrit}
\end{align}
By Equation~\eqref{eq:saturationchi}, the largest $\chi_{\varphi^\star}(\cP,P)$ among ensembles attaining $\log_2 5$ is $\log_2 5-h_2(1/5)=8/5$ bits per use.
To obtain the product rate and the full capacity curve, we optimize over $P$ at each budget using Theorem~\ref{thm:budget}.

In the Schmidt basis, $\varphi^\star_{E_B}=\diag(1/5,2/5,2/5)$, where $\diag$ denotes the diagonal matrix with the indicated entries.
Let $x$ and $y$ denote the probabilities of the singleton conditional on the low and high eigenspaces, respectively.
The total singleton probability $w$ and the entropy difference $\delta$ used below are
\begin{align}
 w&\coloneqq (x+4y)/5,\qquad \delta\coloneqq h_2(2/5)-h_2(1/5).
 \label{eq:pinqparameters}
\end{align}
Both $\chi_{\varphi^\star}(\cP,P)$ and $\MI_{\varphi^\star}(\cP,P)$ depend on the average letter entropy.
For fixed $x,y$, it suffices to minimize this entropy over mixtures of six assignments. Each sends zero or one low index and zero, one, or two high indices to the singleton.
For each such mixture, let $c$ denote the excess of its average letter entropy over $h_2(1/5)$. The resulting triples $(x,y,c)$ form the polytope
\begin{align}
 \cK\coloneqq \operatorname{conv}\left\{
 (0,0,0),\ (1,0,0),\ (0,\tfrac12,\delta),\
 (1,\tfrac12,\tfrac45),\ (0,1,\tfrac45),\ (1,1,\tfrac45)\right\}.
 \label{eq:pinqvertices}
\end{align}

\begin{proposition}[Qutrit capacity at every budget\newresult]\label{prop:pinqcurve}
For every $r\ge0$,
\begin{align}
 C_{\varphi^\star}^{\otimes\pi}(\cP,r)
 &=\max_{(x,y,c)\in\cK}
 \left[\frac95-w-c+\min\left\{h_2(w),\
 r+\frac{h_2(x)+4h_2(y)}5\right\}\right].
 \label{eq:pinqcurve}
\end{align}
In particular, the product capacity is
\begin{align}
 C_{\varphi^\star}^{\otimes}(\cP)
 &=\frac95+\frac15\log_2\frac32+\frac45\log_2\left(1+2^{-1-5\delta/2}\right)
 \simeq2.241577 .
 \label{eq:pinqproduct}
\end{align}
\end{proposition}

The entropy bound for each letter is concave in the effect selecting the singleton.
Section~\ref{app:curve} uses this concavity to reduce arbitrary local operations to projections and then to the six assignments in Equation~\eqref{eq:pinqvertices}. It also constructs optimal ensembles and computes the curve.

\begin{figure}[htbp]
 \centering
\includegraphics[width=.98\linewidth]{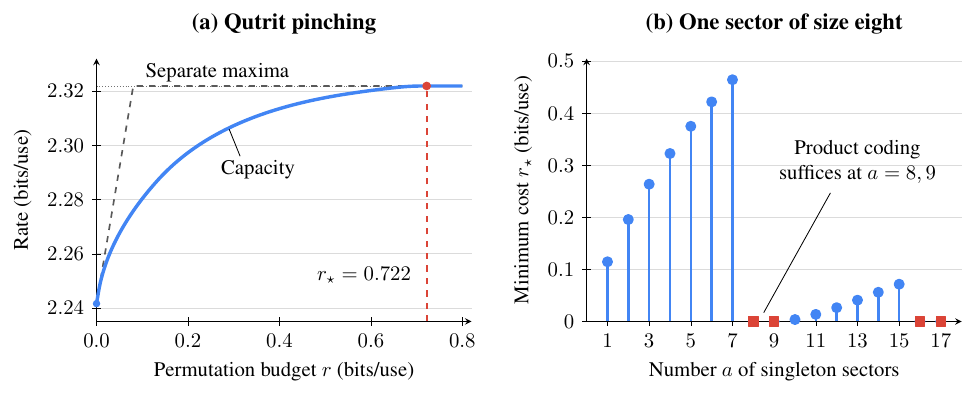}
\caption{\textbf{The minimum permutation budget can exceed the rate gain and can vanish for unequal sector sizes.} Alice and Bob share a purification of the input $\tau^\star$ in Equation~\eqref{eq:pinbsst} per use. Rates and budgets are in bits per use. (a) For sector dimensions $(1,2)$, the solid blue capacity curve reaches $\log_2 5$ at the vertical red line $r_\star=h_2(1/5)\simeq0.7219$. The dashed upper bound $\min\{C_{\varphi^\star}^{\otimes}(\cP)+r,\log_2 5\}$ reaches $\log_2 5$ already at $r\simeq0.0804$. (b) For one sector of dimension eight and $a$ singletons, circles give the minimum budget for $\log_2(64+a)$ from Equation~\eqref{eq:pinclosed}. Squares mark where product encoding suffices, as at $a=8,9$. The cost is positive again at $a=10$.}
 \label{fig:pincost}
\end{figure}

Figure~\ref{fig:pincost}(a) compares the capacity with the upper bound obtained by maximizing the two terms in Equation~\eqref{eq:budgetmin} separately.
Figure~\ref{fig:pincost}(b) shows how the minimum budget varies with the number of singletons for $q=8$.

For the qutrit channel, Equation~\eqref{eq:pinqproduct} gives the rate gain in bits per use,
\begin{align}
 G_{\varphi^\star}^\pi(\cP)
 &=\log_2 5-C_{\varphi^\star}^{\otimes}(\cP)\simeq0.080351 . \label{eq:pingain}
\end{align}
The cost in Equation~\eqref{eq:pinqutrit} is nearly nine times the gain.
A budget of $1/2$ bit per use lies between them, so
\begin{align}
 C_{\varphi^\star}^{\otimes\pi}(\cP,1/2)
 &<\min\{C_{\varphi^\star}^{\otimes}(\cP)+1/2,C_{\varphi^\star}^{\otimes\pi}(\cP)\}=\log_2 5 .
 \label{eq:pinstrict}
\end{align}
The separate maxima overestimate the rate because a single ensemble must supply both the local information and the correlations that allow Bob to distinguish the permutations.
As the number of sectors grows, the cost of attaining the BSST rate can diverge even when product encoding approaches that rate.

\begin{proposition}[Vanishing gain with a diverging minimum budget\newresult]\label{prop:pinvanish}
Let $\cP_m$ have $m\ge2$ sectors of dimensions $m,m+1,\ldots,2m-1$, and let $\varphi_m^\star$ purify the corresponding BSST input. For $u$ as in Equation~\eqref{eq:pinbsst},
\begin{align}
 r_\star(\varphi_m^\star,\cP_m)&=\Ent(u)\ge\log_2 m-2, \label{eq:pingrowing}\\
 0<G_{\varphi_m^\star}^\pi(\cP_m)
 &= O\left(\frac{\log_2 m}{m}\right).
 \label{eq:pinvanish}
\end{align}
\end{proposition}

Each eigenspace has dimension less than $2m$, so it can supply only one group at capacity. Its dimension fixes the sector and conversely.
Thus the upper bound on the cost in Equation~\eqref{eq:gapexact} is tight for this family.
A product code can nevertheless approach capacity by grouping Schmidt vectors of nearly equal weight across eigenspaces.
Section~\ref{app:approximation} proves both bounds.

\summary{Different gains at the same semi-global capacity.}
Return to the qutrit channel with sector dimensions $(1,2)$ and compare two states that attain the BSST capacity of $\log_2 5$ bits per use.
With a Bell pair $\Phi_2$ on the doublet, Alice's four Pauli operations produce four orthogonal Bell states at Bob's end.
Sending the singleton gives a fifth distinguishable message.
Product encoding thus attains $\log_2 5$, leaving no room for permutations to increase the rate.

Now replace the Bell pair by the product state $\Phi_1=\ketbra{00}$ with probability $1/5$, giving $\sigma_u$ in Equation~\eqref{eq:pinresourcemix}.
Both parties can read the sector label locally without disturbing the state.
The product state supports three distinguishable messages and the Bell pair supports five.
Proposition~\ref{prop:mixgain} below gives the exact product rate $\tfrac15\log_2 3+\tfrac45\log_2 5$, while permutations alone still attain $\log_2 5$ by Equation~\eqref{eq:pinmixedrate}.
The two differences in Equation~\eqref{eq:twogains} are therefore
\begin{align}
 A_{\Phi_2}(\cP)&=\log_2(5/3),&
 G_{\Phi_2}^\pi(\cP)&=0,\label{eq:bellgains}\\
 A_{\sigma_u}(\cP)&=\tfrac45\log_2(5/3),&
 G_{\sigma_u}^\pi(\cP)&=\tfrac15\log_2(5/3)\simeq0.14739.\label{eq:mixedgains}
\end{align}
The total improvement over $\log_2 3$ is the same in both cases.
For $\sigma_u$, permutations account for one fifth of this improvement.
This gain also exceeds the $0.08035$ bits per use in Equation~\eqref{eq:pingain} for the purification $\varphi^\star$.
Bob can simulate any product code for $\sigma_u$ starting from $\varphi^\star$ by dephasing his sector label before decoding.
Here dephasing strictly lowers the product capacity while preserving the semi-global capacity.

\summary{Maximizing the gain over the mixing probabilities.}
For a fixed pinching channel $\cP$, we now vary the sector probabilities in the mixture $\sigma_p$ of Equation~\eqref{eq:pinresourcemix}. Define
\begin{align}
 Z_i&\coloneqq\sum_j d_j\min\{d_i,d_j\},&
 S&\coloneqq\sum_i\frac{d_i^2}{Z_i}.
 \label{eq:mixgainnotation}
\end{align}
Under the divisibility assumption below, Alice can send $Z_i$ perfectly distinguishable messages using $\Phi_i$.

\begin{proposition}[Maximum permutation gain for mixtures of sector states\newresult]\label{prop:mixgain}
Suppose $d_i$ divides $d_j$ whenever $d_i\le d_j$. Then
\begin{align}
 C_{\sigma_p}^\otimes(\cP)&=\sum_i p_i\log_2 Z_i,&
 \max_p G_{\sigma_p}^\pi(\cP)&=\log_2 S.
 \label{eq:mixgain}
\end{align}
The maximum is over all sector distributions and is attained at $p_i^\star=d_i^2/(Z_i S)$.
For $\sigma_{p^\star}$, permutations alone attain the semi-global capacity.
\end{proposition}

Appendix~\ref{app:mixgain} proves Proposition~\ref{prop:mixgain} by conditioning on the shared sector label.
For the qutrit channel, $Z_1=3$ and $Z_2=5$.
The largest gain in this family is $\log_2(17/15)\simeq0.18057$ bits per use, attained at Bell-pair weight $12/17$.
At weight $4/5$, the semi-global rate reaches the BSST capacity. Reducing the weight to $12/17$ lowers the product rate by more than it lowers the semi-global rate.

\summary{Unbounded gain for mixed states.}
For an integer $K\ge2$, take $m_k=8^{K-1-k}$ sectors of dimension $4^k$ for each $k=0,\ldots,K-1$.
All sector dimensions are powers of four, so Proposition~\ref{prop:mixgain} applies.
For every sector $i$ of dimension $4^k$, grouping the terms of $Z_i$ by dimension gives
\begin{align}
 Z_i&=\sum_{h=0}^{K-1}m_h 4^h\min\{4^k,4^h\}
 =m_k 4^{2k}\sum_{h=0}^{K-1}2^{-|h-k|}<3m_k 4^{2k}.
 \label{eq:mixlevels}
\end{align}
By Equation~\eqref{eq:mixlevels}, the $m_k$ sectors of each dimension contribute more than $1/3$ to $S$.
The gain for $\sigma_{p^\star}$ therefore exceeds $\log_2(K/3)$ bits per use.
It grows without bound as the dimensions increase. Whether this is possible for pure states remains open.

If every sector is one-dimensional, pinching simply measures in a fixed basis.
Alice can then select any outcome by sending a basis vector. The next section treats this case and other channels with a classical input or output.

\subsection{Classical inputs and complementary measurements}
\label{sec:bases}

If the channel prepares its output from a classical label that Alice can select, shared entanglement cannot increase the capacity. We compare this case with a channel that chooses between complementary measurements and reports the setting and outcome.

For a classical--quantum channel $\cN(\tau)=\sum_j\bra j\tau\ket j\,\sigma_B^j$, every input with reference $R$ induces a classical label $J$ from which $B$ is prepared. Data processing gives $\MI(R{:}B)\le\MI(J{:}B)\le\chi(\cN)$ because Alice can select $j$ directly. Maximizing over purifications and applying BSST~\cite{BSST2002,Shirokov2012} shows
\begin{align}
 C(\cN)=\chi(\cN)=C_\rho^\otimes(\cN)
 &=C_\rho^{\otimes\pi}(\cN)=C_\rho(\cN)=\capa(\cN).
 \label{eq:cq}
\end{align}

These equalities hold for every permutation budget. A channel with classical output can behave differently when Alice cannot choose the outcome in advance.

Let $\cM_d$ measure a $d$-dimensional input in either the standard basis $Z$ or the discrete Fourier basis $X$, each with probability $1/2$. It reports both the setting and the outcome~\cite{GarciaPatronMatthewsWinter2018}. Entropic uncertainty~\cite{MaassenUffink1988} bounds the unassisted Holevo information by $\frac12\log_2 d$, and uniform standard-basis inputs attain this bound. The channel is entanglement breaking, so this is also its unassisted capacity. We compare the assisted rates of this channel with those of the noiseless channel.

\begin{proposition}[Rate bounds for two complementary measurements\newresult]\label{prop:twobasis}
For the channel $\cM_d$ and any resource, product encoding attains the semi-global capacity at every permutation budget. In particular,
\begin{align}
 C_\rho^{\otimes\pi}(\cM_d)&=C_\rho^\otimes(\cM_d)\le\tfrac12 C_\rho^{\otimes\pi}(\id_A),\label{eq:basesproduct}\\
 C_\rho(\cM_d)&\le\tfrac12 C_\rho(\id_A).
 \label{eq:basesglobal}
\end{align}
\end{proposition}
\begin{proof}
Input Weyl operators permute the outcomes in each basis. Adding a uniform Weyl rotation to the local letter preserves the letter entropies and makes the mean output uniform and independent of $E_B$.
By Equations~\eqref{eq:IP} and~\eqref{eq:introsplit}, this eliminates the residual correlation without decreasing the assisted mutual information. Hence product encoding attains the semi-global capacity.

Pair each string of settings $s$ with the string $\bar s$ obtained by switching the basis at every position. The resulting product bases are mutually unbiased in dimension $d^k$. For any $k$-use letter $\eta_{A^kE_B^k}$ before measurement, write $Z_s$ for the outcome in basis $s$. The uncertainty relation with quantum memory~\cite{Berta2010} gives
\begin{align}
 \Ent(Z_s{\mid}E_B^k)_\eta+\Ent(Z_{\bar s}{\mid}E_B^k)_\eta
 &\ge k\log_2 d+\Ent(A^k{\mid}E_B^k)_\eta. \label{eq:basesuncertainty}
\end{align}
The setting contributes $k$ independent bits. Averaging over complementary pairs and using Equation~\eqref{eq:densegain} thus bounds each letter's conditional output entropy below by $k+(k\log_2 d-\Delta_k)/2$.
The mean output entropy is at most $k(1+\log_2 d)$, so $I_k\le(k\log_2 d+\Delta_k)/2$.
On $\id_A$, uniform Weyl rotations of an encoder attaining $\Delta_k$ maximize the mean output entropy without changing the conditional entropy, giving $I_k=k\log_2 d+\Delta_k$.
Taking $k=1$ gives the first bound by Theorem~\ref{thm:capacity}. Taking the supremum of the rates per use gives the second by Theorem~\ref{thm:regularization}.
\end{proof}

The uncertainty relation used in Proposition~\ref{prop:twobasis} bounds the sum of the conditional entropies for two complementary measurements. If Bob can predict the standard-basis outcome perfectly, only the Fourier-basis entropy remains to be evaluated.

\subsection{Exact rates for maximally correlated states}
\label{sec:mc}

For maximally correlated states aligned with the standard basis, the semi-global and collective capacities of the two-basis channel each equal half the corresponding dense-coding capacity. Both bounds in Proposition~\ref{prop:twobasis} are therefore tight. The dense-coding gain also determines the increase over the unassisted erasure capacity.

Take $E_A=A$ and choose the standard basis on each system. A maximally correlated state has the form
\begin{align}
 \rho&\coloneqq \sum_{i,j=1}^d a_{ij}\ket{ii}\bra{jj},&
 v_i&\coloneqq a_{ii},&
 g_\rho&\coloneqq \Ent(v)-\Ent(a), \label{eq:mc}
\end{align}
where $a$ is a density matrix. This family includes all pure states written in Schmidt bases. Its dense-coding gain is $g_\rho=\Rel(a\Vert\diag v)=-\Ent(E_A{\mid}E_B)_\rho$. In each row of Table~\ref{tab:rates}, product encoding attains the collective capacity. Permutations alone attain it whenever $v$ is uniform.
The erasure channel $\cE_{d,p}$ transmits the input with probability $q=1-p$ and otherwise returns an orthogonal erasure flag.

\begin{table}[htbp]
\manuscripttablestyle
\begin{tabular*}{\linewidth}{@{\extracolsep{\fill}}lccc@{}}
\toprule
\tableheading{Channel} & \tableheading{$C(\cN)$} & \tableheading{$C_\rho^{\pi}(\cN)$} & \tableheading{$C_\rho^\otimes(\cN)=C_\rho^{\otimes\pi}(\cN)=C_\rho(\cN)$}\\
\midrule
Identity $\id_A$ & $\log_2 d$ & $\Ent(v)+g_\rho$ & $\log_2 d+g_\rho$\\
Erasure $\cE_{d,p}$ & $q\log_2 d$ & $q[\Ent(v)+g_\rho]$ & $q[\log_2 d+g_\rho]$\\
Two bases $\cM_d$ & $\tfrac12\log_2 d$ & $\tfrac12[\Ent(v)+g_\rho]$ & $\tfrac12[\log_2 d+g_\rho]$\\
\bottomrule
\end{tabular*}
\caption{\textbf{Product encoding attains the collective capacity for all three channels with a maximally correlated state.} Rates are in bits per use. In Equation~\eqref{eq:mc}, $v$ is the diagonal of $a$ and $g_\rho=\Ent(v)-\Ent(a)$. The second column gives the unassisted capacity and the third gives the rate with permutations alone. The erasure channel transmits with probability $q=1-p$, and one of the two measurement bases is the correlated basis.}
\label{tab:rates}
\end{table}

\summary{Noiseless transmission and erasure.}
Write $D_{\to}(\rho)$ for the one-way distillable entanglement from Alice to Bob. Applying local preprocessing to $k$ copies and then the hashing inequality~\cite{DevetakWinter2005} gives $\Delta_k\le kD_{\to}(\rho)$. The classical side channel used in this comparison is available only in the distillation protocol.

For Equation~\eqref{eq:mc}, the identity map gives coherent information $g_\rho$ per copy, and the matching upper bound holds even for two-way distillation~\cite[Lemma~3.2]{LeditzkyDattaSmith2018}. Hence $\Delta_k=kg_\rho$.
The identity-channel formula in Section~\ref{sec:bases} gives the first row of Table~\ref{tab:rates}. Since the semi-global and collective rates coincide, the erasure bounds of Proposition~\ref{prop:erasure} in Section~\ref{sec:dense} agree and give the second row.
The rates with permutations alone follow from Theorem~\ref{thm:permonly} and conditioning on the erasure flag.

\summary{Complementary measurements.}
Bob predicts the standard outcome perfectly from $E_B$. Each Fourier outcome has probability $1/d$ and leaves a conditional reference state unitarily equivalent to $a$ by a diagonal phase change. Hence
\begin{align}
 \Ent(Z{\mid}E_B)&=0,&
 \Ent(X{\mid}E_B)&=\log_2 d+\Ent(a)-\Ent(v)=\log_2 d-g_\rho.
 \label{eq:basesmc}
\end{align}
The setting is independent of the reference. The direct mutual information between the channel output and $E_B$ is therefore $[\Ent(v)+g_\rho]/2$. Uniform Weyl letters make the output uniform and independent of $E_B$ on average while preserving the conditional entropies. They attain $[\log_2 d+g_\rho]/2$ and hence both upper bounds in Proposition~\ref{prop:twobasis}.

\summary{Two roles of local operations.}
On the identity channel, no fixed local operation can increase $\MI(E_A{:}E_B)_\rho$. Thus the entire gap $\log_2 d-\Ent(v)$ in the first row requires Alice to vary her local operation with the message. For uniform $v$, all three rows have zero gap between permutation-only and collective encoding. Mixed states with this property give examples in which the common rate lies strictly below the BSST value.

In contrast, a single basis change can suffice on the two-basis channel. Take $\beta_t\coloneqq t\ketbra{\Phi^+}+(1-t)\ketbra{\Phi^-}$ with $\ket{\Phi^\pm}\coloneqq (\ket{00}\pm\ket{11})/\sqrt2$. Its aligned rate on $\cM_2$ is $1-h_2(t)/2$ in all assisted columns. Let $\sigma_x$ denote the Pauli $X$ matrix. Rotating Alice's share by $U\coloneqq \exp(-\mathrm{i}\pi\sigma_x/4)$ gives the state $\widetilde\beta_t$. The two measured axes now probe correlations of magnitude $|2t-1|$. In either basis Bob's conditional states have eigenvalues $t,1-t$ and his marginal is maximally mixed. Therefore
\begin{align}
 C_{\widetilde\beta_t}^{\pi}(\cM_2)&=1-h_2(t),&
 C_{\widetilde\beta_t}^{\otimes\pi}(\cM_2)= C_{\widetilde\beta_t}(\cM_2)&=1-\tfrac12 h_2(t).
 \label{eq:rotation}
\end{align}
Before permuting her shares, Alice can apply the same rotation $U^\dagger$ to each share, independently of the message. At $t=1/4$, this fixed rotation raises the rate from $0.18872$ to $0.59436$ bits per use, taking it above the unassisted capacity of $1/2$ bit per use.
Figure~\ref{fig:examples}(a) shows the increase due to the rotation. Product encoding already attains the upper curve by Proposition~\ref{prop:twobasis}, so $G_{\widetilde\beta_t}^\pi(\cM_2)=0$ for every $t$.

For the maximally correlated states in Table~\ref{tab:rates}, zero dense-coding gain $g_\rho=\Rel(a\Vert\diag v)=0$ forces $a$ to be diagonal.
The state in Equation~\eqref{eq:mc} is then separable, so it cannot improve on $C(\cN)$ for any channel by Equation~\eqref{eq:separable-reduction}.

\subsection{Permutations of noisy singlets on a depolarizing channel}
\label{sec:werner}
Even when the dense-coding gain is zero, permutations alone can yield a rate above the unassisted capacity.
For $0\le p\le1$, consider the noisy singlet and the qubit depolarizing channel
\begin{align}
 \rho_p&\coloneqq p\ketbra{\psi^-}+(1-p)\1/4,\qquad
 \ket{\psi^-}\coloneqq (\ket{01}-\ket{10})/\sqrt2,\label{eq:werner}\\
 \cM_-(T)&\coloneqq (2\tr(T)\1-T)/3.
 \label{eq:depol}
\end{align}
\begin{figure}[!htb]
\centering
\includegraphics[trim=2pt 2pt 2pt 2pt]{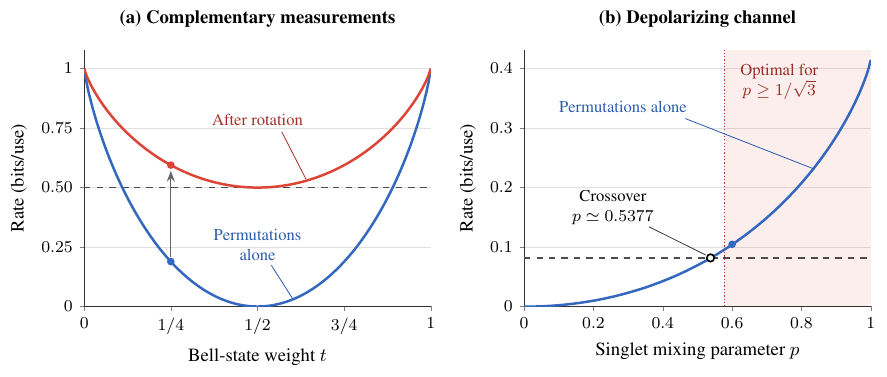}
\caption{\textbf{A fixed rotation can restore a rate advantage, and permuting noisy singlets can suffice to exceed the unassisted capacity.} Blue curves give rates with permutations alone. Dashed lines give unassisted capacities. (a) On $\cM_2$, applying $U^\dagger$ to each share of $\widetilde\beta_t$ raises the rate to the red curve in Equation~\eqref{eq:rotation}. The arrow marks $t=1/4$. (b) On $\cM_-$, the blue curve crosses the unassisted rate at the open circle. Red shading marks the range where Proposition~\ref{prop:werner} proves optimality among semi-global encoders. At the filled point ($p=3/5$), the noisy singlet has zero one-way distillable entanglement, yet permutations alone and product encoding both attain the same rate above the unassisted capacity.}
\label{fig:examples}
\end{figure}

B\"auml, Winter, and Yang~\cite{BaumlWinterYang2019} used this depolarizing map in their channel construction. Here Alice sends her shares directly through $\cM_-$. We first identify a range of $p$ for which permutations alone attain the full semi-global capacity.
\begin{proposition}[Optimality on the direct depolarizing channel\newresult]\label{prop:werner}
For $1/\sqrt3\le p\le1$,
\begin{align}
 C_{\rho_p}^{\pi}(\cM_-)=C_{\rho_p}^{\otimes\pi}(\cM_-)
 &=2-\Ent\left(\tfrac{1-p}{4},\tfrac{3+p}{12},\tfrac{3+p}{12},\tfrac{3+p}{12}\right).
 \label{eq:permwerner}
\end{align}
\end{proposition}
Section~\ref{app:werner} proves Proposition~\ref{prop:werner} using an output purity bound and Proposition~\ref{prop:localtest}.
By Theorem~\ref{thm:permonly} and Equation~\eqref{eq:wernereigenvalues}, the permutation-only rate in Figure~\ref{fig:examples}(b) exceeds the unassisted capacity above $p\simeq0.53767$.
Optimality among semi-global encoders is guaranteed for $p\ge1/\sqrt3$.

At $p=3/5$, the state has a symmetric extension on Bob's side~\cite{Chen2014}, so $D_{\to}(\rho_{3/5})=0$.
As in Section~\ref{sec:mc}, the bound $\Delta_k\le kD_{\to}(\rho)$ then rules out any gain on the identity and erasure channels.
On $\cM_-$, however, the rates in bits per use satisfy
\begin{align}
 C_{\rho_{3/5}}^{\otimes\pi}(\cM_-)&= C_{\rho_{3/5}}^{\pi}(\cM_-)\simeq0.10454
 >C(\cM_-)=1-h_2(1/3)\simeq0.08170.
 \label{eq:wernercomparison}
\end{align}
By covariance, product encoding also attains Equation~\eqref{eq:permwerner} for $p\ge1/\sqrt3$.
At $p=3/5$, permutations alone and local operations alone thus give the same advantage $A_{\rho_{3/5}}(\cM_-)\simeq0.02283$ bits per use, with $G_{\rho_{3/5}}^\pi(\cM_-)=0$.
Whether collective encoding improves this rate remains open.

\section{Toward a single-letter formula for the collective capacity}
\label{sec:collective}

Our ultimate goal is a single-letter formula for the collective capacity.
Such a formula would settle the vanishing-error capacity problem for every state--channel pair under unrestricted encoding.
As a first step, we express the collective capacity as the regularized assisted mutual information.
Comparing this expression with the single-letter formula in Theorem~\ref{thm:capacity} raises two questions.
How much can Alice gain over the semi-global capacity by acting jointly on her shares?
When this gain is positive, can we still evaluate the collective capacity without regularization?
We address both questions below.

\summary{Organization of this section.}
Section~\ref{sec:regularization} establishes the regularized formula in Theorem~\ref{thm:regularization}.
Section~\ref{sec:blocklimit} characterizes when permutations alone attain the collective capacity and shows that the gain over semi-global encoding can be unbounded.
Section~\ref{sec:purebudget} derives a single-letter formula for pure states on pinching channels and examines when a finite block attains the capacity.
Section~\ref{sec:dense} exhibits a collective gain in dense coding with a mixed state and bounds the collective capacity of erasure channels.
Section~\ref{sec:collective-obstacles} examines why a single-letter formula for the collective capacity is difficult to obtain, even for channels whose unassisted capacity equals their Holevo information.

\subsection{Regularization of the assisted mutual information}
\label{sec:regularization}

Consider the block construction of Section~\ref{sec:gap} for an arbitrary shared state $\rho$.
Joint operations within blocks of $k$ channel uses yield $\chi_k/k$ bits per use, or $I_k/k$ if Alice can also permute the blocks.
The two rates can differ for finite $k$, but both converge to the collective capacity.

\begin{theorem}[Regularization of the assisted mutual information\newresult]\label{thm:regularization}
For every state--channel pair, the collective capacity with vanishing error satisfies
\begin{align}
 C_\rho(\cN)&=\lim_{k\to\infty}\frac{\chi_k}{k}
 =\lim_{k\to\infty}\frac{I_k}{k}
 =\sup_{k\ge1}\frac{I_k}{k}, \label{eq:regularized}
\end{align}
where $\chi_k$ and $I_k$ are defined in Equations~\eqref{eq:blockinfo-chi-k} and~\eqref{eq:blockinfo-mutual-k}, respectively.
The first equality follows by specializing the wiretap formula of Cai and Winter~\cite[Equation~(5)]{CaiWinter2024} to classical communication.
\end{theorem}

\begin{proof}
\emph{Achievability.}
Fix $k$ and treat $\cN^{\otimes k}$ as a single channel assisted by $\rho^{\otimes k}$.
For every $R<I_k/k$, Theorem~\ref{thm:capacity} gives semi-global codes of rate $kR$ per block with vanishing error as the number of blocks grows.
Alice applies a joint operation to the $k$ shares in each block and then permutes the blocks.
Together these operations form an admissible collective encoder on the original channel.
If fewer than $k$ uses remain, Alice sends fixed inputs and Bob ignores the corresponding outputs.
Taking the supremum over $k$ gives $C_\rho(\cN)\ge\sup_{k\ge1}I_k/k$.

\emph{Converse.}
Consider a collective code with $M_k$ equiprobable messages and average error $\varepsilon_k$ on $k$ channel uses.
Each message specifies one operation $E_A^k\to A^k$.
The resulting ensemble is admissible in the maximization defining $\chi_k$.
The Holevo bound and Fano's inequality therefore give
\begin{align}
 (1-\varepsilon_k)\log_2 M_k &\le \chi_k+h_2(\varepsilon_k).
 \label{eq:collectivefano}
\end{align}
Tensoring ensembles makes both $\chi_k$ and $I_k$ superadditive.
Since $\chi_k\le I_k\le 2k\log_2 d_B$, Fekete's lemma identifies each normalized limit with its supremum.
Dividing Equation~\eqref{eq:collectivefano} by $k$, letting $k\to\infty$ with $\varepsilon_k\to0$, and using the achievability bound gives
\begin{align}
 C_\rho(\cN)
 &\le \lim_{k\to\infty}\frac{\chi_k}{k}
 \le \lim_{k\to\infty}\frac{I_k}{k}
 = \sup_{k\ge1}\frac{I_k}{k}
 \le C_\rho(\cN).
 \label{eq:collectivesandwich}
\end{align}
Equality holds throughout, giving Equation~\eqref{eq:regularized}.
\end{proof}

For each fixed $k$, Theorem~\ref{thm:capacity} also gives an exponential strong converse above $I_k/k$ bits per channel use for encoders that act independently on blocks before permuting them.
The exponent may depend on $k$, so this argument gives no uniform exponential bound for unrestricted collective codes.

\subsection{Optimality of permutations and gains from joint processing}
\label{sec:blocklimit}

\summary{Testing optimality across all blocklengths.}
Suppose $E_A=A$. By additivity of mutual information, permuting unprocessed blocks gives $kC_\rho^\pi(\cN)$ bits per block.
For $\cE:E_A^k\to A^k$, define $\omega^\cE_{B^kE_B^k}$ by Equation~\eqref{eq:signals} for the pair $(\rho^{\otimes k},\cN^{\otimes k})$.
Permutations alone attain the collective capacity, $C_\rho^\pi(\cN)=C_\rho(\cN)$, if and only if for every $k$ and every such $\cE$,
\begin{align}
 \Rel\left(\omega^\cE_{B^kE_B^k}\Vert
 (\omega_B^{\id})^{\otimes k}\otimes\rho_{E_B}^{\otimes k}\right)&\le kC_\rho^\pi(\cN).
 \label{eq:allblocks}
\end{align}
Here $\omega_B^{\id}$ is the marginal of the single-use state in Equation~\eqref{eq:identitystate}.
Expanding the relative entropy gives the left-hand side of Equation~\eqref{eq:permequality} for the block.
By Proposition~\ref{prop:localtest}, $I_k=kC_\rho^\pi(\cN)$ exactly when Equation~\eqref{eq:allblocks} holds for all such maps.
A single violation gives $C_\rho(\cN)\ge I_k/k>C_\rho^\pi(\cN)$.

\summary{Two sources of a collective gain.}
Alice can ignore her shares and prepare any ensemble of inputs across $k$ uses, so $I_k\ge\chi(\cN^{\otimes k})$.
Equation~\eqref{eq:localrole} and data processing give $I_1\le\chi(\cN)+\MI(E_A{:}E_B)_\rho$.
By Theorem~\ref{thm:regularization}, for every $k\ge1$,
\begin{align}
 C_\rho(\cN)-C_\rho^{\otimes\pi}(\cN)
 &\ge \frac{I_k}{k}-I_1
 \ge \frac{\chi(\cN^{\otimes k})}{k}-\chi(\cN)-\MI(E_A{:}E_B)_\rho.
 \label{eq:collective-gap-bound}
\end{align}
For a channel with $C(\cN)>\chi(\cN)$~\cite{Hastings2009,FukudaWolf2007}, choose a pure state whose entanglement entropy is less than half this gap.
Its mutual information is twice that entropy, so $C_\rho^{\otimes\pi}(\cN)<C(\cN)\le C_\rho(\cN)$.

For any fixed shared state $\rho$, the collective gain over semi-global encoding can even grow without bound.
Wang~\cite[Corollary~1.3]{WangHolevo2026} and Cheng, Lovitz, and Wu~\cite[Theorem~1]{ChengLovitzWu2026} constructed channel families with $\chi(\cN)\to0$ and $\chi(\cN^{\otimes 2})/2\to\infty$.
Since $\MI(E_A{:}E_B)_\rho$ is fixed, Equation~\eqref{eq:collective-gap-bound} with $k=2$ shows that the gain diverges along these families.

Joint processing can also make better use of the shared state itself.
To isolate this effect, we turn to channels with additive unassisted capacity, beginning with the pinching channels of Section~\ref{sec:pinching}.

\subsection{Pure states and pinching channels}
\label{sec:purebudget}\label{sec:pinblocks}

For a pure state $\psi$, the Schmidt multiplicities enter the criterion for attaining the BSST rate of a pinching channel under semi-global encoding (Proposition~\ref{prop:pinspectral}). Under collective encoding, only the entanglement entropy $E\coloneqq\Ent(\psi_{E_B})$ matters. We prove this reduction for arbitrary channels using Shor's entanglement budget~\cite{Shor2004} and then evaluate the collective capacity for pinching channels.

To express the budget on a block of $k$ uses, consider an ensemble of inputs $\tau^x_{A^k}$ with probabilities $p(x)$. Let $\varphi^x_{RA^k}$ purify $\tau^x_{A^k}$ and set $\omega^x\coloneqq(\id_R\otimes\cN^{\otimes k})(\varphi^x)$. For $\omega_{XRB^k}\coloneqq\sum_x p(x)\ketbra{x}\otimes\omega^x$, define
\begin{align}
 F_k(E)&\coloneqq \max_{\{p(x),\tau^x\}:\,\sum_xp(x)\Ent(\tau^x)\le kE}\MI(XR{:}B^k)_\omega.
 \label{eq:limitedfunctional}
\end{align}
The capacities with one prescribed copy of $\psi$ per use satisfy
\begin{align}
 C_\psi^{\otimes\pi}(\cN)&\le F_1(E)\le C_\psi(\cN)
 =\sup_{k\ge1} F_k(E)/k. \label{eq:budgettradeoff}
\end{align}
Section~\ref{app:purebudget} shows how to implement the entanglement budget using only the prescribed copies and channel uses. By Equation~\eqref{eq:budgettradeoff}, any strict increase from $F_1(E)$ to $\sup_k F_k(E)/k$ separates the two encoding models. The example of Zhu, Zhuang, and Shor~\cite[Theorem~1]{ZhuZhuangShor2017} gives such an increase even for a channel with additive unassisted classical capacity.

For a pinching channel, the sector label reaches Bob without assistance. The extra bits that dense coding can convey within a sector are limited by both the entanglement supply and the sector dimension.

\begin{proposition}[Pure-state tradeoff for pinching\newresult]\label{prop:pinpure}
For a pure shared state of entanglement entropy $E$ and a pinching channel $\cP$ as in Section~\ref{sec:pinching}, the collective capacity is
\begin{align}
 C_\psi(\cP)&=\max_w\left[\Ent(w)+L(w)+\min\{E,L(w)\}\right]. \label{eq:pinpure}
\end{align}
Here $w$ ranges over probability distributions on the sectors and $L(w)\coloneqq \sum_i w_i\log_2 d_i$. In particular, $C_\psi(\cP)=\log_2 Z$ precisely when $E\ge L(u)$.
\end{proposition}
\begin{proof}
\emph{Converse.} In each use the output records a classical sector and retains a quantum state within that sector. For an ensemble on $k$ copies, let $w$ be the average of the $k$ sector marginals. Subadditivity and concavity give $\Ent(B^k)\le k[\Ent(w)+L(w)]$. Two constraints limit the additional rate that can come from a negative conditional entropy.

First, for each letter Bob's reference has entropy $kE$, so $\Ent(B^k{\mid}XE_B^k)\ge-kE$. Second, the classical sector string has nonnegative conditional entropy. Given a string $f$, the remaining system has dimension $D_f$, the product of its sector dimensions. Its conditional entropy is at least $-\log_2 D_f$. Averaging over strings gives $\Ent(B^k{\mid}XE_B^k)\ge-kL(w)$. Subtracting the stronger of the two lower bounds from the output entropy and applying Theorem~\ref{thm:regularization} proves the upper bound.

\emph{Achievability.} Choose sector strings of a common type approaching $w$. There are $2^{k[\Ent(w)+o(1)]}$ such strings, each with a noiseless subspace of dimension $2^{k[L(w)+o(1)]}$. Bob can read the string without disturbing the state within that subspace.

Fix $0<s<\min\{E,L(w)\}$. Local Schmidt concentration~\cite{BBPS1996} supplies $\lfloor ks\rfloor$ Bell pairs with vanishing error. In each subspace, group the basis vectors into disjoint sets of size $2^{\lfloor ks\rfloor}$, discarding any remainder. The group index conveys $L(w)-s+o(1)$ bits per use, and dense coding within a group conveys another $2s+o(1)$. No side channel is required. Ordinary basis coding covers $s=0$. Taking the supremum over $s$ and optimizing over $w$ gives Equation~\eqref{eq:pinpure}. Finally, equality in $\Ent(w)+2L(w)\le\log_2 Z$ requires $w=u$, so attaining $\log_2 Z$ is equivalent to $E\ge L(u)$.
\end{proof}

The three terms in Equation~\eqref{eq:pinpure} count the bits per use conveyed by the sector string, the noiseless subspace without assistance, and the additional dense-coding gain, respectively.

For sector dimensions $(1,2)$, $L(u)=4/5$ ebits. A collective encoder can therefore attain $\log_2 5$ bits per use with any pure state of entanglement entropy at least $4/5$. To see what changes under local operations and global permutations, compare two states with one ebit each. One is a maximally entangled qubit pair. The other is a pure two-qutrit state with Schmidt probabilities $(t,(1-t)/2,(1-t)/2)$, where $t\in(1/2,1)$ solves $h_2(t)=t$.

For the qubit pair, the two-dimensional eigenspace can supply either a doublet or two singletons. Mixing these allocations realizes $u$ with zero permutation budget. For the qutrit state, the one-dimensional eigenspace has weight $t>1/5$ and can supply only a singleton. This exceeds the singleton weight in $u$, so Proposition~\ref{prop:pinspectral} rules out the BSST rate even with all permutations available.

\summary{Exact attainment and exponential convergence.}
Proposition~\ref{prop:pinpure} determines when the collective capacity equals $\log_2 Z$.
Can Alice attain this rate by processing blocks of some fixed size $k$ independently, without permuting them?
First suppose that Alice and Bob share the BSST purification $\varphi^\star$ per use. Then
\begin{align}
 \chi_k&=\chi_{(\varphi^\star)^{\otimes k}}(\cP^{\otimes k})= C_{(\varphi^\star)^{\otimes k}}^\otimes(\cP^{\otimes k}).
 \label{eq:pinletters}
\end{align}
The rate $\chi_k/k$ refers to reliable communication over many independent blocks of size $k$.
Exact attainment means $\chi_k=k\log_2 Z$ and allows a nonzero error on a single block.

The channel $\cP^{\otimes k}$ is itself a pinching. Its sectors are strings $f=(i_1,\ldots,i_k)$ of dimension $D_f\coloneqq \prod_{t=1}^k d_{i_t}$, and $\sum_f D_f^2=Z^k$. Its BSST input is $(\tau^\star)^{\otimes k}$. Thus Proposition~\ref{prop:pinspectral} applies to every block.
For example, consider one sector of dimension three and five singletons.
The eigenspace of dimension five cannot supply enough triples in one use.
With two copies, the target sector distribution becomes feasible in every eigenspace. Section~\ref{app:blocks} verifies that
\begin{align}
 \chi_1<\log_2 14,\qquad \chi_2=2\log_2 14.
 \label{eq:pindelay}
\end{align}

Even when a finite block suffices, the first blocklength at which product codes attain the BSST rate can be arbitrarily large.
\begin{proposition}[Arbitrarily delayed exact attainment\newresult]\label{prop:pindelay}
For every positive integer $K$, there is a pinching channel with BSST purification for which $\chi_k<k\log_2 Z$ for all $1\le k\le K$, yet $\chi_k=k\log_2 Z$ for all sufficiently large $k$.
\end{proposition}

The construction uses one sector of dimension $q$ and $2q-1$ singletons. For $k$ uses, each group of Schmidt vectors has size equal to a power of $q$. The smaller groups must absorb the dimensions left over after the larger groups have been assigned. Section~\ref{app:blocks} turns this observation into the exact test in Lemma~\ref{lem:pinremainder} and proves Proposition~\ref{prop:pindelay}.

Table~\ref{tab:pindelays} gives the first successful blocklength in this family. For example, at $q=4096$ the first $32$ blocklengths fail and $k=33$ succeeds. The channel dimension is $3q-1$. How the longest finite delay scales with the dimension remains open.

\begin{table}[H]
\manuscripttablestyle
\begin{tabular*}{\linewidth}{@{\extracolsep{\fill}}lrrrrrrrrr@{}}
\toprule
\tableheading{Sector size $q$} & \tableheading{2} & \tableheading{3} & \tableheading{8} & \tableheading{16} & \tableheading{64} & \tableheading{128} & \tableheading{256} & \tableheading{1024} & \tableheading{4096}\\
\midrule
First blocklength $k$ & 1 & 2 & 2 & 3 & 5 & 6 & 9 & 17 & 33\\
\bottomrule
\end{tabular*}
\caption{\textbf{The first block attaining the full rate without permutations between blocks can be arbitrarily long.} The channel has one sector of size $q$ and $2q-1$ singletons. Alice and Bob share a purification of the input in Equation~\eqref{eq:pinbsst} per use. The second row gives the least $k$ with $\chi_k=k\log_2 Z$, found by multiplying Equation~\eqref{eq:pinremainder} by $Z^k$ and testing the resulting integer inequalities.}
\label{tab:pindelays}
\end{table}

For a general pure state $\psi$, a strict surplus of entanglement above the threshold $L(u)$ controls the rate of convergence even when no finite block suffices.

\begin{proposition}[Exponential convergence to the BSST rate\newresult]\label{prop:exp}
If $E>L(u)$, there is a constant $c>0$ such that, for all sufficiently large $k$,
\begin{align}
 0\le k\log_2 Z-C_{\psi^{\otimes k}}^\otimes(\cP^{\otimes k})&\le 2^{-ck}.
 \label{eq:exp}
\end{align}
For the BSST purification of the $(1,2)$ pinching the left inequality is strict for every finite $k$.
\end{proposition}

When $E>L(u)$, the probability that the Schmidt rank after concentration falls short of the dimension of a typical sector string is exponentially small.
Section~\ref{app:approximation} gives the estimates.

For the BSST purification of the $(1,2)$ pinching channel, $E=\Ent(u)+L(u)>L(u)$.
Yet the smallest eigenvalue $5^{-k}$ of $(\varphi^\star_{E_B})^{\otimes k}$ remains simple for every $k$.
Its eigenspace cannot supply the sector of dimension $2^k$, to which $u^{\otimes k}$ assigns positive probability.
Thus Proposition~\ref{prop:pinspectral} rules out equality at every finite $k$, while Proposition~\ref{prop:exp} gives
$0<k\log_2 5-\chi_k\le 2^{-ck}$ for all sufficiently large $k$.

A pinching channel with a single sector is noiseless, reducing the communication problem to dense coding.

\subsection{Dense coding and erasure channels}
\label{sec:dense}\label{sec:erasure}

For some mixed states, joint processing increases the dense-coding rate even on a noiseless channel. We use covariance to exhibit such a state and then bound the rates under erasure.

\summary{Covariant channels.}
Suppose $\cN$ is covariant under a compact group with an irreducible input representation and a unitary output representation. Let $h\coloneqq\Ent(\cN(\1_A/d_A))$ be the output entropy for the maximally mixed input. Define the minimum conditional output entropy over all encoders on $k$ copies by
\begin{align}
 a_k&\coloneqq \min_{\cE:E_A^k\to A^k}\Ent(B^k{\mid}E_B^k)_{[(\cN^{\otimes k}\circ\cE)\otimes\id](\rho^{\otimes k})}.
 \label{eq:covcost}
\end{align}
Applying the covariance argument of Wang and Hayashi~\cite[Proposition~27 and Remark~28]{WangHayashi2021} on each block and using Theorems~\ref{thm:capacity} and~\ref{thm:regularization} gives
\begin{align}
 \chi_k=I_k&=kh-a_k,& C_\rho^{\otimes\pi}(\cN)&=h-a_1,& C_\rho(\cN)&=h-\inf_k a_k/k.
 \label{eq:covblock}
\end{align}
To see why $\chi_k$ and $I_k$ coincide, average independently over the group on each input. This sends the encoded joint state to $(\1_A/d_A)^{\otimes k}\otimes\rho_{E_B}^{\otimes k}$. By covariance, the corresponding output average is a mixture of unitary conjugates, so averaging cannot decrease entropy. Hence any mean output on $B^k$ has entropy at most $kh$, giving $I_k\le kh-a_k$.

Now take the orbit of a minimizing encoder. Every letter has conditional entropy $a_k$, and the joint mean is a product with output entropy $kh$. A finite convex combination realizes this same mean. The resulting Holevo information is $kh-a_k$, which proves Equation~\eqref{eq:covblock}.

\summary{Dense coding on a noiseless channel.}
For $\id_A$, we have $h=\log_2 d_A$ and $a_k=-\Delta_k(\rho;A)$ by Equation~\eqref{eq:densegain}. Equation~\eqref{eq:covblock} gives the fixed-copy dense-coding formulas~\cite{HorodeckiDense2001,HorodeckiPiani2012}
\begin{align}
 C_\rho^{\otimes\pi}(\id_A)&=C_\rho^\otimes(\id_A)=\log_2 d_A+\Delta_1(\rho;A),\label{eq:singleDC}\\
 C_\rho(\id_A)&=\log_2 d_A+\sup_k\Delta_k(\rho;A)/k. \label{eq:blockDC}
\end{align}
Each block consumes $k$ copies and sends $k$ systems of dimension $d_A$. For every covariant channel in Equation~\eqref{eq:covblock}, product encoding attains the semi-global rate at every budget. Any further gain requires collective preprocessing.

\begin{proposition}[A strict collective gain on a noiseless channel\newresult]\label{prop:densegap}
Let $A=E_A$ and purify $\rho$ on $E_AE_BR$. Denote the complementary marginal on $E_BR$ by $\sigma$.
Equations~\eqref{eq:purificationcost} and~\eqref{eq:regularizedpurificationcost} define the entanglement of purification $E_P$~\cite{Terhal2002} and its regularization $E_P^\infty$, respectively. Dense-coding duality in fixed dimension~\cite{HorodeckiPiani2012} gives
\begin{align}
 C_\rho(\id_A)-C_\rho^{\otimes\pi}(\id_A)&=E_P(\sigma)-E_P^\infty(\sigma). \label{eq:epgap}
\end{align}
There exists a mixed state on $\bC^4\otimes\bC^2$ for which the gap exceeds $0.000455$ bits per use.
\end{proposition}
\begin{proof}
Section~\ref{app:dense} shows that the optimizing purification fits within the prescribed input dimension at every blocklength. For the example, take $\sigma$ to be the two-qubit Werner state with singlet weight $1/64$. Purify it using a four-dimensional $E_A$ and trace out $R$ to obtain the shared state $\rho$. Baghali Khanian and Negari~\cite{BaghaliKhanianNegari2026} proved that $E_P^\infty(\sigma)<E_P(\sigma)$ for this complementary marginal. Their bounds give $C_\rho^{\otimes\pi}(\id_A)\simeq2.150747$ and $C_\rho(\id_A)>2.15120$ bits per use. Section~\ref{app:dense} computes the gap before rounding the rates.
\end{proof}

\summary{Scaling under flagged erasure.}
Let $\cN_q$ transmit the output of $\cN$ with probability $q$ and otherwise return an orthogonal erasure flag, independently on each use. The flag is independent of $X$ and $E_B$. On erasure, the output is fixed and $X$ is independent of $E_B$. Conditioning on the flag therefore gives, for every ensemble $P$,
\begin{align}
 \chi_\rho(\cN_q,P)&=q\,\chi_\rho(\cN,P),&
 \MI_\rho(\cN_q,P)&=q\,\MI_\rho(\cN,P),&
 J_\rho(\cN_q,P)&=q\,J_\rho(\cN,P). \label{eq:erasureensemble}
\end{align}
For $0<q\le1$, the identity $\min\{r,J_\rho(\cN_q,P)\}=q\min\{r/q,J_\rho(\cN,P)\}$ gives $\MI_\rho(\cN_q;r)=q\,\MI_\rho(\cN;r/q)$ upon optimization over $P$. Theorems~\ref{thm:capacity} and~\ref{thm:budget} together with Corollary~\ref{cor:cost} then imply
\begin{align}
 C_\rho^{\otimes\pi}(\cN_q)&=q\, C_\rho^{\otimes\pi}(\cN), \label{eq:scalecapacity}\\
 C_\rho^{\otimes\pi}(\cN_q,r)&=q\, C_\rho^{\otimes\pi}(\cN,r/q),&
 r_\star(\rho,\cN_q)&=q\,r_\star(\rho,\cN).
 \label{eq:scalebudget}
\end{align}
All three quantities vanish at $q=0$. For example, adding an erasure flag to the qutrit channel in Figure~\ref{fig:pincost} scales both axes of its rate curve by $q$.

Taking $\cN=\id_A$ gives the erasure channel. For semi-global encoding, the survival probability scales the entire rate.
A collective encoder can spread information across the block, so an erasure may remove only part of a jointly encoded signal.
We bound the remaining information by comparing each surviving input with the same input conditioned on all its predecessors.

\begin{proposition}[Bounds for the erasure channel\newresult]\label{prop:erasure}
For the $d$-dimensional erasure channel $\cE_{d,p}$ with survival probability $q=1-p$,
\begin{align}
 C_\rho^\otimes(\cE_{d,p})=C_\rho^{\otimes\pi}(\cE_{d,p})
 &=q\,C_\rho^{\otimes\pi}(\id_A)\le C_\rho(\cE_{d,p})\le q\, C_\rho(\id_A).
 \label{eq:erasurebounds}
\end{align}
\end{proposition}
\begin{proof}
For $\cN=\id_A$, maximizing the first identity in Equation~\eqref{eq:erasureensemble} over $P$ gives $\chi_\rho(\cE_{d,p})=q\,\chi_\rho(\id_A)$. Together with Equations~\eqref{eq:scalecapacity} and~\eqref{eq:singleDC}, this proves both equalities. The first inequality holds because every semi-global codebook is admissible under collective encoding.

For the upper bound, let $T$ be the set of surviving positions in a $k$-use code. Write $A_T\coloneqq\bigotimes_{i\in T} A_i$ for the surviving inputs in increasing order of $i$, with the empty product denoting the trivial system.
Let $\eta^x$ be the state before erasure for letter $x$. The erasure pattern is independent of the message and Bob's reference, so the output Holevo information is the average of $\MI(X{:}A_T{\mid}E_B^k)$ over $T$. The entropy of $A_T$ is at most $|T|\log_2 d$. For each letter the chain rule and strong subadditivity give
\begin{align}
 \bE_T\Ent(A_T{\mid}E_B^k)_{\eta^x}
 &=\bE_T\sum_{i\in T}\Ent(A_i{\mid}A_{T\cap\{1,\ldots,i-1\}}E_B^k)_{\eta^x}\label{eq:erasurechain}\\
 &\ge q\sum_{i=1}^k\Ent(A_i{\mid}A_1\cdots A_{i-1}E_B^k)_{\eta^x}
 \ge-q\Delta_k(\rho;A). \label{eq:erasuresurvive}
\end{align}
Conditioning on every earlier input can only lower each entropy in the sum, and each position survives with probability $q$. Since $\bE_T |T|=qk$, the block Holevo information is at most $q[k\log_2 d+\Delta_k(\rho;A)]$. Dividing by $k$ and applying Equations~\eqref{eq:regularized} and~\eqref{eq:blockDC} completes the proof.
\end{proof}
Whenever $C_\rho^{\otimes\pi}(\id_A)=C_\rho(\id_A)$, the bounds in Equation~\eqref{eq:erasurebounds} coincide. This includes pure resources of Schmidt rank at most $d$ and recovers the erasure formula of Wang and Hayashi~\cite[Proposition~30]{WangHayashi2021} for two qudits.
For the mixed state in Proposition~\ref{prop:densegap}, the bounds differ for every $0<q<1$, leaving open how much of the collective gain survives erasure.

\subsection{Why is a single-letter formula for the collective capacity hard?}
\label{sec:collective-obstacles}

A general single-letter formula for $C_\rho(\cN)$ would yield one for $C(\cN)$. As shown in Section~\ref{sec:threshold}, for every separable $\rho$ and every channel,
\begin{align}
 \chi_k=I_k&=\chi(\cN^{\otimes k})\quad(k\ge1),&
 C_\rho(\cN)&=C(\cN). \label{eq:separable-reduction}
\end{align}
For a direct proof, let $J$ label a decomposition of $\rho^{\otimes k}$ into product states across $E_A^k$ and $E_B^k$.
For any ensemble of encoders with label $X$, the pair $(X,J)$ labels an input ensemble for $\cN^{\otimes k}$, and $E_B^k$ can be prepared from $J$ alone.
Hence $\MI(XE_B^k{:}B^k)\le\MI(XJ{:}B^k)\le\chi(\cN^{\otimes k})$ by data processing.
Equation~\eqref{eq:infohierarchy} gives $\chi(\cN^{\otimes k})\le\chi_k\le I_k$.
Theorem~\ref{thm:regularization} and Equation~\eqref{eq:unassistedcapacity} then give the capacity identity.

Hastings~\cite{Hastings2009} disproved additivity of the minimum output entropy.
Together with Shor's equivalence theorem~\cite{ShorAdditivity2004} and the direct-sum construction of Fukuda and Wolf~\cite{FukudaWolf2007}, his result implies that some channels satisfy
\begin{align}
 C(\cN)&\ge\tfrac12\chi(\cN^{\otimes 2})>\chi(\cN). \label{eq:holevo-superadditivity}
\end{align}
Equation~\eqref{eq:holevo-superadditivity} rules out $\chi(\cN)$ as a universal formula for $C(\cN)$.
It leaves open the possibility of a different single-letter expression.
Even optimization over an arbitrary fixed blocklength can be insufficient.
Das~\cite[Theorem~3]{Das2026} constructed channels with $\chi(\cN^{\otimes k})/k<C(\cN)$ for every finite $k$.
For these channels and separable $\rho$, no finite block attains the supremum in Theorem~\ref{thm:regularization}.

We use \emph{single-letter} to mean that the formula involves one channel use and at most one copy of $\rho$, with no regularized quantity in the objective or constraints.
No general formula for $C(\cN)$ is known in this sense.
Schmitt~\cite[Theorem~2.1]{Schmitt2026} reduced the optimization to one input state, but the objective contains the entanglement cost of the joint output--environment state, itself the regularized entanglement of formation.\footnote{A recent preprint by J.~Wang~\cite[Theorem~1]{WangNoncomputability2026} reports that no algorithm approximates $C(\cN)$ to within one bit per use for all finite-dimensional channels with real rational Choi matrices. If confirmed, this would also preclude a uniformly computable formula for $C_\rho(\cN)$ even for a fixed product state.}

Joint processing of the shared state poses a further difficulty even when $C(\cN)=\chi(\cN)$,
an equality that holds for every entanglement-breaking channel by Shor's additivity theorem~\cite{Shor2002}.
By superadditivity, $I_1=C_\rho(\cN)$ holds exactly when $I_k=kI_1$ for all $k$.
The converse in Section~\ref{sec:capconverse} recovers a product state for each message by undoing its permutation.
A collective encoder can prepare an input state that remains entangled across channel uses under every permutation.
For pure states, the entanglement tradeoff in Equation~\eqref{eq:budgettradeoff} can require regularization.
For mixed states, Proposition~\ref{prop:densegap} exhibits a strict collective gain even on a noiseless channel.

For pure states on pinching channels, Proposition~\ref{prop:pinpure} gives a single-letter formula even when $I_1$ falls short, as in the two-qutrit example of Section~\ref{sec:purebudget}.
Finding a single-letter upper bound on $I_k/k$ that is asymptotically tight for every state--channel pair remains open.


\section{Conclusions}
\label{sec:conclusions}

We proved that Wang and Hayashi's single-letter formula~\cite{WangHayashi2021} 
for the semi-global capacity holds for every finite-dimensional state--channel pair, 
resolving their open problem for mixed states.
We also established an exponential strong converse.
Our proof separated the information conveyed by Alice's local operations from that conveyed by the global permutation.
We identified the permutation-only capacity with the mutual information between one channel output and Bob's corresponding share.
We determined when local operations could increase this rate and when permutations alone attained the capacity with unlimited entanglement assistance.
For every fixed budget on the number of distinct permutations, we derived single-letter capacity formulas and exponential strong converses with and without local operations.
These formulas determined both the gain over product encoding and the least budget needed to attain it.
On pinching channels, we showed that the gain could grow without bound for mixed shared states and that the minimum budget could diverge even as the gain vanished.
We proved that a positive gain from permutations required an advantage from assistance. The noisy singlet example showed that assistance could improve the rate even when permutations added nothing to product encoding.
For collective encoding, we obtained the vanishing-error capacity by regularization and showed that joint processing could increase the rate even on a noiseless channel.
We thus fully characterize, both qualitatively and quantitatively, how global permutations contribute to bipartite-state-assisted classical communication with local operations.

We highlight three open questions.
Can the gain over product encoding grow without bound for pure states?
Our permutation budget restricts how many permutations Alice may use.
Which rates remain attainable when a fixed network of switches also restricts which permutations she can implement?
Most~importantly, does the collective capacity admit a single-letter formula for all finite-dimensional state--channel~pairs?

\section*{Acknowledgements}

K.W. was supported by %
the National Natural Science Foundation of China (Grant No.~12504584).
OpenAI's ChatGPT assisted with proof exploration, numerical simulation, figures and writing.
The author takes full responsibility for the results.

\AddToHook{cmd/bibitem/before}{\setlength{\itemsep}{2pt}\setlength{\parsep}{1pt}}
\newcommand{\etalchar}[1]{$^{#1}$}

\appendix
\addtocontents{toc}{\protect\setcounter{tocdepth}{0}}

\section{Exact strong converse exponents and finite-error rates}
\label{app:dispersion}

Above capacity, we determine how fast the optimal success probability decays for product encoding and for permutations alone.
At a fixed error tolerance, we determine the second-order rate for permutations alone.
The finite-block identity in Equation~\eqref{eq:ordersuccess} transfers both permutation-only results to a budget on the number of distinct permutations.

\subsection{Exact strong converse exponents}
\label{app:exponents}

Fix the state and channel. For $R\ge0$, put $M_n=\lceil 2^{nR}\rceil$.
Using the optimal success probabilities of Corollaries~\ref{cor:permbudget} and~\ref{cor:productsc}, define
\begin{align}
 E^{\cF}(R)&\coloneqq\lim_{n\to\infty}-\frac1n\log_2 p_n^\cF(M_n),
 \qquad \cF\in\{\otimes,\pi\},\label{eq:expdef}\\
 E^\pi(R,r)&\coloneqq\lim_{n\to\infty}-\frac1n\log_2 p_n^\pi(M_n,\lfloor 2^{nr}\rfloor).
 \label{eq:expdefbudget}
\end{align}
Proposition~\ref{prop:exactsc} proves existence of these limits. Throughout this appendix, permutation-only encoding assumes $E_A=A$.

For product encoding, one use defines the classical--quantum channel $W:\cE\mapsto\omega^{\cE}$ in Equation~\eqref{eq:signals}.
For permutation-only encoding, a single channel use admits only the identity permutation. We therefore apply the classical--quantum coding theorem to the permutations within a block.
For a classical--quantum channel $V:x\mapsto V(x)$ and $\alpha>1$, write
\begin{align}
 \widetilde\chi_\alpha(V)&\coloneqq\inf_\zeta\sup_x\Ren_\alpha(V(x)\Vert\zeta),\label{eq:cqradius}\\
 \widetilde I_\alpha^{\downarrow\downarrow}(B{:}E_B)_{\omega^{\id}}
 &\coloneqq\inf_{\tau_B,\gamma_{E_B}}\Ren_\alpha(\omega^{\id}\Vert\tau_B\otimes\gamma_{E_B}).
 \label{eq:doublemin}
\end{align}
The first infimum ranges over output states. The second optimizes both factors of the product alternative in Equation~\eqref{eq:permalpha} and gives the doubly minimized sandwiched R\'enyi mutual information~\cite{ChengGao2025,Burri2026}.

\begin{proposition}[Exact strong converse exponents]\label{prop:exactsc}
For all $R,r\ge0$, with $[x]_+=\max\{x,0\}$,
\begin{align}
 E^\otimes(R)&=\sup_{\alpha>1}\frac{\alpha-1}{\alpha}
     \left[R-\widetilde\chi_\alpha(W)\right],\label{eq:expproduct}\\
 E^\pi(R)&=\sup_{\alpha>1}\frac{\alpha-1}{\alpha}
     \left[R-\widetilde I_\alpha^{\downarrow\downarrow}(B{:}E_B)_{\omega^{\id}}\right],\label{eq:expperm}\\
 E^\pi(R,r)&=[R-r]_++E^\pi(\min\{R,r\}).\label{eq:exppermcap}
\end{align}
Equation~\eqref{eq:exppermcap} also holds if the codebook contains at most $L_n$ distinct permutations, where the integers $L_n\ge1$ satisfy $n^{-1}\log_2 L_n\to r$.
\end{proposition}

\begin{proof}
\emph{Classical--quantum coding.}
For a memoryless classical--quantum channel $V$ with arbitrary input alphabet and finite-dimensional output, the theorem of Mosonyi and Ogawa~\cite{MosonyiOgawa2017} gives the exponent at rate $s\ge0$ as
\begin{align}
 e_V(s)&=\sup_{\alpha>1}\frac{\alpha-1}{\alpha}\left[s-\widetilde\chi_\alpha(V)\right].
 \label{eq:moexponent}
\end{align}
We explain why this exponent applies to the exact message counts in Equation~\eqref{eq:expdef}.
For $m$ uses, Equation~\eqref{eq:test} with reference $\zeta^{\otimes m}$ and the averaging argument of Equation~\eqref{eq:capexp} bound the success probability at rate at least $s$ by $2^{-m e_V(s)}$.
This gives the lower bound on the limit inferior of the normalized negative logarithm.
For the reverse bound, the cited theorem gives, for every $\delta>0$, a sequence with lower limiting rate at least $s$ and upper limiting exponent at most $e_V(s)+\delta$.
If a code has too many messages, retain the $\lceil 2^{ms}\rceil$ with largest conditional success probabilities and complete the measurement.
If it has too few, pad it with duplicate inputs and zero decoding effects.
The padding costs at most $o(m)$ in the logarithm of the success probability.
Letting $\delta\to0$ proves the matching upper bound on the limit superior.
Product codes are exactly the codes of $W$ with joint decoding, so Equation~\eqref{eq:expproduct} follows.

\emph{The radius of a permutation ensemble.}
For $k$ uses define the classical--quantum channel $W_k(\pi)=\cP^\pi_{B^k\to B^k}\left[(\omega^{\id})^{\otimes k}\right]$ on $S_k$.
Write $J_\alpha=\widetilde I_\alpha^{\downarrow\downarrow}(B{:}E_B)_{\omega^{\id}}$ and $g_k=\sum_\lambda m_\lambda^2=\binom{k+d_B^2-1}{d_B^2-1}$ as in Lemma~\ref{lem:twirl}.
We claim that for every $\alpha>1$,
\begin{align}
 kJ_\alpha-\log_2 g_k&\le\widetilde\chi_\alpha(W_k)\le kJ_\alpha.
 \label{eq:orbitradius}
\end{align}
The upper bound follows by choosing $(\tau_B\otimes\gamma_{E_B})^{\otimes k}$ in Equation~\eqref{eq:cqradius}, since this reference is invariant under every permutation of $B^k$.

For the lower bound, fix a full-rank reference $\zeta$ on $B^kE_B^k$.
Average its inverse permutations to obtain $\bar\zeta$.
Attach a uniform classical flag $\pi$ to both $W_k(\pi)$ and the constant reference $\zeta$, undo the flagged permutation in both states, and discard the flag.
Data processing gives
\begin{align}
 \Ren_\alpha\left((\omega^{\id})^{\otimes k}\Vert\bar\zeta\right)
 &\le \frac{1}{\alpha-1}\log_2\left(\frac1{k!}\sum_{\pi\in S_k}
 2^{(\alpha-1)\Ren_\alpha(W_k(\pi)\Vert\zeta)}\right)
 \le\max_\pi\Ren_\alpha(W_k(\pi)\Vert\zeta).
 \label{eq:flaggedradius}
\end{align}
The middle expression follows by evaluating the divergence on the classical blocks.

The symmetry of $\bar\zeta$ lets us dominate it by a product across $B^k:E_B^k$ at a polynomial cost.
Use the decomposition in Equation~\eqref{eq:decomp} with subnormalized blocks $Z_\lambda$ on $U_\lambda E_B^k$.
Define a state $\xi$ on $B^k$ by
\begin{align}
 \bar\zeta&=\bigoplus_\lambda Z_\lambda\otimes\frac{\1_{V_\lambda}}{\dim V_\lambda},
 &\xi&\coloneqq\bigoplus_\lambda\frac{m_\lambda}{g_k}\,\1_{U_\lambda}\otimes\frac{\1_{V_\lambda}}{\dim V_\lambda}.
 \label{eq:orbitcenter}
\end{align}
Pinching $Z_\lambda$ in a basis of $U_\lambda$ bounds it above by $m_\lambda$ times its block diagonal part, by Cauchy--Schwarz.
Each diagonal block is bounded by $\tr_{U_\lambda}Z_\lambda\le\bar\zeta_{E_B^k}$. Hence
\begin{align}
 \bar\zeta&\le g_k\,\xi\otimes\bar\zeta_{E_B^k}. \label{eq:orbitdomination}
\end{align}
For $b=(\alpha-1)/\alpha$, the function $t\mapsto t^{-b}$ is operator monotone decreasing.
Writing the trace in Equation~\eqref{eq:renyi} as $\tr[(\rho_0^{1/2}\sigma_0^{-b}\rho_0^{1/2})^\alpha]$ for arguments $\rho_0,\sigma_0$ shows that enlarging the second argument decreases the divergence, by eigenvalue monotonicity.
Scaling that argument by $g_k$ subtracts $\log_2 g_k$.
Thus Equation~\eqref{eq:orbitdomination} gives
\begin{align}
 \Ren_\alpha\left((\omega^{\id})^{\otimes k}\Vert\bar\zeta\right)
 &\ge \Ren_\alpha\left((\omega^{\id})^{\otimes k}\Vert\xi\otimes\bar\zeta_{E_B^k}\right)-\log_2 g_k
 \ge kJ_\alpha-\log_2 g_k. \label{eq:orbitlower}
\end{align}
The last inequality uses additivity of the doubly minimized sandwiched R\'enyi mutual information for $\alpha>1$~\cite{ChengGao2025,Burri2026}.
Full-rank centers suffice in the infimum, since mixing a center with a fraction $\delta$ of the maximally mixed state increases each finite divergence by at most $-\log_2(1-\delta)$.
Together with Equation~\eqref{eq:flaggedradius}, this proves Equation~\eqref{eq:orbitradius}.

\emph{Matching the permutation converse.}
Equation~\eqref{eq:permalpha}, optimized over both factors and $\alpha$, gives the lower bound on the exponent in Equation~\eqref{eq:expperm}.
For the reverse bound, use $m$ independent copies of $W_k$ at rate $kR$ per block.
The resulting $m$ permutations together form a single allowed permutation.
At $n=mk+\ell$ with $0\le\ell<k$, leave the last $\ell$ positions fixed and pad to $M_n$ messages.
For fixed $k$ this costs at most $kR+1$ bits in the logarithm of the success probability.
Equations~\eqref{eq:moexponent} and~\eqref{eq:orbitradius} give
\begin{align}
 \limsup_{n\to\infty}-\frac1n\log_2 p_n^\pi(M_n)
 &\le\frac{e_{W_k}(kR)}{k}
 \le \sup_{\alpha>1}\frac{\alpha-1}{\alpha}(R-J_\alpha)+\frac{\log_2 g_k}{k}.
 \label{eq:orbitexpmatch}
\end{align}
The correction vanishes as $k\to\infty$ and is independent of $\alpha$. This proves Equation~\eqref{eq:expperm}.

\emph{Permutation budget.}
Let $K_n=\min\{M_n,L_n\}$.
Equation~\eqref{eq:ordersuccess} adds $n^{-1}\log_2(M_n/K_n)\to[R-r]_+$ to the exponent for $K_n$ messages.
For $1\le K\le M$, trimming and padding give $p_n^\pi(K)\ge p_n^\pi(M)\ge(K/M)p_n^\pi(K)$.
Since $n^{-1}\log_2 K_n\to\min\{R,r\}$, replacing $K_n$ by $\lceil 2^{n\min\{R,r\}}\rceil$ changes the normalized logarithm of the optimum by $o(1)$.
This proves Equation~\eqref{eq:exppermcap}, including $R=r$ and $r=0$.
\end{proof}

The exponents in Equations~\eqref{eq:expproduct} and~\eqref{eq:expperm} are continuous in $R$, since each is a supremum of affine functions with slopes in $(0,1)$.
Achievability gives zero exponent below capacity, hence also at capacity by continuity. At zero rate one message suffices.
Thus, whenever $r\le\MI(B{:}E_B)_{\omega^{\id}}$, Equation~\eqref{eq:exppermcap} reduces to $E^\pi(R,r)=[R-r]_+$.

\emph{Entropy of the chosen permutation.}
For comparison, let $p_{n,H}^\pi(M,r)$ be the optimum under $\Ent(\Pi)\le nr$ in Corollary~\ref{cor:entropy}.
For $1\le j\le M$, put $t_j=(j-1)/M$ and define
\begin{align}
 h_M(j)&\coloneqq -(1-t_j)\log_2(1-t_j)+t_j\log_2 M,
 & K_H&\coloneqq\max\{1\le j\le M:h_M(j)\le nr\}. \label{eq:entropycount}
\end{align}
Then the exact analogue of Equation~\eqref{eq:ordersuccess} is
\begin{align}
 p_{n,H}^\pi(M,r)&=\frac{K_H}{M}\,p_n^\pi(K_H). \label{eq:entropysuccess}
\end{align}
Indeed, among assignments of $M$ messages to $j$ distinct permutations, the multiplicities $(M-j+1,1,\ldots,1)$ minimize the entropy by concavity, giving $h_M(j)$.
Thus at most $K_H$ permutations occur, and Equation~\eqref{eq:ordersuccess} gives the upper bound.
Conversely, pad an optimal $K_H$-message code with copies of its first permutation and zero decoding effects.
The entropy is at most $h_M(K_H)$ because any repeated permutations merge probability masses. This proves Equation~\eqref{eq:entropysuccess} even when $K_H>n!$.

For $M=M_n$ and $R>0$, the bounds $t_j\log_2 M\le h_M(j)\le t_j\log_2 M+1$ imply $K_H/M\to\min\{1,r/R\}$.
If $r>0$, the optimum lies between $(K_H/M)p_n^\pi(M)$ and $p_n^\pi(M)$, so its exponent is $E^\pi(R)$.
In particular, for $0<r<R<\MI(B{:}E_B)_{\omega^{\id}}$ the optimal success probability tends to $r/R$ by Equation~\eqref{eq:entropysuccess} and achievability.
At $r=0$ a single permutation gives success probability $1/M$ and exponent $R$. At $R=0$ the exponent is always zero.

\subsection{Second-order rates and converse}
We test the joint output state against the product of its marginals. Their relative entropy gives the first-order rate, and the relative entropy variance determines the second-order term.
For $E_A=A$, let $\omega^{\id}$ be the state in Equation~\eqref{eq:identitystate} and set $\sigma\coloneqq\omega^{\id}_B\otimes\rho_{E_B}$. Define
\begin{align}
 D&\coloneqq \Rel(\omega^{\id}\Vert\sigma)=\MI(B{:}E_B)_{\omega^{\id}},\label{eq:dispd}\\
 V&\coloneqq \tr\left[\omega^{\id}\left(\log_2\omega^{\id}-\log_2\sigma-D\1\right)^2\right].\label{eq:dispv}
\end{align}
We work on $\supp\sigma$. In Equation~\eqref{eq:dispv}, we take the logarithm of $\omega^{\id}$ on its support and extend it by zero on its kernel.
Both $D$ and $V$ are evaluated on the prescribed one-use output $\omega^{\id}$.
For second-order asymptotics with unlimited entanglement assistance, where the shared state can also be optimized, see~\cite{DattaTomamichelWilde2016,FangSong2026,BertaCheng2026}.

Let $\Phi$ denote the standard normal distribution function and $M_\infty^\star(n,\varepsilon)$ the largest number of messages that Alice can send using permutations alone with average error at most $\varepsilon$. The subscript $\infty$ allows all permutations. Let $M^\star(n,\varepsilon,L)$ be the corresponding maximum with at most $L$ distinct permutations.

\begin{proposition}[Second-order rate for permutations alone\newresult]\label{prop:dispersion}
For arbitrary $\rho$ and $\cN$ and every fixed $0<\varepsilon<1$,
\begin{align}
 \log_2 M_\infty^\star(n,\varepsilon)
 &=nD+\sqrt{nV}\,\Phi^{-1}(\varepsilon)+O(\log_2 n), \label{eq:dispersion}\\
 \log_2 M^\star(n,\varepsilon,L)
 &=\min\{\log_2 L,\,nD+\sqrt{nV}\,\Phi^{-1}(\varepsilon)\}+O(\log_2 n).
 \label{eq:dispersionbudget}
\end{align}
The second remainder is uniform over integers $L\ge1$. In particular, for $L=\lfloor2^{nr}\rfloor$ at $r=D$, the coefficient of $\sqrt n$ is $\min\{0,\sqrt V\,\Phi^{-1}(\varepsilon)\}$.
\end{proposition}

To bound the number of messages, we turn the decoder into a binary test between $(\omega^{\id})^{\otimes n}$ and $\sigma^{\otimes n}$. Recall the hypothesis-testing divergence
\begin{align}
 \HTdiv^\eta(\xi\Vert\zeta)&\coloneqq -\log_2\min\left\{\tr(T\zeta):\tr(T\xi)\ge1-\eta,\ 0\le T\le\1\right\}.
 \label{eq:dh}
\end{align}
The test in Equation~\eqref{eq:orderbinary} accepts $(\omega^{\id})^{\otimes n}$ with probability at least $1-\varepsilon$ and $\sigma^{\otimes n}$ with probability $1/M$ for any admissible $M$-message code at error $\varepsilon$. Consequently
\begin{align}
 \log_2 M_\infty^\star(n,\varepsilon)&\le\HTdiv^\varepsilon\left((\omega^{\id})^{\otimes n}\Vert\sigma^{\otimes n}\right). \label{eq:dhupper}
\end{align}

To match Equation~\eqref{eq:dhupper}, we need a test that rarely accepts the signal for a competing message.
When the two permutations are drawn independently and uniformly, the expected probability of such an error equals the acceptance probability on the permutation mean.

\subsection{Comparing the permutation mean with the product alternative}

We compare the permutation mean with the product state $\sigma^{\otimes n}$ used in the converse. Lemma~\ref{lem:twirl} bounds the loss in mutual information. To control the acceptance probability of an individual test, we use the decomposition of $B^n$ in Equation~\eqref{eq:decomp} to prove an operator inequality on a subspace of high probability.

Let $\Omega_n$ be the mean in Equation~\eqref{eq:permean} for $\eta=\omega^{\id}$ and a uniform permutation. Discarding the irreducible factors $V_\lambda$ compresses $B^n$ to the direct sum of multiplicity spaces $S\coloneqq\bigoplus_\lambda U_\lambda$. Write $\Gamma_{SE_B^n}$ for the compressed mean and $D_n\coloneqq\dim S$. Then
\begin{align}
 D_n=\sum_\lambda m_\lambda&\le\sum_\lambda m_\lambda^2=\binom{n+d_B^2-1}{d_B^2-1}. \label{eq:dispdim}
\end{align}
The compressed form of $\sigma^{\otimes n}$ is $\Gamma_S\otimes\rho_{E_B}^{\otimes n}$ because the original $B^n$ marginals agree. To recover either state, read the block label $\lambda$ and attach the maximally mixed state on $V_\lambda$.

To compare $\Gamma$ with $\Gamma_S\otimes\rho_{E_B}^{\otimes n}$, we first remove the small eigenvalues of $\Gamma_S$. For $0<\delta<1$, let $P$ project onto the eigenspaces of $\Gamma_S$ with eigenvalues at least $\delta/D_n$. Write $P=\bigoplus_\lambda P_\lambda$ and lift it to $Q\coloneqq\bigoplus_\lambda P_\lambda\otimes\1_{V_\lambda}$, with identities on $E_B^n$ implicit. All signals have the same $B^n$ marginal, and $Q$ commutes with permutations. Since at most $D_n$ eigenvalues are discarded,
\begin{align}
 \tr[(\1-Q)(\omega^{\id})^{\otimes n}]&=\tr[(\1-P)\Gamma_S]\le\delta. \label{eq:disploss}
\end{align}
Pinching $S$ in any orthonormal basis gives $\Gamma\le D_n\1_S\otimes\rho_{E_B}^{\otimes n}$. Indeed, by Cauchy--Schwarz a positive block matrix is bounded above by the number of blocks times its block diagonal part. Each diagonal block is bounded by their sum, $\rho_{E_B}^{\otimes n}$. On the retained subspace, $P\le(D_n/\delta)\Gamma_S$. Projecting the bound on $\Gamma$ and then restoring the irreducible factors gives
\begin{align}
 (P\otimes\1)\Gamma(P\otimes\1)&\le(D_n^2/\delta)\Gamma_S\otimes\rho_{E_B}^{\otimes n},\label{eq:dispcompressed}\\
 Q\Omega_n Q&\le (D_n^2/\delta)\sigma^{\otimes n}. \label{eq:dispcut}
\end{align}
The same projection $Q$ works for every signal. Taking $\delta$ inverse polynomial in $n$ makes the discarded probability small while keeping the factor in Equation~\eqref{eq:dispcut} polynomial.

\subsection{Packing permuted tests}
We construct a decoder by restricting a binary test between $(\omega^{\id})^{\otimes n}$ and $\sigma^{\otimes n}$ to the range of the projection $Q$ in Equation~\eqref{eq:dispcut}. Permuting the restricted test gives one test per message. We bound the probabilities of rejecting the correct signal and accepting a competing signal separately.

Take $n>4/\varepsilon$. We reserve $4/n$ of the error tolerance for the projection and for confusion between codewords. Let $T$ attain $\HTdiv^{\varepsilon-4/n}\left((\omega^{\id})^{\otimes n}\Vert\sigma^{\otimes n}\right)$, abbreviated by $D_n^{\rm h}$. Set $T'\coloneqq QTQ$. The gentle measurement bound and Equation~\eqref{eq:dispcut} give
\begin{align}
 1-\tr[T'\,(\omega^{\id})^{\otimes n}]&\le\varepsilon-4/n+2\sqrt\delta,\label{eq:dispmiss}\\
 \tr(T'\Omega_n)&\le(D_n^2/\delta)\,2^{-D_n^{\rm h}}. \label{eq:dispfalse}
\end{align}
For the first inequality, purify $(\omega^{\id})^{\otimes n}$ to a unit vector $v$ and project to $Qv$. The Hilbert space norm satisfies $\|v-Qv\|\le\sqrt{\delta}$, so any acceptance probability changes by at most $2\sqrt{\delta}$.

Draw $M$ independent uniform permutations and set $T_m\coloneqq \cP^{\pi_m}_{B^n\to B^n}(T')$. For $m\ne j$, the relative permutation $\pi_j^{-1}\pi_m$ is uniform. The expected acceptance probability of the competing test $T_j$ on signal $m$ is therefore $\tr(T'\Omega_n)$, exactly the quantity bounded in Equation~\eqref{eq:dispfalse}.

Use the square-root measurement with effects $S_0^{-1/2}T_mS_0^{-1/2}$, where $S_0\coloneqq\sum_m T_m$ and inverses act on the support. Assign any remainder to one message. For every $c>0$, the Hayashi--Nagaoka inequality~\cite[Lemma~2]{HayashiNagaoka2003} bounds the expected average error by
\begin{align}
 \bE\,\varepsilon_n
 &\le (1+c)(\varepsilon-4/n+2\sqrt\delta)
 +(2+c+c^{-1})(M-1)(D_n^2/\delta)2^{-D_n^{\rm h}}. \label{eq:disperr}
\end{align}
Choose $c\coloneqq n^{-1}$ and $\delta\coloneqq n^{-4}$. To bound the contribution of the $M-1$ competing tests by $1/n$, set
\begin{align}
 M&=1+\left\lfloor
 \frac{2^{D_n^{\rm h}}\delta}{n(2+c+c^{-1})D_n^2}
 \right\rfloor \label{eq:dispM}
\end{align}
Then the right-hand side of Equation~\eqref{eq:disperr} is at most $\varepsilon$ for all sufficiently large $n$, so some deterministic code achieves this error. Since $D_n$ grows at most polynomially by Equation~\eqref{eq:dispdim}, we obtain
\begin{align}
 \log_2 M_\infty^\star(n,\varepsilon)&\ge\HTdiv^{\varepsilon-4/n}\left((\omega^{\id})^{\otimes n}\Vert\sigma^{\otimes n}\right)-O(\log_2 n).
 \label{eq:dhlower}
\end{align}

Equations~\eqref{eq:dhupper} and~\eqref{eq:dhlower} involve the same hypotheses. It remains to check that reducing the error tolerance by $4/n$ preserves the second-order term.

\begin{proof}[Completion of the proof of Proposition~\ref{prop:dispersion}]
For $V>0$, the i.i.d.\ hypothesis-testing expansion~\cite{Li2014} applies to both Equation~\eqref{eq:dhupper} and Equation~\eqref{eq:dhlower}. Its Berry--Esseen bounds are uniform for error levels in a compact subinterval of $(0,1)$. Replacing $\varepsilon$ by $\varepsilon-4/n$ changes the Gaussian term by only $O(n^{-1/2})$. The two bounds thus agree through the second-order term in Equation~\eqref{eq:dispersion}.

When $V=0$, the operator $\log_2\omega^{\id}-\log_2\sigma-D\1$ annihilates the support of $\omega^{\id}$. Hence $\log_2\sigma$ leaves that support invariant, and exponentiating on it gives $\sigma=2^{-D}\omega^{\id}$ there. Every test accepting $(\omega^{\id})^{\otimes n}$ with probability at least $1-\eta$ therefore accepts $\sigma^{\otimes n}$ with probability at least $2^{-nD}(1-\eta)$. The support projection of $(\omega^{\id})^{\otimes n}$ scaled by $1-\eta$ attains this bound. Thus $\HTdiv^\eta\left((\omega^{\id})^{\otimes n}\Vert\sigma^{\otimes n}\right)=nD-\log_2(1-\eta)$, which again gives Equation~\eqref{eq:dispersion}. When $D=0$, the state $\omega^{\id}$ is a product, so all signals coincide and $M_\infty^\star(n,\varepsilon)=\lfloor1/(1-\varepsilon)\rfloor$.

Finally, retaining the messages with the largest conditional success probabilities in an unrestricted code and applying Equation~\eqref{eq:ordersuccess} for the converse give
\begin{align}
 \min\{M_\infty^\star(n,\varepsilon),L\}
 &\le M^\star(n,\varepsilon,L)
 \le\min\left\{M_\infty^\star(n,\varepsilon),\frac{L}{1-\varepsilon}\right\}.
 \label{eq:finitebudget}
\end{align}
The logarithms of these bounds differ by at most $-\log_2(1-\varepsilon)$, independently of $L$.
Equation~\eqref{eq:dispersionbudget} now follows from Equation~\eqref{eq:dispersion}.
\end{proof}

\section{Additional proofs for fixed resources}
\label{app:auxiliary}
We show how to simulate an entanglement budget with a prescribed pure state and how to respect the input dimension in the dense-coding argument of Section~\ref{sec:collective}. We also prove optimality of permutations alone for the noisy singlets in Proposition~\ref{prop:werner}.

\subsection{Simulating an entanglement budget with a prescribed pure state}
\label{app:purebudget}
To prove Equation~\eqref{eq:budgettradeoff}, we relate copies of a prescribed pure state $\psi$ to the average entanglement budget in Equation~\eqref{eq:limitedfunctional}. The key is to account for the forward communication required to prepare the coding states.

Let $E=\Ent(\psi_{E_B})$ as in Section~\ref{sec:purebudget}. Expanding the mutual information for the ensemble in Equation~\eqref{eq:limitedfunctional} gives
\begin{align}
 \MI(XR{:}B^k)_\omega
 &=\Ent(B^k)_\omega
 +\sum_xp(x)\left[\Ent(\tau^x)-\Ent(\omega^x_{RB^k})\right].
 \label{eq:budgetobjective}
\end{align}
The constraint $\sum_x p(x)\Ent(\tau^x)\le kE$ bounds the average entanglement cost of the purifications.

\paragraph{Converse.}
We need an ensemble of purifications to compare an arbitrary encoder with $F_k(E)$. Refine each encoding map by recording its Kraus index $J$. Conditional on the letter $x$ and index $j$, the input on $A^kE_B^k$ is pure. Denote its marginals by $\tau^{xj}$ and $\beta^{xj}$, respectively. For each $x$, the average $\sum_j p(j{\mid}x)\beta^{xj}$ is $\psi_{E_B}^{\otimes k}$. Concavity of entropy and data processing then give
\begin{align}
 \sum_{x,j}p(x,j)\Ent(\tau^{xj})
 &=\sum_{x,j}p(x,j)\Ent(\beta^{xj})\le kE. \label{eq:limitedcost}\\
 \MI(XE_B^k{:}B^k)&\le \MI(XJE_B^k{:}B^k)\le F_k(E).
 \label{eq:limitedupper}
\end{align}
Discarding $J$ gives the first inequality in Equation~\eqref{eq:limitedupper}. For the second, use $XJ$ as the label and $E_B^k$ as the reference in the refined ensemble. Theorem~\ref{thm:capacity} at $k=1$ gives the bound on $C_\psi^{\otimes\pi}(\cN)$. Theorem~\ref{thm:regularization} gives the converse for $C_\psi(\cN)$.

\paragraph{Achievability with the prescribed copies.}
Fix $k$ and an admissible ensemble. Shor's constant-composition code~\cite{Shor2004} uses a supply of purifications $\varphi^x$ in proportions approaching $p(x)$. The message determines how Alice permutes and processes her shares of these purifications. The supply itself can be prepared before the message is chosen. We must account for both the entanglement and the forward communication used in this preparation.

Assume $E>0$ and $C(\cN)>0$. Reserve a fraction $\epsilon>0$ of the $n$ channel uses for classical communication. Alice and Bob can still concentrate all $n$ copies of $\psi$ by measuring their local Schmidt types. Their outcomes agree, so concentration requires no communication~\cite{BBPS1996}. For fixed $0<\delta<\epsilon E$, they obtain at least $n(E-\delta)$ ebits with probability tending to one. Dilution into the purifications for the remaining uses costs at most $n(1-\epsilon)E+o(n)$ ebits and $o(n)$ forward classical bits~\cite{LoPopescu1999}. The difference $n(\epsilon E-\delta)$ covers the sublinear conversion losses.

Alice sends the dilution bits through the reserved uses of $\cN$. Since the unassisted capacity is positive, these uses suffice to send $o(n)$ bits reliably. Bob can defer the corrections until decoding because they act only on his shares. The probability of a failed conversion or a decoding error on the reserved uses tends to zero. The trace-distance error in the converted state also vanishes, so its effect on the final decoding error vanishes. First let $n\to\infty$ and then $\epsilon\to0$. This achieves the rate in Equation~\eqref{eq:budgettradeoff} using only the prescribed resources.

If $E=0$, $F_k(0)$ is the ordinary Holevo quantity of the block. If $C(\cN)=0$, the channel is constant since two distinct outputs would give positive Holevo information. Both sides then vanish.

\subsection{Dense coding with a fixed output dimension}
\label{app:dense}
Take $A=E_A$. Alice has $k$ copies of her share and sends exactly $k$ systems of dimension $d_A$. The duality in Proposition~\ref{prop:densegap} involves a minimization over purifications with arbitrary ancillary dimensions. We first show why an optimizer can always fit into the $d_A^k$-dimensional channel input.

\paragraph{Entanglement of purification with the prescribed output dimension.}
Let $\psi_{E_AE_BR}$ be a purification of $\rho_{E_AE_B}$ and set $\sigma_{E_BR}\coloneqq \tr_{E_A}\psi_{E_AE_BR}$. The system $R$ is inaccessible to both parties. Define~\cite{Terhal2002}
\begin{align}
 E_P(\sigma_{E_BR})&\coloneqq \min_{\xi_{E_BGRF}}\Ent(E_BG)_\xi,
 \label{eq:purificationcost}\\
 E_P^\infty(\sigma)&\coloneqq \inf_{k\ge1}\frac{E_P(\sigma^{\otimes k})}{k},
 \label{eq:regularizedpurificationcost}
\end{align}
where $\xi$ ranges over purifications of $\sigma_{E_BR}$ with arbitrary finite ancillary systems $G,F$. In a Stinespring dilation of $\cE_{E_A^k\to A^k}$, the isometry $E_A^k\to A^kF$ produces a purification of $\sigma_{E_BR}^{\otimes k}$ with $G=A^k$. It follows that $\Ent(A^k E_B^k)_{(\cE\otimes\id)(\rho^{\otimes k})}\ge E_P(\sigma^{\otimes k})$.

For the reverse inequality, fix the system $F$ of an optimal purification. Every purification arises from an isometry on the support of $\rho_{E_A}^{\otimes k}$. By purity, minimizing $\Ent(E_B^kG)$ amounts to minimizing $\Ent(R^kF)$ over channels from this support to $F$. Entropy is concave, so an extreme channel attains the minimum.

The dimension argument of Terhal \textit{et al.}~\cite{Terhal2002} bounds the Kraus rank of that channel by the input dimension $(\rank\rho_{E_A})^k$. Its dilation therefore needs an environment $G$ of dimension at most $d_A^k$. Alice embeds $G$ into $A^k$, discards $F$, and extends the map arbitrarily to a channel outside the input support. This attains the lower bound with the required output dimension.

Consequently $\Delta_k(\rho;A)=k\Ent(\rho_{E_B})-E_P(\sigma^{\otimes k})$. Substituting in Equations~\eqref{eq:blockDC} and~\eqref{eq:singleDC} gives the fixed-dimension form of the dense-coding identities in Horodecki and Piani~\cite{HorodeckiPiani2012},
\begin{align}
 C_\rho(\id_A)&=\log_2 d_A+\Ent(\rho_{E_B})-E_P^\infty(\sigma),
 \label{eq:densepurificationgeneral}\\
 C_\rho^{\otimes\pi}(\id_A)&=\log_2 d_A+\Ent(\rho_{E_B})-E_P(\sigma).
 \label{eq:densepurification}
\end{align}

\paragraph{A strict gap for a mixed resource.}
Equation~\eqref{eq:epgap} now gives a strict gain whenever the entanglement of purification of the complementary marginal decreases per copy under regularization. Let $E_B,R$ be qubits, $P_-$ the singlet projector on $E_BR$, and
\begin{align}
 W(f)&\coloneqq fP_-+\frac{1-f}{3}(\1_{E_BR}-P_-),
 \label{eq:complementarywerner}\\
 f&\coloneqq \frac1{64}.
 \label{eq:wernerfraction}
\end{align}
Here $f$ is the probability of the singlet outcome, whereas $p$ in Equation~\eqref{eq:werner} is the weight of a singlet mixed with white noise. Choose a purification $\psi_{E_AE_BR}$ of $W(f)$ with $\dim E_A=4$ and take $\rho_{E_AE_B}\coloneqq \tr_R\psi_{E_AE_BR}$ as the shared state. The Werner state $W(f)$ is the complementary marginal $\sigma_{E_BR}$. Both $E_B$ and $R$ are maximally mixed, so $\rho_{E_AE_B}$ has rank two and $\Ent(\rho_{E_AE_B})=\Ent(\rho_{E_B})=1$.

Baghali Khanian and Negari prove $E_P^\infty(W(f))<E_P(W(f))$ at this $f$~\cite[Propositions~III.1 and IV.3]{BaghaliKhanianNegari2026}. To quantify the gap, write
\begin{align}
 s(x)&\coloneqq h_2(x)+(1-x)\log_2 3,
 \label{eq:wernerentropy}\\
 c(x)&\coloneqq s\!\left(\frac{(\sqrt{x}+\sqrt{3(1-x)})^2}{4}\right).
 \label{eq:wernercost}
\end{align}
Their Equations~(4), (5), and (9) give $E_P(W(f))=c(f)$ and, for a mixing weight of $1/12$,
\begin{align}
 E_P^\infty(W(f))&\le s(f)+\frac{1-\log_2 3}{12}
 +\frac{11}{12}\left[c\left(\frac{12f}{11}\right)-s\left(\frac{12f}{11}\right)\right].
 \label{eq:wernercostbound}
\end{align}
The single-copy cost is approximately $0.849252984$ ebits. The right-hand side of Equation~\eqref{eq:wernercostbound} is approximately $0.848797162$ ebits per copy. Their difference gives a lower bound of more than $0.000455$ bits per use on the gain from collective preprocessing. Since $\log_2 d_A+\Ent(\rho_{E_B})=3$, Equations~\eqref{eq:densepurificationgeneral} and~\eqref{eq:densepurification} give $C_\rho^{\otimes\pi}(\id_A)\simeq2.150747$ and $C_\rho(\id_A)>2.15120$ bits per use. The collective capacity for this state remains undetermined.

For the same channel and dimensions, the gap remains strict as $f$ varies over the interval starting at $1/64$ in Reference~\cite[Equation~(1)]{BaghaliKhanianNegari2026}.

\subsection{Direct depolarizing transmission with a Werner resource}
\label{app:werner}

In the dense-coding example of Proposition~\ref{prop:densegap}, a Werner state appeared as a complementary marginal. Here Alice and Bob share the noisy singlet $\rho_p$ of Equation~\eqref{eq:werner} directly. We evaluate the permutation-only rate on $\cM_-$ and use Proposition~\ref{prop:localtest} to prove the sufficient condition for optimality in Proposition~\ref{prop:werner}.

\paragraph{Properties of the shared state.}
We first verify that the noisy singlet at $p=3/5$ is entangled and has zero one-way distillable entanglement.
The input spectrum is $((1+3p)/4,(1-p)/4,(1-p)/4,(1-p)/4)$, so the input coherent information $1-\Ent(\rho_{3/5})$ is negative at $p=3/5$. The smallest eigenvalue of the partial transpose is $(1-3p)/4$, negative at $p=3/5$. In the singlet-visibility convention used here, the state has a symmetric extension on Bob's side for $p\le 2/3$~\cite{Chen2014}. Such an extension is preserved by one-way local operations and classical communication from Alice to Bob and precludes distillation of singlets. The state is exchange symmetric, so the same obstruction holds in the other direction.

\paragraph{The depolarizing output.}
For qubits $A=E_A$ and $B\cong A$, the channel $\cM_-(T)=(2\tr(T)\1_B-T)/3$ has Bloch multiplier $-1/3$. One implementation chooses a Pauli axis uniformly, measures in its eigenbasis, and prepares the eigenstate with the opposite outcome. Thus the channel is entanglement breaking. Pure inputs give output eigenvalues $1/3,2/3$, so concavity of entropy implies that the minimum output entropy is $h_2(1/3)$. Two equiprobable orthogonal inputs give a maximally mixed mean output. Hence $C(\cM_-)=\chi(\cM_-)=1-h_2(1/3)$ by additivity~\cite{Shor2002}.

For the noisy singlet $\rho_p$ of Equation~\eqref{eq:werner}, Bob's marginal is $\1_{E_B}/2$. The channel multiplies the singlet parameter by $-1/3$, so the joint output spectrum $\lambda(p)$ and conditional entropy are
\begin{align}
 \lambda(p)&=\left(\frac{1-p}{4},\,\frac{3+p}{12},\,\frac{3+p}{12},\,\frac{3+p}{12}\right),
 \label{eq:wernereigenvalues}\\
 \Ent(B{\mid}E_B)_{(\cM_-\otimes\id_{E_B})(\rho_p)}&=\Ent(\lambda(p))-1.
 \label{eq:wernerspectrum}
\end{align}
At $p=3/5$, the excess of the permutation-only rate over the unassisted capacity is $1+h_2(1/3)-\Ent(\lambda(3/5))=\tfrac13+\tfrac{19}{10}\log_2 3-\log_2 10>0$, where positivity follows from $2^{10}3^{57}>10^{30}$.

Two different questions arise as $p$ increases. To beat the unassisted rate with permutations alone, it suffices to know the output spectrum. The entropy $\Ent(\lambda(p))$ decreases strictly for $0<p<1$ because its derivative is $\tfrac14\log_2[3(1-p)/(3+p)]$. The gain is positive precisely above the unique root of $\Ent(\lambda(p))=1+h_2(1/3)$, numerically $p\simeq0.53767$. To prove that permutations alone attain the semi-global capacity, we must also compare with every local operation. The following argument gives the sufficient condition $p\ge1/\sqrt{3}$.

\paragraph{Optimality of permutations for the direct depolarizing channel.}
We prove Equation~\eqref{eq:permwerner} for $\cM_-$ itself, the depolarizing channel used by B\"auml, Winter, and Yang~\cite{BaumlWinterYang2019}. Both marginals for the identity letter are maximally mixed. Thus the relative entropy in Proposition~\ref{prop:localtest} is largest for a letter of minimum joint output entropy. To show that the identity attains this minimum, we first bound the purity for arbitrary local operations and then use the particular shape of the spectrum in Equation~\eqref{eq:wernereigenvalues}.

Any qubit CPTP map $\cE$ acts on Bloch vectors as $v\mapsto b+Tv$ for a real vector $b$ and matrix $T$. Writing $\lVert\cdot\rVert$ for the Euclidean norm, we average $\lVert b+Tv\rVert^2\le1$ over the six Pauli eigenstates to obtain
\begin{align}
 &\lVert b\rVert^2+\tfrac13\lVert T\rVert_{\mathrm F}^2\le1,
 \label{eq:blochconstraint}\\
 \lVert T\rVert_{\mathrm F}^2&\coloneqq \sum_{i,j}T_{ij}^2.
 \label{eq:blochnorm}
\end{align}
The singlet has correlation matrix $-\1_3$. For $\omega^{\cE}=((\cM_-\circ\cE)\otimes\id_{E_B})(\rho_p)$, the two local Bloch vectors are $-b/3$ and $0$, and the correlation matrix is $pT/3$. Orthogonality of the Pauli matrices yields, for $p^2\ge1/3$,
\begin{align}
 \tr[(\omega^{\cE})^2]
 &=\tfrac14\left(1+\frac{\lVert b\rVert^2+p^2\lVert T\rVert_{\mathrm F}^2}{9}\right)
 \le\tfrac14(1+p^2/3)=\tr[(\omega^{\id})^2].
 \label{eq:wernerpurity}
\end{align}
To pass from purity to entropy, consider a distribution on four points with squared sum $(1+s^2/3)/4$, where $0\le s\le1$. At this purity the minimum Shannon entropy is $\Ent(\lambda(s))$ by the lower boundary of Harremo\"es and Tops\o e~\cite{HarremoesTopsoe2001}. Indeed, this part of the boundary joins the uniform distributions on four and three points. Their mixture with weights $1-s,s$ is precisely $\lambda(s)$ up to permutation. Equation~\eqref{eq:wernerpurity} gives $s\le p$ for the spectrum of $\omega^\cE$. Since $\Ent(\lambda(s))$ decreases with $s$, every map satisfies $\Ent(\omega^\cE)\ge \Ent(\lambda(p))$.

The left-hand side of Equation~\eqref{eq:permequality} is $\Rel(\omega^\cE\Vert \1_{BE_B}/4)=2-\Ent(\omega^\cE)$. The identity therefore maximizes it, proving Equation~\eqref{eq:permwerner}. The sufficient condition $p\ge1/\sqrt{3}$ enters only through the purity bound in Equation~\eqref{eq:wernerpurity}.

\section{Calculations for pinching channels}
\label{app:pinching}

We first prove the spectral criterion for attaining the BSST rate in Proposition~\ref{prop:pinspectral}.
We then derive the permutation budgets in Figure~\ref{fig:pincost}, construct product codes approaching the BSST rate, and give the test for exact attainment used in Table~\ref{tab:pindelays}.
Finally, we maximize the gain from permutations over mixtures of maximally entangled states supported on individual sectors.

We use the notation of Section~\ref{sec:pinching}. The sector dimensions are $d_i$, the normalization is $Z=\sum_i d_i^2$, and $u_i=d_i^2/Z$. The state $\varphi^\star$ purifies the input $\tau^\star$ in Equation~\eqref{eq:pinbsst}.

\subsection{Spectral criterion and the capacity under a permutation budget}
\label{app:curve}

For a pure state $\psi$, let $J$ denote the eigenspace label of $\psi_{E_B}$ and $F$ the output sector as in Section~\ref{sec:pinching}.
We show that the allocations in Equation~\eqref{eq:pinhull} describe all feasible conditional sector distributions at the BSST rate.

\begin{proof}[Proof of Proposition~\ref{prop:pinspectral}]
\emph{Necessity.} Suppose an ensemble $P$ of local operations attains $\MI_\psi(\cP,P)=\log_2 Z$. Apply Equations~\eqref{eq:pinchain}--\eqref{eq:pinceiling} with $R=XE_B$. Equality forces $w=u$, the mean output in sector $i$ to be $P_i/d_i$, and
\begin{align}
 \Ent(F{\mid}E_B)_{X=x}&=0,\qquad
 \Ent(V{\mid}E_B)_{F=i,X=x}=-\log_2 d_i
 \label{eq:pinconditions}
\end{align}
for every letter and branch of positive probability. Indeed, each conditional entropy bound in Equation~\eqref{eq:pinceiling} must hold with equality on every term of positive weight.

The two equalities in Equation~\eqref{eq:pinconditions} impose different restrictions on the spectrum of $\psi_{E_B}$. The first separates the sectors. Fix $x$ and let $\beta_i^x$ be the subnormalized state of $E_B$ on branch $F=i$. Its trace is the conditional probability of that sector, and $\sum_i\beta_i^x=\psi_{E_B}$ because Alice's map is trace preserving. The condition $\Ent(F{\mid}E_B)_{X=x}=0$ forces the nonzero $\beta_i^x$ to have mutually orthogonal supports.

To verify orthogonality directly, form a matrix $K$ whose columns are the eigenvectors of the $\beta_i^x$ scaled by the square roots of their eigenvalues. The Gram matrix $K^\dagger K$ has the same nonzero spectrum as $KK^\dagger=\psi_{E_B}$. Its diagonal lists the eigenvalues of the individual $\beta_i^x$ and hence has entropy $\Ent(FE_B)_{X=x}$. Dephasing the Gram matrix therefore increases its entropy by $\Ent(F{\mid}E_B)_{X=x}$. This increase equals the relative entropy to the dephased matrix, so it vanishes only if the Gram matrix is diagonal.

The second equality determines the allowed multiplicities within each sector. On a branch $(x,i)$ of positive probability, purify the normalized state of $VE_B$ by $R'$. Entropy duality gives
\begin{align}
 \log_2 d_i=\Ent(V{\mid}R')&=\Ent(V)-\MI(V{:}R')\le\log_2 d_i .
 \label{eq:pinduality}
\end{align}
Thus $V$ is maximally mixed on sector $i$ and independent of $R'$. Every nonzero eigenvalue of the state on $VR'$ therefore has multiplicity divisible by $d_i$. Since $VE_BR'$ is pure, the same holds for the state on $E_B$ and hence for its subnormalized version $\beta_i^x$.

The orthogonal sum $\psi_{E_B}=\bigoplus_i\beta_i^x$ therefore splits the eigenspace of $\lambda_j$ into pieces of dimensions $d_i k_{ji}^x$ with $\sum_i d_i k_{ji}^x=m_j$. Bob's probability of obtaining $(j,i)$ conditional on $x$ is $\lambda_j d_i k_{ji}^x$. Define
\begin{align}
 v_{j,i}&\coloneqq \sum_x P(x)\frac{d_i k_{ji}^x}{m_j}.
 \label{eq:pinallocation}
\end{align}
These distributions satisfy Equation~\eqref{eq:pinfeasible}, proving necessity. They also give a lower bound on the residual correlation in Equation~\eqref{eq:residual}. Measuring $J$ on $E_B$ and $F$ on $B$ in the ensemble mean $\bar\omega$ and using data processing gives
\begin{align}
 J_\psi(\cP,P)=\MI(B{:}E_B)_{\bar\omega}
 &\ge\MI(J{:}F)=\sum_j p_j\Rel(v_j\Vert u).
 \label{eq:pinlower}
\end{align}

\emph{Sufficiency.} We construct an ensemble $P$ that attains the BSST rate and leaves exactly the correlation on the right of Equation~\eqref{eq:pinlower}. For each $j$, express $v_j$ as a mixture of the allocations in Equation~\eqref{eq:pinhull}. Choose an allocation according to that mixture, permute the Schmidt basis uniformly within eigenspace $j$, and divide it into groups with the chosen sizes. For a group $G$ of size $d_i$ let $A_G$ act isometrically from its Schmidt subspace on Alice's side onto sector $i$, and vanish on the orthogonal complement. Alice uses the channel with Kraus operators $\{A_G\}_G$. They satisfy $\sum_G A_G^\dagger A_G=\1$ on her Schmidt support. Extend it arbitrarily to a channel on $E_A$.

Alice discards the group label. Each group produces a maximally entangled state of rank $d_i$ since its Schmidt probabilities are equal. Bob's group subspaces are orthogonal, so he can infer the sector given the letter. Within a sector the mixture of groups has conditional entropy $-\log_2 d_i$ because the group label is available in $E_B$. Both conditions in Equation~\eqref{eq:pinconditions} hold.

To remove any dependence beyond the two classical labels, include the allocation, the basis permutations, and an independent uniform Weyl rotation inside each output sector in the local letter $x$. These operations act on a single input copy and consume no permutation budget across uses. Averaging the Weyl rotations depolarizes each sector. Averaging the assignments within each eigenspace then gives
\begin{align}
 \bar\omega_{BE_B}
 &=\sum_{j,i}p_jv_{j,i}\,\frac{P_i}{d_i}\otimes\frac{Q_j}{m_j}.
 \label{eq:pinmean}
\end{align}
By Equation~\eqref{eq:pinfeasible}, the mean sector law is $u$. The mean output is maximally mixed within each sector, so the conditional entropy equalities proved above give $\MI_\psi(\cP,P)=\log_2 Z$. Equation~\eqref{eq:pinmean} also gives the reverse inequality in Equation~\eqref{eq:pinlower}. Starting with the classical pair $(J,F)$, local state preparations reproduce $\bar\omega$, so data processing gives $J_\psi(\cP,P)\le\MI(J{:}F)$. Minimizing over the feasible distributions gives Equation~\eqref{eq:pinsat} by the definition in Equation~\eqref{eq:residual}. The minimum is zero exactly when $v_j=u$ for every $j$, proving the product criterion.
\end{proof}

For a pinching channel with one sector of dimension $q$ and $a$ singletons, we first compute the permutation budget needed to reach the BSST rate with the purification $\varphi^\star$. For the qutrit case $(q,a)=(2,1)$, we then determine the entire capacity curve.

\begin{proof}[Proof of Corollary~\ref{cor:pinclosed}]
Here $\varphi^\star_{E_B}$ has eigenvalues $q/Z$ and $1/Z$ with multiplicities $q$ and $a$, respectively. Let $D$ be the indicator that $F$ is the large sector. Coarsening $F$ to $D$ lower-bounds $\MI(J{:}F)$ by $\MI(J{:}D)$. To attain the bound, randomize the assignments to the $a$ singletons uniformly. Conditional on $D=0$, the sector is then independent of $J$.

Write $t',s'$ for the respective probabilities of the large sector given the two eigenspaces. A space of dimension $m$ can accommodate at most $\lfloor m/q\rfloor$ groups of size $q$. Mixing this allocation with one using only singletons gives every intermediate mean. Hence the exact constraints are
\begin{align}
 0\le t'\le1,\qquad 0\le s'\le q\lfloor a/q\rfloor/a,\qquad
 p t'+(1-p)s'=p.
 \label{eq:pinbinaryfeasible}
\end{align}
Since $\Ent(D)=h_2(p)$ is fixed, minimizing $\MI(J{:}D)$ amounts to maximizing $p h_2(t')+(1-p)h_2(s')$ subject to these constraints. Along the line $t'=1-as'/q^2$, this concave function has its unconstrained maximum at $s'=t'=p$ by Jensen's inequality. The largest feasible $s'\le p$ is $s$ in Equation~\eqref{eq:pinbinary}, and its corresponding $t$ is feasible. This proves Equation~\eqref{eq:pinclosed}.
\end{proof}

For $q=2$ and $a=1$, the minimum budget gives only the point at which the capacity reaches $\log_2 5$. To compute the rate at smaller budgets, recall that $x$ and $y$ in Equation~\eqref{eq:pinqparameters} are the conditional probabilities of the singleton given the low and high eigenspaces of $\varphi^\star_{E_B}=\operatorname{diag}(1/5,2/5,2/5)$. We show that every ensemble $P$ admits a triple $(x,y,c)\in\cK$ with the same conditional probabilities and average letter entropy at least $h_2(1/5)+c$. We then construct ensembles attaining the resulting bounds on $\chi_{\varphi^\star}(\cP,P)$ and $\MI_{\varphi^\star}(\cP,P)$ simultaneously.

\begin{proof}[Proof of Proposition~\ref{prop:pinqcurve}]
\emph{A bound for each letter.}
First we show why the six assignments suffice even for arbitrary local operations.
For one local letter, write $A_0$ for the subnormalized state of $E_B$ in the singleton and $\Omega$ for the subnormalized joint state of $VE_B$ in the doublet.
Since $A_0+\Omega_{E_B}=\varphi^\star_{E_B}$, conjugating $A_0$ by the inverse square root of $\varphi^\star_{E_B}$ gives an effect $T$ satisfying
\begin{align}
 A_0=\sqrt{\varphi^\star_{E_B}}\, T\sqrt{\varphi^\star_{E_B}},\qquad
 \Omega_{E_B}=\varphi^\star_{E_B}-A_0,\qquad 0\le T\le\1 .
 \label{eq:pinqeffect}
\end{align}
The conditional probabilities for this letter are $x_T\coloneqq \bra{0}T\ket{0}$ on the low eigenvector and $y_T\coloneqq (\tr T-x_T)/2$ on the high eigenspace. Their ensemble means are $x,y$.

Put $z\coloneqq\tr\Omega$ and let $b\coloneqq\lambda_{\min}(\Omega_{E_B})$ be the smallest eigenvalue of $\Omega_{E_B}$. An eigenvector corresponding to the largest eigenvalue $\lambda_{\max}(\Omega)$ has Schmidt rank at most two because the transmitted sector is a doublet. Its rank-one projector is dominated by $\1_V\otimes Q$, where $Q$ projects onto its Schmidt support in $E_B$. Thus $\lambda_{\max}(\Omega)\le\tr(Q\Omega_{E_B})\le z-b$. As $z-b\ge b$, the vector $(z-b,b,0,\ldots,0)$ majorizes the spectrum of $\Omega$. With $\eta(t)\coloneqq-t\log_2 t$ and $\eta(0)\coloneqq0$, this bounds the joint letter entropy from below,
\begin{align}
 \Ent(A_0\oplus\Omega)
 &\ge f(T)\coloneqq \tr\eta(A_0)+\eta(z-b)+\eta(b).
 \label{eq:pinqentropy}
\end{align}
This holds also when $z=0$. The function $f$ is concave in $T$. Indeed, the first term is concave by trace concavity, $z$ is affine, and $b$ is concave. The last two terms are jointly concave in $(z,b)$ and nondecreasing in $b$ at fixed $z$ for $0\le b\le z/2$.

\emph{Reduction to the six points.}
We can now reduce the entropy bound to a finite set of cases. By the spectral theorem, every effect $T$ is a mixture of projections. This replacement preserves $x_T,y_T$ on average because they are affine in $T$. Concavity of $f$ means that the average lower bound can only decrease. Ranks zero and three give the first and last points of Equation~\eqref{eq:pinqvertices} after subtracting $h_2(1/5)$.

For a projection of rank one or two, $\Omega_{E_B}$ has rank at most two and hence $b=0$. The nonzero eigenvalues of $A_0$ are those of $T\varphi^\star_{E_B} T$ on the range of $T$. There $T\varphi^\star_{E_B} T$ is $2/5$ times the identity minus $T\ketbra{0}T/5$. It follows that
\begin{align}
 \rank T=1:\quad y_T&=(1-x_T)/2,\qquad
 f(T)=h_2((2-x_T)/5),
 \label{eq:pinqrankone}\\
 \rank T=2:\quad y_T&=1-x_T/2,\qquad
 f(T)=\Ent\left(2/5,(2-x_T)/5,(1+x_T)/5\right).
 \label{eq:pinqranktwo}
\end{align}
Both expressions are concave in $x_T$. Replacing them by the chords through $x_T=0,1$ gives the four remaining points in Equation~\eqref{eq:pinqvertices}. In particular, any ensemble has some $(x,y,c)\in\cK$ with the same mean conditional probabilities and mean letter entropy at least $h_2(1/5)+c$.

\emph{Mean output and attainability.}
For an ensemble $P$, the two terms in Equation~\eqref{eq:pinqcurve} involve different entropies of the mean state. For $\MI_{\varphi^\star}(\cP,P)$, the output entropy is at most $h_2(w)+1-w$. For $\chi_{\varphi^\star}(\cP,P)$, measuring $J$ on $E_B$ can only increase the conditional entropy, so $\Ent(B{\mid}E_B)\le\Ent(B{\mid}J)\le [h_2(x)+4h_2(y)]/5+1-w$. In both cases add $\Ent(\varphi^\star_{E_B})=h_2(1/5)+4/5$ and subtract the lower bound $h_2(1/5)+c$ on the mean letter entropy. Substituting the two bounds into Equation~\eqref{eq:budgetmin} gives the claimed upper bound.

To attain the letter entropy bound at a vertex $(x,y,c)$, choose a coordinate projection $T$ in the Schmidt basis selecting $x$ low indices and $2y$ high indices. Send each selected Schmidt index into the singleton with its own Kraus operator. Divide the remaining indices into pairs, with a possible last singleton index, and map each group isometrically into the doublet with one Kraus operator per group. When all three indices remain, pair the two high indices. Bob's group subspaces are orthogonal. Each group gives one pure contribution of weight equal to the sum of its Schmidt probabilities, so Equation~\eqref{eq:pinqentropy} holds with equality.

To attain the mean entropy bounds as well, include as letters both assignments of the high indices with equal weight and uniform Pauli rotations on the output doublet. This averaging makes the mean proportional to the identity on each joint sector and eigenspace block. Mixing these ensembles realizes every point of $\cK$. This completes the optimization. Theorem~\ref{thm:budget} then gives the operational identity in Equation~\eqref{eq:pinqcurve}.

\emph{Product rate.}
At $r=0$ concavity of $h_2$ selects the second term of the minimum in Equation~\eqref{eq:pinqcurve}. Every vertex satisfies $c\ge 2\delta y$. Thus the objective is bounded by
\begin{align}
 \frac95+\frac{h_2(x)-x}{5}+\frac45\left[h_2(y)-(1+5\delta/2)y\right].
 \label{eq:pinqseparable}
\end{align}
Its unconstrained maximizers are $x=1/3$ and $y=1/(1+2^{1+5\delta/2})<1/3$. Since $x+2y\le1$, the first three vertices realize this pair with $c=2\delta y$. Evaluating Equation~\eqref{eq:pinqseparable} gives Equation~\eqref{eq:pinqproduct}.
\end{proof}

\summary{Computing the capacity curve.}
To compute Figure~\ref{fig:pincost}(a), write $I\coloneqq9/5-w-c+h_2(w)$ and $J\coloneqq h_2(w)-[h_2(x)+4h_2(y)]/5$ for the two information quantities at a feasible triple. For each slope $0\le b\le1$, maximize the concave function $I-bJ$ over $\cK$. The line $br+\max_{\cK}(I-bJ)$ bounds the rate from above for every $r$, and the optimizing triple achieves equality at $r=J$. This gives the boundary point $(J,I)$. The accompanying program checks the supporting plane against all six vertices.

At $r=0$ the qutrit curve gives the exact rate loss from restricting Alice to product encoding. For larger systems, explicit codes can bound this loss without a full optimization.

\subsection{Product codes near capacity}
\label{app:approximation}

We bound the rate loss from using product encoding in two regimes. In Proposition~\ref{prop:pinvanish}, the number of sectors grows and Alice processes one share at a time. In Proposition~\ref{prop:exp}, the channel is fixed and Alice processes increasingly large blocks. In each case we construct a code whose error probability bounds the gap to the BSST rate.

\begin{proof}[Proof of Proposition~\ref{prop:pinvanish}]
\emph{Exact attainment.} Each distinct eigenvalue $d_i/Z$ of $\varphi^\star_{E_B}$ has multiplicity $d_i$. An eigenspace of this dimension can hold only one group since any two groups would require at least $2m$ dimensions. The sole group must have size $d_i$, and each such size occurs only once. Thus $J$ and $F$ determine each other in Equation~\eqref{eq:pinfeasible}. Equation~\eqref{eq:pinsat} and $\max_i u_i\le 4/m$ prove Equation~\eqref{eq:pingrowing}. Since $\Ent(u)>0$, the product criterion fails. In this family $\Ent(u)$ is also the entropy of the Schmidt eigenvalue sampled according to its weight. Thus the pure-state bound proved in Equation~\eqref{eq:gapexact} is sharp.

\emph{Approximate attainment.} To approach the BSST rate with a product code, it suffices to construct a single-use ensemble that Bob can distinguish with small average error. Use $Z$ equiprobable messages, consisting of the sector $i$ and one of $d_i^2$ Weyl labels. For a given $i$, order the Schmidt indices by increasing probability. Partition them consecutively into complete groups of $d_i$ and a possible tail of fewer than $d_i$ indices. Alice maps each complete group isometrically onto the chosen sector, using one Kraus operator per group. She sends a fixed state in that sector on the tail and applies the chosen Weyl unitary.

Bob first reads the sector without error, which tells him how to partition his reference. He counts the tail as an error and performs a Bell measurement on each complete group.

To bound the error of this measurement, observe that a complete group meets at most three consecutive eigenspaces. Otherwise it would contain two entire intermediate eigenspaces, each of dimension at least $m$, whereas $d_i<2m$. Thus the largest and smallest Schmidt probabilities in any complete group have ratio at most $(m+2)/m$. If $b_1,\ldots,b_{d_i}$ are the probabilities normalized within such a group, the conditional probability of recovering the Weyl label is
\begin{align}
 \frac{1}{d_i}\left(\sum_{a=1}^{d_i}\sqrt{b_a}\right)^2
 \ge d_i\min_a b_a\ge\frac{m}{m+2}.
 \label{eq:pinbellprob}
\end{align}
The tail probability is at most $d_i(2m-1)/Z\le4/m$ since $Z\ge m^3$. The average error $e_m$ is therefore at most $6/m$. The Holevo bound and Fano's inequality yield
\begin{align}
 \log_2 Z-C_{\varphi_m^\star}^\otimes(\cP_m)
 &\le h_2(e_m)+e_m\log_2(Z-1).
 \label{eq:pinfano}
\end{align}
Since $Z\le4m^3$ and $e_m\le6/m$, both terms on the right are $O((\log_2 m)/m)$ as $m\to\infty$. This proves Equation~\eqref{eq:pinvanish}.
\end{proof}

\begin{proof}[Proof of Proposition~\ref{prop:exp}]
We construct a product code on $k$-use blocks whose number of messages is close to $Z^k$ and whose error is exponentially small. The key is to match the dimension of each retained sector string to the entanglement available in a typical Schmidt subspace.

Choose $\delta>0$ with $E>L(u)+2\delta$. Keep the sector strings $f$ for which $\log_2 D_f\le k[L(u)+\delta]$. Since $u^{\otimes k}(f)=D_f^2/Z^k$, assigning $D_f^2$ Bell signals to each retained string gives
\begin{align}
 M_k\coloneqq \sum_{\text{retained }f}D_f^2&\ge Z^k(1-2^{-c_1 k}) \label{eq:kept}
\end{align}
for some $c_1>0$ and large $k$, by the exponential tail bound for sums of independent bounded variables.

Alice and Bob measure their local Schmidt types and obtain the same outcome $v$. Their remaining state is maximally entangled with rank $M(v)$ equal to the size of the type class. For a Schmidt distribution $s$ of rank $d$, the multinomial bounds give
\begin{align}
 M(v)&\ge (k+1)^{-d}2^{k\Ent(v)},&
 \Pr\{v\}&\le 2^{-k\Rel(v\Vert s)}. \label{eq:typetail}
\end{align}
These multinomial bounds and continuity of entropy show that $M(v)\ge2^{k(E-\delta)}$ except with exponentially small probability. Indeed, outside any fixed neighborhood of $s$ the relative entropy has positive minimum and the number of types is polynomial.

For a retained $f$, partition the $M(v)$ indices into complete groups of size $D_f$ and a remainder. On the event above, the remainder has probability at most $D_f/M(v)\le 2^{-k\delta}$. Alice maps each complete group onto the subspace of $f$ and applies the Weyl operation specified by her label. Bob first reads $f$, which tells him how to partition his type space. He recovers the Weyl label perfectly on every complete group.

The average error $e_k$ is therefore exponentially small. The Holevo bound and Fano's inequality give $\chi_{\psi^{\otimes k}}(\cP^{\otimes k})\ge(1-e_k)\log_2 M_k-h_2(e_k)$. Since this Holevo quantity equals the product capacity for the block, Equation~\eqref{eq:kept} gives Equation~\eqref{eq:exp}. For the BSST purification, $E=\Ent(u)+L(u)$. Section~\ref{sec:pinblocks} established the strict finite-block gap in the qutrit case.
\end{proof}

An exponentially small gap can persist at every finite blocklength. To decide whether the gap ever vanishes, we must return to the integer allocations of Schmidt vectors.

\subsection{Exact attainment with finite blocks}
\label{app:blocks}

For a pinching channel with its BSST purification $\varphi^\star$, the product criterion of Proposition~\ref{prop:pinspectral} requires the sector law $u^{\otimes k}$ in every eigenspace of $(\varphi^\star_{E_B})^{\otimes k}$ at blocklength $k$. We first show why two uses suffice for a sector of dimension three and five singletons. We then derive a general test for a sector of dimension $q$ and $a$ singletons.

\summary{First attainment at two uses.}
Take one sector of dimension three and five singletons, so $Z=14$. At one use, the eigenspace of dimension five would have to allocate an average of $5\cdot9/14>3$ dimensions to the large sector. Only one triple fits. In fact Equation~\eqref{eq:pinclosed} gives $r_\star\simeq0.003185$ bits per use.

At two uses the sector dimensions are nine (once), three (ten times), and one (25 times). The multiplicities of the three distinct eigenvalues of $(\varphi^\star_{E_B})^{\otimes2}$ are $m=9,30,25$. Let $y,z$ count the groups of size nine and three in one eigenspace. The convex hull of feasible counts is
\begin{align}
 y,z\ge0,\qquad y\le\lfloor m/9\rfloor,\qquad 3y+z\le\lfloor m/3\rfloor .
 \label{eq:pintwohull}
\end{align}
Indeed, the vertices are integral and all leftover dimensions can be assigned to singletons. The target sector probabilities are proportional to the squares of the dimensions. Dividing the target mass for each size by the fraction of the eigenspace used by one group gives the required mean counts $(9m/196,30m/196)$. They satisfy the constraints for all three values of $m$. Assign the groups uniformly to sectors of the same size. Then the conditional sector law in every eigenspace equals $u^{\otimes2}$. The product criterion gives Equation~\eqref{eq:pindelay}.

\summary{A test using only integer remainders.}
Listing all allocations becomes impractical as $k$ grows. For one sector of dimension $q$ and $a$ singletons, every group size is a power of $q$. This lets us test feasibility by counting how many dimensions remain after assigning the largest groups. Recall $p=q^2/(q^2+a)$ from Equation~\eqref{eq:pinbinary}. The eigenspace of $(\varphi^\star_{E_B})^{\otimes k}$ with eigenvalue $q^j/Z^k$ has dimension
\begin{align}
 m_j&=\binom{k}{j}q^j a^{k-j},\qquad 0\le j\le k.
 \label{eq:pinmulti}
\end{align}
Let $X$ count the occurrences of the large sector in a sector string. Under the target law $u^{\otimes k}$, $X$ has the binomial distribution $\operatorname{Bin}(k,p)$ with $k$ trials and success probability $p$. The string has dimension $q^X$. For any $s$, all groups of size at least $q^s$ together use a multiple of $q^s$ dimensions. The smaller groups must therefore absorb the remainder of $m_j$ modulo $q^s$. The next lemma shows that these necessary conditions also suffice.

\begin{lemma}[Integer test for exact block attainment\newresult]\label{lem:pinremainder}
We have $\chi_k=k\log_2 Z$ if and only if, for every $0\le j\le k$ and $1\le s\le k$,
\begin{align}
 m_j\Pr\{X<s\}&\ge m_j\bmod q^s .
 \label{eq:pinremainder}
\end{align}
\end{lemma}
\begin{proof}
In a space of dimension $m$ let $y_b$ count the groups of size $q^b$, $1\le b\le k$. Assign remaining dimensions to the singleton sectors. A feasible integer allocation must satisfy
\begin{align}
 y_b&\ge0,\qquad
 \sum_{b=s}^k q^{b-s} y_b\le\lfloor m/q^s\rfloor,\qquad 1\le s\le k.
 \label{eq:pintri}
\end{align}
To prove sufficiency, we show that these inequalities describe the entire convex hull of integer allocations. Fix a feasible real vector $y$. We will construct random integer counts $Y_b$ with $\bE Y_b=y_b$, starting with the largest groups. Once the counts above $s$ are fixed, the largest possible value of $Y_s$ is the integer
\begin{align}
 U_s&\coloneqq \lfloor m/q^s\rfloor-\sum_{b>s}q^{b-s}Y_b .
 \label{eq:pinuppercount}
\end{align}
It is nonnegative by the preceding constraint at $s+1$, or trivially when $s=k$. Equation~\eqref{eq:pintri} gives $\bE U_s\ge y_s$. Conditionally on the preceding counts, take $Y_s=U_s$ with probability $y_s/\bE U_s$ and zero otherwise, taking $Y_s=0$ if $\bE U_s=0$. This realizes the required mean and leaves the remaining constraints feasible.

In the eigenspace of dimension $m_j$, the target law requires mean counts $y_b=m_j\Pr\{X=b\}/q^b$. These means suffice because one can distribute the groups uniformly over the sector strings of each size. Substitution in Equation~\eqref{eq:pintri} gives $m_j\Pr\{X\ge s\}\le q^s\lfloor m_j/q^s\rfloor$, equivalently Equation~\eqref{eq:pinremainder}. Apply the product criterion to finish the proof.
\end{proof}

For the $(1,2)$ pinching channel with its BSST purification, Equation~\eqref{eq:pinremainder} fails at every blocklength. We now use the same test to construct channels for which product codes on blocks eventually attain the BSST rate, but the first successful blocklength can be arbitrarily large.

\begin{proof}[Proof of Proposition~\ref{prop:pindelay}]
Take $a=2q-1$ and put $h\coloneqq a^2/Z$ with $Z=q^2+a$. For $q\ge2$, $1<h<4$. The two inequalities serve different purposes. Boundedness of $h$ lets us exclude any fixed list of blocklengths by increasing $q$. At fixed $q$, the fact that $h>1$ makes the tests hold eventually.

\emph{Excluding any fixed initial range.} Set $j=0$ in Equation~\eqref{eq:pinremainder}. If $k$ is odd, the test at $s=1$ requires $h^k\ge q-1$ since $m_0=(2q-1)^k\equiv-1\bmod q$. For even $k$ take $s=2$ and $q>2k$. Expanding $(2q-1)^k$ modulo $q^2$ shows that the test requires
\begin{align}
 h^k(1+kq^2/a)&\ge q^2-2kq+1.
 \label{eq:pineven}
\end{align}
For each fixed odd $k$ the left side of its test stays bounded as $q\to\infty$. For each fixed even $k$ the left side in Equation~\eqref{eq:pineven} grows at most linearly, whereas the right side grows quadratically. Taking $q$ sufficiently large excludes every $k$ up to $K$ simultaneously.

\emph{Eventual equality at fixed $q$.} We now fix the channel and verify all the tests as $k$ grows. The remainder is zero for $j\ge s$. For $j<s$, Equation~\eqref{eq:pinmulti} and $a\ge q$ give $m_j\ge q^{s-1}a^{k-s+1}$. If $b=s-1\le kp$, keeping only the outcome $X=b$ gives
\begin{align}
 m_j\Pr\{X<s\}
 &\ge q^b h^{k-b}\binom{k}{b}p^b
 \ge q^b h^{k-b}.
 \label{eq:pinlow}
\end{align}
For $b>0$ the last inequality follows from $\binom{k}{b}\ge(k/b)^b$ and $b\le kp$. It is immediate for $b=0$. Since $k-b\ge k(1-p)$ and $h>1$, this bound exceeds $q^s$ uniformly for sufficiently large $k$.

If $s-1>kp$, Markov's inequality gives $\Pr\{X<s\}\ge1-kp/s>1/s$. For $j=0$, $m_0/q^s\ge(a/q)^k$ eventually exceeds $k$. For $1\le j<s\le k$,
\begin{align}
 \frac{m_j}{q^s}
 =\binom{k}{j}q^{k-s}(a/q)^{k-j}
 \ge k.
 \label{eq:pinhigh}
\end{align}
Thus $m_j\Pr\{X<s\}>q^s$ in this case as well. The integer tests all hold for sufficiently large $k$.
\end{proof}

\subsection{Permutation gain for mixtures of sector states}
\label{app:mixgain}

\begin{proof}[Proof of Proposition~\ref{prop:mixgain}]
Let $J$ denote the shared sector label of $\sigma_p$ in Equation~\eqref{eq:pinresourcemix}.
Bob can copy $J$ from $E_B$ without disturbing the state, and $J$ is independent of the local letter $X$.
As in Equation~\eqref{eq:pinchain}, write the channel output $B$ as the sector label $F$ and the quantum system $V$ within that sector.
For an ensemble $P$ of local operations, let $w$ be the distribution of $F$ and $w^{(i)}$ its conditional distribution given $J=i$.
Thus $w_j=\sum_i p_i w_j^{(i)}$, with $w^{(i)}$ arbitrary if $p_i=0$.
Set $a_{ij}=d_j\min\{d_i,d_j\}$, so $\sum_j a_{ij}=Z_i$ by Equation~\eqref{eq:mixgainnotation}.

\emph{Entropy bounds.}
Equations~\eqref{eq:chiP} and~\eqref{eq:IP} share the term $-\Ent(B{\mid}XE_B)$.
Since $F$ is classical, $\Ent(F{\mid}XE_B)\ge0$.
For fixed $X=x$, $J=i$, and $F=j$, the support dimensions of $V$ and $E_B$ are at most $d_j$ and $d_i$, respectively.
On each such branch the Araki--Lieb inequality bounds the negative conditional entropy of $V$ by $\log_2 d_j$, and nonnegativity of joint entropy bounds it by $\log_2 d_i$.
Averaging gives
\begin{align}
 -\Ent(B{\mid}XE_B)&\le -\Ent(V{\mid}FXE_B)
 \le \sum_{i,j}p_i w_j^{(i)}\log_2\min\{d_i,d_j\}.
 \label{eq:mixconditional}
\end{align}
For product encoding, $\Ent(B{\mid}E_B)\le\Ent(B{\mid}J)$.
Since $X$ and $E_B$ are independent and the entropy within sector $j$ is at most $\log_2 d_j$, we obtain
\begin{align}
 \chi_{\sigma_p}(\cP,P)
 &=\Ent(B{\mid}E_B)-\Ent(B{\mid}XE_B)\nonumber\\
 &\le\sum_i p_i\left[\Ent(w^{(i)})+\sum_j w_j^{(i)}\log_2 a_{ij}\right]
 \le\sum_i p_i\log_2 Z_i .
 \label{eq:mixproductbound}
\end{align}
The last inequality follows from $\Rel(w^{(i)}\Vert (a_{ij}/Z_i)_j)\ge0$ for each $i$.

\emph{Attaining the product rate.}
Given $J=i$, Alice can encode $a_{ij}$ messages in output sector $j$.
If $d_i\ge d_j$, the shared maximally entangled state factors into pairs of ranks $d_j$ and $d_i/d_j$.
Alice discards her half of the second pair and uses dense coding on the first to send $d_j^2$ messages.
If $d_i<d_j$, she chooses one of $d_j/d_i$ orthogonal subspaces of dimension $d_i$ and uses dense coding within it, giving $d_i d_j$ messages.
Bob reads $i$ and $j$ before decoding, so these choices give $Z_i$ perfectly distinguishable messages on branch $i$.

Take $X=(X_1,\ldots,X_\ell)$ with independent components, each $X_i$ uniform on $Z_i$ messages.
Alice reads $J=i$ and encodes $X_i$. Bob learns $X_i$ perfectly and his output on this branch is independent of the other components.
Since $\MI(X{:}J)=0$, averaging the conditional Holevo information gives $\sum_i p_i\log_2 Z_i$.
Corollary~\ref{cor:productsc} proves the product formula in Equation~\eqref{eq:mixgain}.

\emph{Maximizing the additional rate.}
For semi-global encoding, the first entropy is instead $\Ent(B)\le\Ent(w)+\sum_jw_j\log_2 d_j$.
Combining this bound with Equation~\eqref{eq:mixconditional} and subtracting the product capacity gives
\begin{align}
 \MI_{\sigma_p}(\cP,P)-C_{\sigma_p}^\otimes(\cP)
 &\le \Ent(w)+\sum_{i,j}p_i w_j^{(i)}\log_2\frac{a_{ij}}{Z_i}\nonumber\\
 &\le \Ent(w)+\sum_jw_j\log_2\frac{d_j^2}{Z_j}
 =\log_2 S-\Rel(w\Vert p^\star).
 \label{eq:mixgainbound}
\end{align}
To see the second inequality, note that $Z_i$ is nondecreasing in $d_i$, while $Z_i/d_i=\sum_j d_j\min\{1,d_j/d_i\}$ is nonincreasing.
For $d_i\ge d_j$ we have $a_{ij}/Z_i=d_j^2/Z_i\le d_j^2/Z_j$.
For $d_i<d_j$ we have $a_{ij}/Z_i=d_j/(Z_i/d_i)\le d_j^2/Z_j$ as well.
Maximizing over $P$ in Equation~\eqref{eq:mixgainbound} and applying Theorem~\ref{thm:capacity} bounds the gain by $\log_2 S$ for every $p$.

Finally, take $p=p^\star$ and use permutations alone.
Pinching preserves $\sigma_{p^\star}$. The two shares have a common sector label of entropy $\Ent(p^\star)$ and mutual information $2\log_2 d_i$ conditional on sector $i$.
As in Equation~\eqref{eq:pinmixedrate}, Theorem~\ref{thm:permonly} therefore gives
\begin{align}
 C_{\sigma_{p^\star}}^\pi(\cP)-C_{\sigma_{p^\star}}^\otimes(\cP)
 &=\Ent(p^\star)+\sum_i p_i^\star\log_2\frac{d_i^2}{Z_i}
 =\log_2 S.
 \label{eq:mixgainattain}
\end{align}
Since the permutation-only capacity cannot exceed the semi-global capacity, Equation~\eqref{eq:mixgainattain} attains the upper bound in Equation~\eqref{eq:mixgainbound}.
\end{proof}

\addtocontents{toc}{\protect\setcounter{tocdepth}{2}}
\end{document}